\documentclass[reprint,superscriptaddress,amsmath,amssymb,aps,physrev,floatfix,nofootinbib,longbibliography]{revtex4-2}
\usepackage{amsthm,mathtools,microtype}
\usepackage{graphicx,tikz}
\usetikzlibrary{arrows.meta}
\usepackage{xurl}
\usepackage[colorlinks=true,linkcolor=blue,citecolor=blue,urlcolor=blue]{hyperref}
\hypersetup{
  pdftitle={Local-unitary equivalence and CSS representatives of stabilizer codes},
  pdfauthor={Mingyuan Wang},
  pdfsubject={Constructive local-unitary equivalence, CSS representatives, and transversal gates between stabilizer encodings},
  pdfkeywords={local-unitary equivalence, LU-to-CSS conversion, stabilizer states, stabilizer codes, Calderbank-Shor-Steane codes}
}
\renewcommand{\thesection}{\Roman{section}}
\makeatletter
\newcommand{\setsectionreferences}{%
  \renewcommand{\thesubsection}{\Alph{subsection}}%
  \renewcommand{\thesubsubsection}{\arabic{subsubsection}}%
  \renewcommand{\p@subsection}{\thesection.}%
  \renewcommand{\p@subsubsection}{\thesection.\thesubsection.}%
}
\newcommand{\declaration}[1]{%
  \@startsection{section}{1}{\z@}{\bigskipamount}{\smallskipamount}%
    {\normalfont\small\bfseries\centering}*{#1}%
}
\makeatother
\setsectionreferences
\numberwithin{equation}{section}
\renewcommand{\theequation}{\arabic{section}.\arabic{equation}}
\newtheorem{theorem}{Theorem}[section]
\newtheorem{lemma}[theorem]{Lemma}
\newtheorem{proposition}[theorem]{Proposition}
\newtheorem{corollary}[theorem]{Corollary}
\theoremstyle{definition}
\newtheorem{algorithm}{Algorithm}
\theoremstyle{plain}
\newcommand{\F}{\mathbb F_2}
\newcommand{\rank}{\operatorname{rank}}
\newcommand{\row}{\operatorname{row}}
\newcommand{\diag}{\operatorname{diag}}
\newcommand{\tr}{\operatorname{tr}}
\newcommand{\im}{\operatorname{im}}
\newcommand{\XX}{\mathcal X}
\newcommand{\ZZ}{\mathcal Z}
\newcommand{\HH}{\mathsf H}
\newcommand{\supp}{\operatorname{supp}}
\newcommand{\vecop}{\operatorname{vec}}
\newcommand{\smallmat}[4]{\left(\begin{smallmatrix}#1&#2\\#3&#4\end{smallmatrix}\right)}
\begin{document}
\title{Local-unitary equivalence and CSS representatives of stabilizer codes}
\author{Mingyuan Wang}
\email[]{mingyuanwang@umass.edu}
\affiliation{Department of Physics, University of Massachusetts Amherst, Amherst, MA 01003-9337, USA}
\date{December 5, 2026}
\begin{abstract}
Local unitaries can map a single stabilizer state to states in
exponentially many distinct local Clifford classes. We prove that any two
Calderbank--Shor--Steane (CSS) codes in the same local-unitary orbit
are local Clifford equivalent.
We give one algorithm that decides local-unitary equivalence between two
stabilizer codes and another that finds a CSS representative in a given
code's local-unitary orbit or determines that none exists. Both use minimal
stabilizer supports to reduce their graph-state searches to binary affine
equations.
For arbitrary \([[n,k]]\) codes specified by independent generators, each
algorithm uses \(\widetilde O(n^4)\) bit operations and constructs the local
gates whenever a conversion exists.
Moreover, we show how the phases of a transversal diagonal layer on a CSS
code determine whether the output is a stabilizer code and, if so, which
logical gate the layer implements. In our distance-three examples, a
single transversal \(\mathsf T\) layer maps the entire CSS code space
onto a stabilizer code whose local Clifford class contains no CSS code.
The switch itself implements a logical \(\mathsf T^\dagger\), taking an encoded
\(|+\rangle\) directly to a magic state in the new encoding.
\end{abstract}
\maketitle
\section{Introduction}
\label{sec:introduction}

Calderbank--Shor--Steane (CSS) codes use one classical parity-check
matrix to describe the syndrome of bit errors and another for phase
errors~\cite{calderbankShor,steane}. CSS codes admit a transversal CNOT
between two identical code blocks~\cite{gottesmanFaultTolerant}.
The separation into
\(Z\)- and \(X\)-type checks also appears in asymptotically good quantum
low-density parity-check codes~\cite{pkGood}. Whether the
separation is visible depends on the choice of Pauli axes on the
physical qubits.

Permuting the three Pauli axes independently on each qubit amounts to
a local Clifford (LC) change of basis, and one can test whether any
such choice brings a given stabilizer code to CSS form~\cite{lcCSS}.
A local unitary (LU) allows an arbitrary
rotation of each physical qubit. Because such rotations preserve the support
of every error, codes in the same LU orbit have the same distance and
correct the same erasure patterns. Within a single LU orbit on
labelled qubits, stabilizer states can occupy exponentially many
distinct LC classes~\cite{jiLuLc,tg}.

We prove that all CSS codes in a given LU orbit belong to a single LC
class (Fig.~\ref{fig:css-orbit}).
Finding one CSS representative thus identifies the LC class of every
CSS code reachable from the same source. We give two algorithms for
constructing the physical gates.
Given two stabilizer codes, the first decides LU equivalence and
returns the gates connecting an equivalent pair. The second searches
for a CSS representative from the source generators alone. It either
returns the gates and signed checks for a reachable CSS code or
determines that none exists.

Our proof of CSS uniqueness starts with pure CSS states. Their Schmidt
ranks across labelled cuts determine their bipartite graph representatives
up to edge pivots~\cite{heinGraphEntanglement,kimoum}.
Local unitaries preserve these ranks, and every pivot is a local Clifford
operation. We extend this argument to CSS codes by canonical
purification (Sec.~\ref{sec:code-reduction}).
With one reference qubit per logical qubit, relating the purifications
of two LU-equivalent codes can require an entangling gate on the
reference register~\cite[discussion following Corollary~4.8]{z}.
We avoid this obstruction by vectorizing the code projector with one
reference qubit per physical qubit. A physical LU \(U\) then acts on
the two registers as \(U\otimes U^*\), a product of single-qubit gates
for any \(k\).
For a CSS code, the canonical purification is a pure CSS state.
Applying the pure-state result and tracing out the reference register
gives an LC between the original codes.

The same construction reduces both searches to graph-state problems.
On the source graph we choose a cover by minimal stabilizer supports,
which constrain the allowed edge changes.
The checks of a prescribed target fix the images of certain Pauli axes
on these supports. When searching for a CSS target, we use the same
supports to choose axes that separate the \(X\) and \(Z\) checks.
Both searches then reduce to affine equations over the binary field
(Secs.~\ref{sec:fixed-cover-equivalence} and~\ref{sec:affine-criterion}).
For \([[n,k]]\) codes given by independent generators, either search
takes \(\widetilde O(n^4)\) bit operations with ordinary elimination,
including recovery of the gates.

We can use the code conversion itself to implement a non-Clifford
logical gate. Which gate we obtain depends on the physical layer,
even when the input and output codes are fixed. We therefore examine
how a given transversal diagonal layer acts on the CSS basis states.
Since each basis state is supported on a coset of the \(X\)-check space,
we track the phase of its representative and the relative phases within
the coset. Preserving the original code
requires a constant phase within each coset~\cite{huDiagonal}, and in
triorthogonal constructions a Clifford correction after transversal
\(\mathsf T\) can return the block to its original encoding~\cite{bravyiHaahDistillation}.
Allowing the encoding to change, we prove that the diagonal layer
has a stabilizer image exactly when its phases relative to the
coset representatives define a diagonal Clifford gate
on the translation and coset labels. The phases on the representatives
then give the logical gate in the bases defined by the input and
output Clifford encoders
(Sec.~\ref{subsec:coset-phases}).

We construct three pairs of distance-three codes. In each pair, a single
transversal \(\mathsf T\) layer maps the entire CSS code space onto a
stabilizer code outside the unique LC class with a CSS representative.
For suitable Clifford encodings of the two codes, the layer acts as
\(\mathsf T^\dagger\)
on the first logical qubit and leaves the others unchanged. With that
qubit initially in \(|+\rangle\), the switch itself prepares an encoded
magic state in the new code.

Section~\ref{sec:problem} states the four main results summarized in
Table~\ref{tab:orbit-questions}.
Sections~\ref{sec:code-reduction}--\ref{sec:examples} prove them in turn.
Section~\ref{sec:conclusion} concludes with open questions.
\section{Problem formulation and main results}
\label{sec:problem}

\subsection{Local changes of encoding and preserved properties}
\label{subsec:operational}

An \([[n,k]]\) stabilizer code is a \(2^k\)-dimensional common
\(+1\) eigenspace of commuting signed Pauli generators whose group
excludes \(-I\)~\cite{gottesman}. A CSS code admits separate pure
\(X\)- and pure \(Z\)-type generators. Physical qubit labels are fixed, and the input generators may be
redundant. The equivalence tests compare code spaces without choosing
logical bases.

The local-unitary group and the full LU orbit of a code are
\begin{equation}\label{eq:lu-orbit}
 \begin{gathered}
 \mathcal G_{\mathrm{LU}}
 =\left\{\bigotimes_{i=1}^n U_i:U_i\in\mathrm U(2)\right\},\\
 \mathcal O_{\mathrm{LU}}(\mathcal C)
 =\{U\mathcal C:U\in\mathcal G_{\mathrm{LU}}\}.
 \end{gathered}
\end{equation}
This orbit can contain non-stabilizer codes. Write
\(\mathrm{CSS}_{n,k}\) for the finite set of \([[n,k]]\) CSS code spaces
on the same qubits.
A local Clifford (LC) is a product of single-qubit unitaries that
permute the Pauli axes up to signs; restricting the group in
Eq.~\eqref{eq:lu-orbit} to LC gives the finite orbit
\(\mathcal O_{\mathrm{LC}}(\mathcal C)\).

Let \(\Pi_{\mathcal C}\) denote the projector onto \(\mathcal C\).
Given two stabilizer codes \(\mathcal C\) and \(\mathcal D\), we ask
whether they are LU-equivalent and, if so, seek a product unitary satisfying
\begin{equation}\label{eq:code-lu-task}
 U=\bigotimes_{i=1}^nU_i,\qquad
 U\Pi_{\mathcal C}U^\dagger=\Pi_{\mathcal D}.
\end{equation}
In the LU-to-CSS problem, only \(\mathcal C\) is given. We ask whether
its LU orbit contains a CSS code and, if so, seek both such a code
\(\mathcal D\) and the local gates mapping \(\mathcal C\) to \(\mathcal D\).
At \(k=0\), these are the corresponding
pure-state problems, with equality up to global phase.

\begin{figure}[t]
\centering
\includegraphics[width=\linewidth]{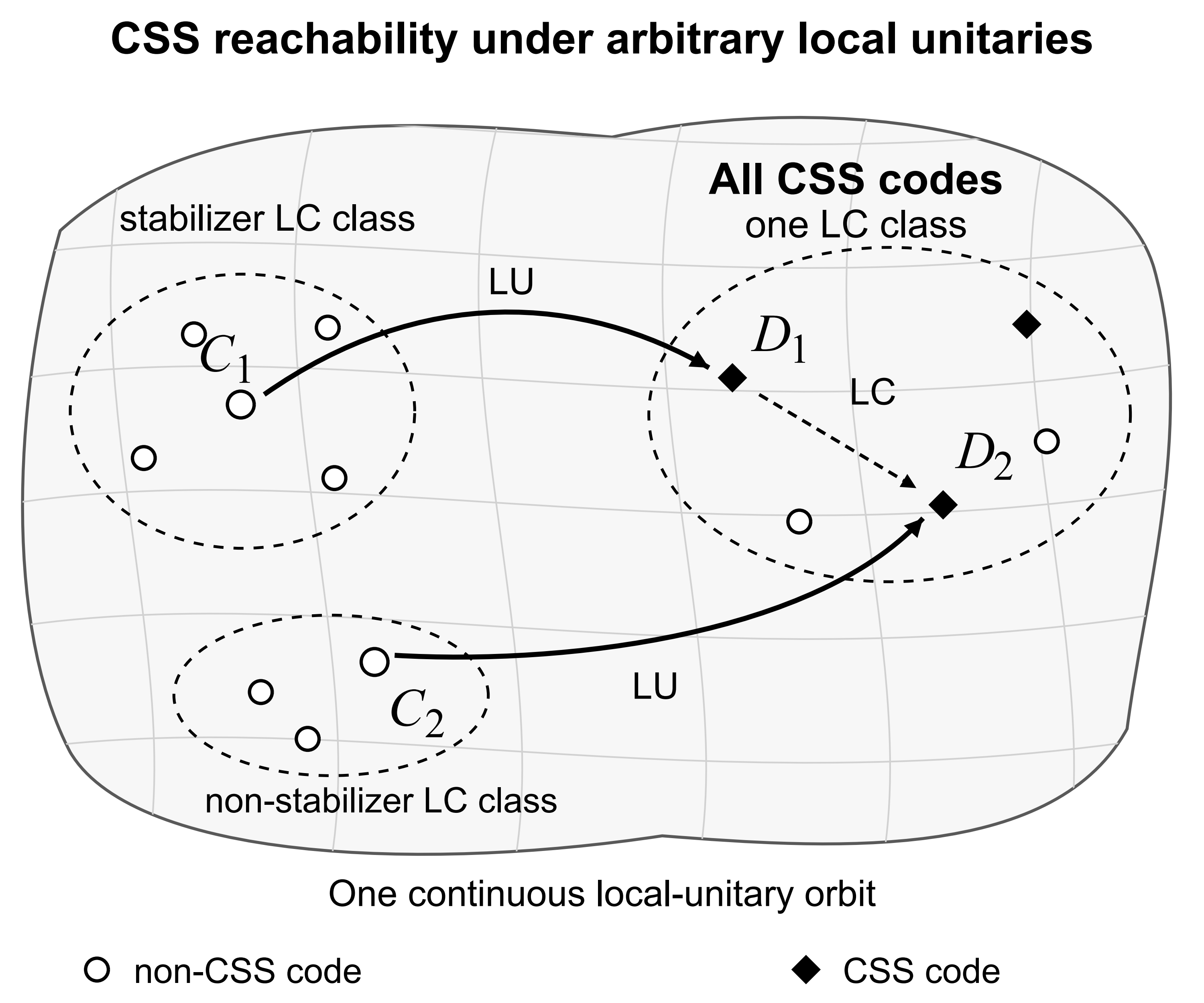}
\caption{The shaded surface represents one LU orbit. Dashed outlines
mark LC classes. The two LU arrows take a stabilizer code
\(\mathcal C_1\) and a non-stabilizer code \(\mathcal C_2\) to CSS
representatives \(\mathcal D_1\) and \(\mathcal D_2\), respectively.
All CSS codes in the orbit, shown as diamonds, belong to a single LC class.}
\label{fig:css-orbit}
\end{figure}

Erasure of a region \(R\) is correctable exactly when the code detects every
operator supported on \(R\). Conjugation by a product unitary maps this
operator algebra onto itself.
LU-equivalent codes therefore have the same correctable regions and
distance. In particular, if \(U\mathcal C=\mathcal D\), then for every
operator \(O\) supported on \(R\),
\begin{equation}\label{eq:local-error-detection}
 \begin{split}
 &\Pi_{\mathcal C}O\Pi_{\mathcal C}=\lambda_O\Pi_{\mathcal C}\\
 &\quad\Longleftrightarrow\quad
 \Pi_{\mathcal D}(UOU^\dagger)\Pi_{\mathcal D}
       =\lambda_O\Pi_{\mathcal D}.
 \end{split}
\end{equation}

\begin{table*}[t]
\centering
\small
\begin{tabular}{@{}p{0.207\textwidth}@{\hspace{0.024\textwidth}}p{0.341\textwidth}@{\hspace{0.024\textwidth}}p{0.404\textwidth}@{}}
\hline
\raggedright\textbf{Question} & \raggedright\textbf{Earlier results} &
\raggedright\textbf{This work}\tabularnewline
\hline
\raggedright How many LC classes in one LU orbit contain a CSS code?
& \raggedright Zhang counts the stabilizer LC classes in a graph-state LU orbit~\cite{z}.
& \raggedright At most one contains a CSS code, for any \(k\)
(Theorem~\ref{thm:css-lu-implies-lc}, proof in Sec.~\ref{sec:code-reduction}).\tabularnewline[4pt]
\raggedright Are two given codes LU-equivalent?
& \raggedright Graph-state tests range from quasipolynomial~\cite{cp} to
polynomial, with an extension to codes encoding one qubit~\cite{z}.
& \raggedright For any number of logical qubits, our algorithm decides LU
equivalence and returns the connecting gates when they exist
(Theorem~\ref{thm:main-code-lu}, proof in Sec.~\ref{sec:fixed-cover-equivalence}).\tabularnewline[4pt]
\raggedright Is a given code LU-equivalent to a~CSS~code?
& \raggedright LC-to-CSS recognition constructs the checks when local
Cliffords suffice~\cite{lcCSS}.
& \raggedright Our algorithm finds a reachable CSS code, its signed
checks, and the converting gates whenever such a code exists
(Theorem~\ref{thm:main}, proof in Sec.~\ref{sec:affine-criterion}).\tabularnewline[4pt]
\raggedright What does a transversal diagonal gate do to a~CSS~code?
& \raggedright Coset phases test code preservation~\cite{huDiagonal}.
Error detection constrains rotation angles~\cite{anderson}.
& \raggedright The coset phases determine whether the image is a
stabilizer code and, if so, which logical gate the layer implements
(Theorem~\ref{thm:coset-phase}, proof in Sec.~\ref{sec:examples}).\tabularnewline
\hline
\end{tabular}
\caption{Comparison of earlier results with Theorems~\ref{thm:css-lu-implies-lc}--\ref{thm:coset-phase}
for stabilizer codes. The first three rows concern local-unitary
equivalence and the CSS representatives in an orbit. The fourth asks when a
transversal diagonal gate maps a CSS code to a stabilizer code and which logical
gate it then implements.}
\label{tab:orbit-questions}
\end{table*}

\subsection{Summary of main results}
\label{subsec:main-results}

\begin{theorem}[LU equivalence implies LC equivalence for CSS codes]\label{thm:css-lu-implies-lc}
Two LU-equivalent \([[n,k]]\) CSS code spaces on the same labelled
qubits are LC-equivalent. Hence an LU orbit contains at most one LC
class with a CSS representative.
\end{theorem}

The next two theorems give algorithms for LU equivalence and LU-to-CSS
conversion. Both take signed stabilizer tableaux as input. We measure
their complexity in bit operations.
Write \(m\) for the total number of input generators and \(\omega\) for
an admissible multiplication exponent (Appendix~\ref{subsec:matrix-cost}).
Fix \(\varepsilon>0\).

\begin{theorem}[LU equivalence of stabilizer codes]
\label{thm:main-code-lu}
Given two stabilizer codes on the same \(n\) labelled qubits, a
deterministic algorithm decides whether they are LU-equivalent,
regardless of how many qubits they encode. It rejects codes of
unequal dimension. If the codes are LU-equivalent, it returns exact
single-qubit gates satisfying Eq.~\eqref{eq:code-lu-task}.
The ordinary and fast bounds, respectively, are
\begin{equation}\label{eq:main-complexity}
 \begin{gathered}
 O\bigl(mn^2+n^4\log^3(n+1)\bigr),\\
 O\bigl(mn^2+n^{1+\omega+\varepsilon}\bigr).
 \end{gathered}
\end{equation}
\end{theorem}

\begin{theorem}[LU-to-CSS recognition and conversion]
\label{thm:main}
Given an \([[n,k]]\) stabilizer code, a deterministic algorithm decides
whether its LU orbit contains a CSS code, for any \(0\le k\le n\).
On acceptance it returns \(n-k\) independent signed CSS checks for a
target code and exact single-qubit gates taking the input to that code.
Its bit costs obey Eq.~\eqref{eq:main-complexity}, with \(m\) the
number of generators of the input code.
\end{theorem}

For \(N\)-qubit graph states supplied by their adjacency matrices,
both algorithms take \(O(N^4\log^3(N+1))\) bit operations with ordinary
elimination or \(O(N^{1+\omega+\varepsilon})\) with fast linear algebra,
including witness recovery.

Now fix a CSS input and a transversal diagonal gate. Relative phases
within each coset determine whether the image is a stabilizer code.
If it is, the representative phases give the diagonal logical gate.

\begin{theorem}[Transversal diagonal gates between stabilizer encodings]
\label{thm:coset-phase}
Let \(W\) be a product of diagonal single-qubit gates on a CSS code
\(\mathcal D\). By a Pauli change of basis, we may take the \(X\)- and
\(Z\)-type generators of \(\mathcal D\) to have sign \(+1\).
In linear coset coordinates,
\(\mathbf b\) labels a coset and \(\mathbf a\) specifies a translation from its
representative. Write the phase of \(W\) as
\[
 u_W(\mathbf a,\mathbf b)=g(\mathbf b)h(\mathbf a,\mathbf b),
 \qquad g(\mathbf b)=u_W(0,\mathbf b).
\]
The image \(W\mathcal D\) is a stabilizer code if and only if
\(h\) is a diagonal Clifford phase on the joint coordinates
\((\mathbf a,\mathbf b)\). In that case, weighting the terms in each
CSS basis state by \(h\) gives a logical basis for \(W\mathcal D\)
defined by a Clifford encoder.
In these bases the logical gate is \(\diag_{\mathbf b}g(\mathbf b)\),
which is Clifford exactly when \(g\) is a diagonal Clifford phase.
\end{theorem}

\subsection{Stabilizer labels and local Clifford actions}
\label{subsec:stabilizer-labels}

To describe how local Cliffords change the checks, we represent
Pauli operators by interleaved binary row labels
\(s=(x_1,z_1,\ldots,x_n,z_n)\), with \(X,Z,Y\) labelled by
\((1,0),(0,1),(1,1)\), respectively~\cite{lcCSS}. The Hermitian Pauli convention is
\begin{equation}\label{eq:pauli-convention}
 \begin{gathered}
 \sigma(s)=\mathrm{i}^{\nu(s)}\bigotimes_iX_i^{x_i}Z_i^{z_i},\\
 \nu(s)=\sum_i x_i z_i\quad\text{over }\mathbb Z.
 \end{gathered}
\end{equation}
A signed tableau records \(g_j=(-1)^{\eta_j}\sigma(s_j)\),
with \(\eta_j\in\F\). The \(m_{\rm in}\) rows of one input tableau form a binary matrix
\(B_{\rm in}\in\F^{m_{\rm in}\times2n}\). Its row space and rank are
\begin{equation}\label{eq:input-space}
 S=\row(B_{\rm in}),\qquad r=\dim S=n-k.
\end{equation}
Linear algebra on label spaces is over \(\F\).
The support is \(\supp(s)=\{i:(x_i,z_i)\ne(0,0)\}\), and its
cardinality is the Pauli weight.

Let \(\XX\) and \(\ZZ\) be the pure \(X\) and pure \(Z\)
coordinate subspaces. CSS form is the condition
\begin{equation}\label{eq:css-definition}
 S=(S\cap\XX)\oplus(S\cap\ZZ).
\end{equation}
Because this condition applies to the generated space \(S\), mixed input
generators may still define a CSS code; independent check matrices satisfy
\(H_XH_Z^{\mathsf T}=0\) and
\(\rank H_X+\rank H_Z=n-k\), with signs retained separately.

Commutation is expressed by
\begin{equation}\label{eq:symplectic-form}
 \Omega_n=\bigoplus_i\smallmat{0}{1}{1}{0},
 \qquad B_{\rm in}\Omega_nB_{\rm in}^{\mathsf T}=0.
\end{equation}
A physical LC \(L\) acts on labels by
\begin{equation}\label{eq:clifford-row-action}
 \begin{gathered}
 L\sigma(s)L^\dagger=\pm\sigma(sQ_L),\qquad S\mapsto SQ_L,\\
 Q_L=\bigoplus_i Q_i,\qquad Q_i\in\mathrm{GL}(2,2).
 \end{gathered}
\end{equation}
Physical products act rightmost first, so
\(Q_{L_1L_2}=Q_{L_2}Q_{L_1}\). For graph labels \([I\mid A]\), we group the coordinates as
\((x_1,\ldots,x_n\mid z_1,\ldots,z_n)\) and apply the same permutation
to the rows and columns of every label map.
A star denotes complex conjugation in the computational basis.

The symplectic complement
\(S^{\perp_s}=\{v:v\Omega_ns^{\mathsf T}=0\ \forall s\in S\}\)
contains the logical Pauli labels. The quotient \(S^{\perp_s}/S\)
has dimension \(2k\); a symplectic basis gives Hermitian logical
pairs \(\overline X_j,\overline Z_j\), anticommuting within each
pair and commuting between pairs~\cite{gottesman}. Binary symplectic
elimination constructs these pairs and an independent stabilizer
basis for the two-register state in Sec.~\ref{subsec:canonical}.

Appendices~\ref{app:signs} and~\ref{app:algorithm} give tableau sign rules,
incidence identities, and boundary cases. Appendix~\ref{app:separation} gives
the code certificates and phase tests. Appendix~\ref{app:fast-preprocessing}
establishes the fixed-cover results used in the algorithms for LU
equivalence (Appendix~\ref{sec:fast-preprocessing}) and LU-to-CSS
conversion (Appendix~\ref{sec:algorithm}).
\section{Canonical purification and equivalence of CSS codes}
\label{sec:code-reduction}

For pure CSS states, the cut ranks of their bipartite graph
representatives determine their LC class. To extend this result to
CSS codes, we write their projectors as pure CSS states on two registers.
A local Clifford conversion between these states restricts
to a conversion between the original codes on the physical register.

\subsection{Vectorizing the code projector}
\label{subsec:canonical}

The projector \(\Pi_{\mathcal C}\) specifies the code independently of a
choice of logical basis. We use its row index to label the physical
register \(A\) and its column index to label a reference register \(B\),
each of \(n\) qubits. Put \(K=2^k\) and use the convention
\begin{equation}\label{eq:vectorization}
 \begin{gathered}
 \vecop(|x\rangle\langle y|)=|x\rangle_A|y\rangle_B,
 \\
 (M\otimes N)\vecop(R)=\vecop(MRN^{\mathsf T}).
 \end{gathered}
\end{equation}
Define
\begin{equation}\label{eq:purification}
 |\Psi_{\mathcal C}\rangle
 =\frac{1}{\sqrt K}\vecop(\Pi_{\mathcal C}).
\end{equation}
For the maximally mixed code state \(\rho_{\mathcal C}=\Pi_{\mathcal C}/K\),
we have \(\sqrt{\rho_{\mathcal C}}=\Pi_{\mathcal C}/\sqrt K\). Thus
\(|\Psi_{\mathcal C}\rangle=\vecop(\sqrt{\rho_{\mathcal C}})\) is its
canonical purification in the computational basis~\cite[Exercise~5.1.2]{wilde}.
For stabilizer codes this vector admits an explicit stabilizer
description~\cite[Supplemental Material]{weinstein}.

Since \(\Pi_{\mathcal C}^2=\Pi_{\mathcal C}\),
\begin{align}
 \langle\Psi_{\mathcal C}|\Psi_{\mathcal C}\rangle
 &=\frac{\tr\Pi_{\mathcal C}^2}{K}=1,
 \label{eq:purification-norm}\\
 \tr_B|\Psi_{\mathcal C}\rangle\langle\Psi_{\mathcal C}|
 &=\frac{\Pi_{\mathcal C}}K.
 \label{eq:marginal}
\end{align}
Moreover, if \(U\Pi_{\mathcal C}U^\dagger=\Pi_{\mathcal D}\), then
\begin{equation}\label{eq:covariance}
 (U\otimes U^*)|\Psi_{\mathcal C}\rangle
 =|\Psi_{\mathcal D}\rangle.
\end{equation}
For a physical LU \(U=\bigotimes_iU_i\), this transformation is local on all
\(2n\) qubits.

Choose independent signed stabilizers \(g_1,\ldots,g_r\), with
\(r=n-k\), and Hermitian logical Pauli pairs
\(\overline X_j,\overline Z_j\), \(1\le j\le k\), as defined in
Sec.~\ref{subsec:stabilizer-labels}. The state \(|\Psi_{\mathcal C}\rangle\) has stabilizer generators
\begin{equation}\label{eq:doubled-generators}
 \begin{gathered}
 g_i\otimes I,\qquad I\otimes g_i^*
 \qquad (1\le i\le r),\\
 \overline X_j\otimes\overline X_j^*,\qquad
 \overline Z_j\otimes\overline Z_j^*
 \qquad (1\le j\le k).
 \end{gathered}
\end{equation}
The first line constrains registers \(A,B\) to the code and its complex
conjugate, respectively; the second fixes their logical correlations.

The vectorization identity~\eqref{eq:vectorization} implies that these
operators stabilize \(|\Psi_{\mathcal C}\rangle\), since
\(g_i\Pi_{\mathcal C}=\Pi_{\mathcal C}g_i=\Pi_{\mathcal C}\) and every
logical Pauli commutes with \(\Pi_{\mathcal C}\). Because logical
operators commute with the code stabilizers and each logical
anticommutation sign appears twice when doubled, all \(2n\) generators
commute. Moreover, the logical labels are independent modulo the code
stabilizers while the original stabilizers are independent on each
register, giving total rank \(2r+2k=2n\). These generators therefore
specify \(|\Psi_{\mathcal C}\rangle\) uniquely, and binary symplectic
elimination constructs their signed tableau in polynomial
time~\cite[Sec.~4.1]{gottesman}; Appendix~\ref{app:canonical-tableau}
gives the detailed independence check and sign rules.

\subsection{Code equivalence and CSS closure}
\label{subsec:code-equivalence}

For codes \(\mathcal C,\mathcal D\) of equal dimension on the same
labelled qubits, the covariance and marginal identities give
\begin{equation}\label{eq:two-code-equivalence}
 \mathcal C\sim_{\mathrm{LU}}\mathcal D
 \quad\Longleftrightarrow\quad
 |\Psi_{\mathcal C}\rangle\sim_{\mathrm{LU}}|\Psi_{\mathcal D}\rangle.
\end{equation}
The forward implication uses \(U\otimes U^*\), and the reverse follows
by taking the partial trace over \(B\). The same equivalence holds with
LU replaced by LC, since complex conjugation preserves the single-qubit
Clifford group.

\begin{lemma}[CSS closure under projector vectorization and partial trace]
\label{lem:css-closure}
If \(\mathcal C\) is a CSS code, then \(|\Psi_{\mathcal C}\rangle\) is a
pure CSS state. Conversely, every marginal of a pure CSS stabilizer state
is the normalized projector onto a CSS code.
\end{lemma}

\begin{proof}
For a CSS code, choose the independent signed generators \(g_i\) to be
pure \(X\) or pure \(Z\), and write its label space in grouped coordinates as
\((C_X\mid0)\oplus(0\mid C_Z)\), where
\(C_X\subseteq C_Z^\perp\). The spaces
\(C_Z^\perp/C_X\) and \(C_X^\perp/C_Z\) both have dimension \(k\).
Here \(\perp\) denotes orthogonality under the binary dot product.
Their binary dot-product pairing is nondegenerate: a vector in
\(C_Z^\perp\) orthogonal to all of \(C_X^\perp\) lies in \(C_X\),
and the analogous assertion holds with \(X,Z\) exchanged.
Choose dual bases of these quotients as pure \(X\) and pure \(Z\)
logical representatives. Equation~\eqref{eq:doubled-generators} then
consists entirely of pure \(X\) or pure \(Z\) generators, proving that
\(|\Psi_{\mathcal C}\rangle\) is CSS.

For the converse, let \(\mathcal S_\psi\) be the signed stabilizer group
of a pure CSS state on registers \(A,B\). Its density matrix is the
normalized sum of \(\mathcal S_\psi\). Taking the partial trace over
\(B\) retains precisely the stabilizers that act as the identity there:
\begin{equation}\label{eq:css-partial-trace}
 \tr_B|\psi\rangle\langle\psi|
 =2^{-|A|}\sum_{g_A\otimes I_B\in\mathcal S_\psi}g_A.
\end{equation}
For a retained label \((x,z)\), the CSS property puts both
\((x,0)\) and \((0,z)\) in the original label space. Since \(x\) and
\(z\) both vanish on \(B\), these two summands are retained as well.
Thus the retained space is exactly the direct sum of its pure \(X\)
and pure \(Z\) subspaces, with signs inherited from the original group.
If its rank is \(r_A\),
the right-hand side of Eq.~\eqref{eq:css-partial-trace} equals
\(\Pi_{\mathcal D}/2^{|A|-r_A}\) for the resulting CSS code \(\mathcal D\).
\end{proof}

\subsection{Uniqueness of CSS representatives up to local Clifford equivalence}
\label{subsec:css-uniqueness}

For a simple graph \(G\) with vertex set \(V\), the graph state
\(\lvert G\rangle=\prod_{\{i,j\}\in E(G)}\mathrm{CZ}_{ij}
|+\rangle^{\otimes |V|}\) has one stabilizer generator
\(K_v=X_v\prod_{w\in N_G(v)}Z_w\) for each vertex \(v\).

\begin{proof}[Proof of Theorem~\ref{thm:css-lu-implies-lc}]
First consider \(k=0\). Every pure CSS state has a bipartite graph
representative~\cite{lcCSS}. To see this, we first remove the check
signs with a Pauli operator and choose an information set of the
\(X\)-check matrix. With these coordinates listed first, row reduction
gives \(H_X=[I\mid F]\).
We can then choose \(H_Z=[F^{\mathsf T}\mid I]\). Hadamards on the complementary
coordinates produce the graph checks for a bipartite graph with
biadjacency \(F\). This indexing requires no physical permutation.
For the two CSS states
\(|\psi\rangle,|\phi\rangle\), choose LCs \(L_\psi,L_\phi\) taking them
to \(|G\rangle,|H\rangle\), respectively, on the same labelled vertex
set \(V\). These graph states remain LU-equivalent.

For \(R\subseteq V\), the logarithm to base two of the Schmidt rank
of \(|G\rangle\) across \(R\mid V\setminus R\) is its cut rank
\begin{equation}\label{eq:cut-rank}
 \rho_G(R)=\rank_{\F}\Gamma_G[R,V\setminus R],
\end{equation}
where \(\Gamma_G\) is the adjacency matrix~\cite[Proposition~3, Eq.~(43)]{heinGraphEntanglement}.
Local unitaries preserve the Schmidt rank across every labelled bipartition,
so Eq.~\eqref{eq:cut-rank} gives
\(\rho_G(R)=\rho_H(R)\) for every \(R\subseteq V\).
Since both graphs are bipartite, Ref.~\cite[Theorem~5.3]{kimoum}
gives a sequence of edge pivots from \(G\) to \(H\).
Local complementation toggles the edges between pairs of neighbors
of a vertex; a pivot on an existing edge \(uv\) applies it successively
at \(u,v,u\)~\cite[Sec.~1]{kimoum}.
Each local complementation is implemented on graph states by an
LC~\cite{heinGraphEntanglement}. Let \(L_{\rm piv}\) implement the resulting pivot
sequence from \(|G\rangle\) to \(|H\rangle\). Then
\(L_\phi^\dagger L_{\rm piv}L_\psi\) maps
\(|\psi\rangle\) to \(|\phi\rangle\), proving the pure-state case.

Now let \(\mathcal C,\mathcal D\) be LU-equivalent CSS codes.
By Lemma~\ref{lem:css-closure}, \(|\Psi_{\mathcal C}\rangle\) and
\(|\Psi_{\mathcal D}\rangle\) are pure CSS states. They are LU-equivalent
by Eq.~\eqref{eq:covariance}, so the pure-state result gives an LC
\(L_A\otimes M_B\) between them. Taking the partial trace over \(B\)
gives \(L_A\Pi_{\mathcal C}L_A^\dagger=\Pi_{\mathcal D}\).
\end{proof}

Given a reachable CSS target \(\mathcal D_0\), Theorem~\ref{thm:css-lu-implies-lc}
implies
\begin{equation}\label{eq:css-orbit-intersection}
 \begin{split}
 &\mathcal O_{\mathrm{LU}}(\mathcal C)\cap\mathrm{CSS}_{n,k}\\
 &\qquad=\mathcal O_{\mathrm{LC}}(\mathcal D_0)\cap\mathrm{CSS}_{n,k},
 \end{split}
\end{equation}
as illustrated in Fig.~\ref{fig:css-orbit}. Thus a specified CSS family
is reachable precisely when it intersects the LC orbit of
\(\mathcal D_0\).

\subsection{Reducing LU-to-CSS conversion to~a~pure-state~problem}

When only the source code \(\mathcal C\) is given,
Lemma~\ref{lem:css-closure} lets us search for any pure CSS state
reachable from \(|\Psi_{\mathcal C}\rangle\) on the two registers.
\begin{theorem}[Code-to-state reduction]\label{thm:code}
For every \([[n,k]]\) stabilizer code \(\mathcal C\),
\begin{equation}\label{eq:code-state-equivalence}
 \begin{gathered}
 \mathcal C\text{ is LU-equivalent to a CSS code}
 \\
 \Longleftrightarrow\\
 |\Psi_{\mathcal C}\rangle\text{ is LU-equivalent to a CSS state}.
 \end{gathered}
\end{equation}
If a product of single-qubit unitaries converts \(|\Psi_{\mathcal C}\rangle\)
to a CSS state, its factors on register \(A\) convert \(\mathcal C\) to a CSS code.
\end{theorem}

\begin{proof}
Suppose \(U\Pi_{\mathcal C}U^\dagger=\Pi_{\mathcal D}\) for a CSS code
\(\mathcal D\). By Eq.~\eqref{eq:covariance}, the LU \(U\otimes U^*\)
maps \(|\Psi_{\mathcal C}\rangle\) to \(|\Psi_{\mathcal D}\rangle\), which
is CSS by Lemma~\ref{lem:css-closure}.

Conversely, suppose that
\begin{equation}\label{eq:purification-conversion}
 (V_A\otimes W_B)|\Psi_{\mathcal C}\rangle
 =|\phi_{\mathrm{CSS}}\rangle
\end{equation}
up to global phase, where \(V_A\) and \(W_B\) are each products of
single-qubit unitaries. Tracing out register \(B\) gives
\begin{equation}\label{eq:reverse-reduction}
 V_A\frac{\Pi_{\mathcal C}}K V_A^\dagger
 =\tr_B|\phi_{\mathrm{CSS}}\rangle\langle\phi_{\mathrm{CSS}}|
 =\frac{\Pi_{\mathcal D}}{\dim\mathcal D}
\end{equation}
for a CSS code \(\mathcal D\), by Lemma~\ref{lem:css-closure}.
The left side has rank \(K\), so \(\dim\mathcal D=K\).
Multiplication by \(K\) yields
\(V_A\Pi_{\mathcal C}V_A^\dagger=\Pi_{\mathcal D}\).
\end{proof}

At \(k=0\),
\(|\Psi_{\mathcal C}\rangle=|\psi\rangle_A|\psi^*\rangle_B\) for the
unique code state. At \(k=n\), it is a tensor product of \(n\) Bell pairs.
For \(k=1\), a single reference qubit suffices for the LU-to-CSS test
(Appendix~\ref{app:k-one}).
\section{Fixed-cover representation and LU equivalence}
\label{sec:fixed-cover-equivalence}

\begin{figure*}[t]
\centering
\begingroup
\begin{tikzpicture}[x=1pt,y=1pt, every node/.style={text=black,
  font=\sffamily\fontsize{9.2}{11.5}\selectfont},
  block/.style={anchor=west,align=left,inner xsep=6pt,inner ysep=6pt,
    rounded corners=2pt,line width=.65pt,draw=black},
  arrow/.style={-{Stealth[length=4pt,width=3.8pt]},line width=.85pt,draw=black},
  result/.style={anchor=west,align=left,inner sep=0pt}]
\node[block,minimum width=132pt] (source) at (0,37)
  {\textbf{Source \(\mathcal C\) in graph form}\\[3pt]Fix a minimal-support cover.\\Find the space of allowed\\edge changes \(\Delta\).};
\node[block,minimum width=171pt] (given) at (158,68)
  {\textbf{Given a target code \(\mathcal D\)}\\[3pt]Use the target axes to solve for \(\Delta\)\\and the local Clifford blocks.};
\node[block,minimum width=171pt] (css) at (158,6)
  {\textbf{Find a CSS target}\\[3pt]Solve jointly for \(\Delta\) and a local\\projector separating \(X\) and \(Z\) checks.};
\node[result] (outgiven) at (354,68)
  {\textbf{Physical gates \(U\)}\\[3pt]\(U\mathcal C=\mathcal D\)};
\node[result] (outcss) at (354,6)
  {\textbf{Physical gates \(U\) and CSS checks}\\[3pt]\(n-k\) independent signed checks\\defining \(U\mathcal C\)};
\draw[draw=black,line width=.85pt] (source.east) -- (143,37);
\draw[arrow] (143,37) |- (given.west);
\draw[arrow] (143,37) |- (css.west);
\draw[arrow] (given.east) -- ([xshift=-4pt]outgiven.west);
\draw[arrow] (css.east) -- ([xshift=-4pt]outcss.west);
\end{tikzpicture}
\endgroup
\caption{The flowchart shows how to test two stabilizer codes for local-unitary equivalence (upper branch)
and how to find a CSS representative from a single input code (lower branch).
The starting graph represents the input state for \(k=0\) and the vectorized projector of the source code for \(k>0\).
Both algorithms use the same preprocessing procedure (Algorithm~\ref{alg:fp-geometry} in Appendix~\ref{subsec:fixed-cover-geometry}) on each source component with at least three vertices.
For a prescribed target, its Pauli axes constrain the edge change and local Clifford blocks (Algorithm~\ref{alg:fp-lu} in Appendix~\ref{subsec:fast-lu}).
In the CSS search, minimal supports cancel the terms coupling the edge change to the unknown local projector (Algorithm~\ref{alg:conversion} in Appendix~\ref{subsec:state-procedure}).
Both searches report failure if no conversion exists.}
\label{fig:two-affine-searches}
\end{figure*}
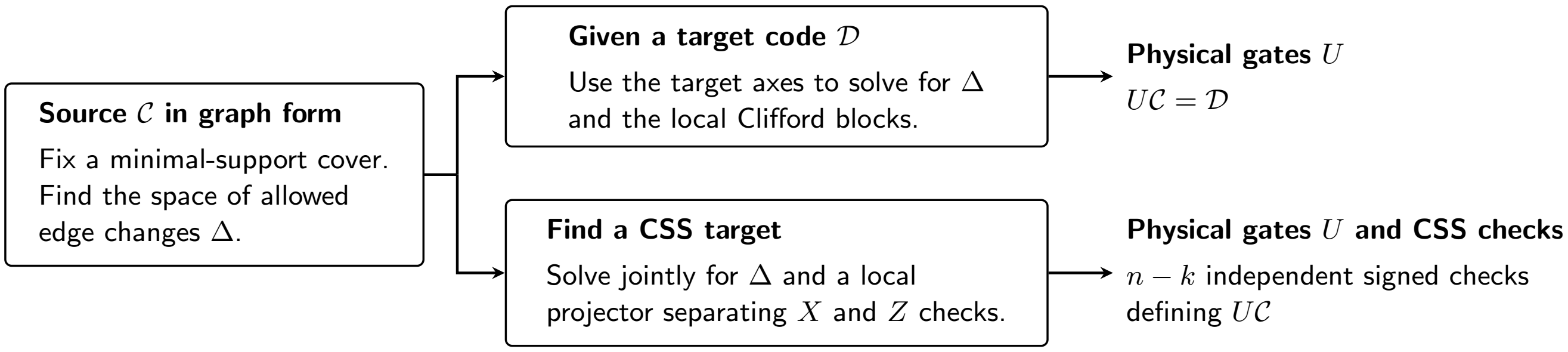

By Eq.~\eqref{eq:two-code-equivalence}, testing LU equivalence between
two stabilizer codes reduces to testing LU equivalence between two
pure stabilizer states. We choose a graph representative of each.
The minimal stabilizer supports of the source determine which
local Pauli axes a conversion must respect. We use these supports
to describe the graphs reachable up to local Cliffords. Figure~\ref{fig:two-affine-searches}
shows how this description serves both searches.

\subsection{A fixed cover of minimal stabilizer supports}
\label{subsec:fixed-mls-cover}

Every pure stabilizer state has an LC-equivalent graph
representative~\cite{vddmGraph}. For a pure input the graph has \(n\)
vertices. For a code encoding
\(k>0\) qubits we use \(|\Psi_{\mathcal C}\rangle\), giving \(2n\) vertices
(Eq.~\eqref{eq:purification}). We treat the labelled connected
components separately. For a component of order \(N\) with adjacency
matrix \(A\), write \(\lvert G_A\rangle\) for its graph state and
\(S_A=\row[I_N\mid A]\) for its label space in grouped coordinates.
For a vector \(w\), put \(\Lambda_w=\diag(w)\).

We record local Pauli axes shared by stabilizers of minimal support.
For a label space \(S\) and vertex set \(L\), the supported label space is
\(S[L]=\{s\in S:\supp(s)\subseteq L\}\). A nonempty stabilizer support
\(L\) is minimal if it contains no strictly smaller nonempty stabilizer
support. For graph states, these are the minimal local sets of
Ref.~\cite[Definition~12]{cp}. A minimal-local-set (MLS) cover
\(\mathcal M\) is a family of such sets whose union is the vertex set.
Relative to this cover, a vertex has type
\(X\), \(Y\), or \(Z\) when all nonzero local labels of the covered
stabilizers give the same Pauli axis there; its type is \(\perp\) when
more than one axis occurs~\cite[Definition~13]{cp}.
Write \(V_X,V_Y,V_Z,V_\perp\) for the corresponding vertex sets.

For a minimal stabilizer support \(L\), restriction of \(S[L]\) to any
vertex of \(L\) is injective: a nonzero label vanishing at that vertex
would have nonempty support strictly contained in \(L\).
The local label space is two-dimensional, so
\(\dim S[L]\le2\)~\cite[Lemma~1]{vddm}.

For any stabilizer state with signed group \(\mathcal S\) and label space
\(S\), let \(\mathcal S[L]\) be its subgroup supported in \(L\), put \(r_L=\dim S[L]\),
and let \(\Pi_L\) project onto the common \(+1\) eigenspace of the
restrictions \(g_L\), \(g\in\mathcal S[L]\). By the partial-trace calculation
in Eq.~\eqref{eq:css-partial-trace}, the marginal \(\rho_L\) of this state
on \(L\) satisfies
\begin{equation}\label{eq:supported-marginal-rank}
 \begin{aligned}
 \rho_L&=2^{-|L|}\sum_{g\in\mathcal S[L]}g_L
       =2^{r_L-|L|}\Pi_L,\\
 \rank\rho_L&=\rank\Pi_L=2^{|L|-r_L}.
 \end{aligned}
\end{equation}
The rank follows from the \(r_L\) independent retained stabilizers.
Local unitaries preserve this rank on every subset, hence also the
dimension of each supported space and the minimality of its support.

To build the cover, we maintain a set \(F\) of cut rank \(|F|\),
so it supports only the identity. We choose an uncovered vertex \(a\).
If \(a\in F\), we replace \(F\) by a disjoint set of the same size and cut rank.
If \(F\cup\{a\}\) supports a nonidentity stabilizer, it contains a
minimal support through \(a\). Otherwise, we replace \(F\) by a
full-cut-rank set of size \(|F|+1\) disjoint from \(F\cup\{a\}\).
Since we retain \(F\) between searches, its size increases at most
\(\lfloor N/2\rfloor\) times
(Theorem~\ref{thm:fp-cover}).

For a connected graph on \(N\ge3\) vertices with adjacency matrix \(A\),
we transform the graph by local Clifford operations while keeping the
chosen cover fixed. We track a basis of each supported label space
\(S_A[L]\), \(L\in\mathcal M\), through these transformations.
Let \(A_0\) denote the new adjacency matrix. The vertex types now satisfy
\begin{equation}\label{eq:cover-geometry}
 \begin{gathered}
 V=V_X\sqcup V_Z\sqcup V_\perp,\\
 V_X\text{ independent},\qquad N_{A_0}(V_X)\subseteq V_Z.
 \end{gathered}
\end{equation}
These are the geometric conditions of the standard form of Claudet
and Perdrix~\cite{cp}. Theorem~\ref{thm:fp-geometry} gives the LC transformations that
establish Eq.~\eqref{eq:cover-geometry} for that cover.

\subsection{Legal edge changes and reachable~stabilizer~LC~classes}
\label{subsec:legal-changes}

For a graph in standard form, Zhang showed that generalized local
complementations on \(V_X\) reach a representative of every stabilizer
LC class in its LU orbit~\cite[Lemma~5.2]{z}. We show that the geometric
conditions in Eq.~\eqref{eq:cover-geometry} suffice for the same coverage
with the chosen MLS cover. Each such transformation assigns integer multiplicities
to vertices in the independent set \(V_X\). At level
\(\ell\ge1\), these multiplicities determine local rotation angles in
units of \(\pi/2^\ell\). The allowed multiplicities satisfy divisibility
conditions on weighted common-neighbor counts, called incidence
congruences, which ensure that the rotations map a graph state to another
graph state~\cite[Definitions~1--2 and Sec.~2.3]{cp}.
The level reduction keeps the
generalized-complementation centers within \(V_X\) and permits the choice
\begin{equation}\label{eq:level}
 \ell=\max\{1,\lceil\log_2(N+1)\rceil\},\qquad q=2^\ell.
\end{equation}
Let \(\mathcal E_\ell\) be the binary space of edge changes generated
by valid level-\(\ell\) generalized local complementations supported
on \(V_X\). Equation~\eqref{eq:app-edge-map} gives the edge change for each valid
multiplicity vector. Write \(r_\Delta=\dim\mathcal E_\ell\) and choose a basis \(\Delta^{(1)},\ldots,\Delta^{(r_\Delta)}\).
\begin{theorem}[Coverage from a fixed MLS cover]\label{thm:fixed-cover-coverage}
Let \(A_0\) be connected on \(N\ge3\) vertices and satisfy
Eq.~\eqref{eq:cover-geometry} relative to an MLS cover \(\mathcal M\),
with a basis given for each \(S_{A_0}[L]\), \(L\in\mathcal M\).
At the level in Eq.~\eqref{eq:level}, its full legal edge space has
the following properties:
\begin{enumerate}
\item Each \(\Delta\in\mathcal E_\ell\) is a symmetric zero-diagonal
matrix supported on \(V_Z\times V_Z\). If \(\Delta_{ij}=1\), the two
endpoints have a common neighbor in \(V_X\).
\item For every \(\Delta\in\mathcal E_\ell\), we can construct a local
unitary mapping \(|G_{A_0}\rangle\) to \(|G_{A_0+\Delta}\rangle\).
\item Every stabilizer state LU-equivalent to \(|G_{A_0}\rangle\)
is LC-equivalent to some \(|G_{A_0+\Delta}\rangle\).
\end{enumerate}
\end{theorem}

\noindent\emph{Proof idea.}
The cover restricts a stabilizer-to-stabilizer LU to rotations about
\(X\) on \(V_X\) and \(Z\) on \(V_Z\), up to an LC factor. Because
\(V_X\) is independent, the action of these rotations reduces to a phase
condition. After the LC factor is removed, the output has full
computational support and a quadratic graph phase up to single-qubit
Clifford phases. The phase equations admit a dyadic solution for the same graph change.
Appendix~\ref{app:fp-coverage} derives the axis restrictions from the
reduced stabilizer operators and uses the incidence support bound of
Claudet and Perdrix~\cite{cp} to realize the change at level \(\ell\)
using only centers in \(V_X\).

The incidence congruences determine which multiplicities produce
graph states. We compress the constraints on pairs of neighbors
before forming those on triples, then build higher-order constraints
from the compressed generators. Mapping the resulting kernel to
edge changes gives a basis with \(r_\Delta\le |V_X|\) and a multiplicity
vector realizing each basis element (Theorem~\ref{thm:fp-edge-space}). Write the resulting graph as
\begin{equation}\label{eq:edge-coordinates}
 A'=A_0+\Delta(\boldsymbol{\chi}),\qquad
 \Delta(\boldsymbol{\chi})=\sum_{t=1}^{r_\Delta}\chi_t\Delta^{(t)},\quad\boldsymbol{\chi}\in\F^{r_\Delta} .
\end{equation}

With
\(Z(\theta)=\diag(1,e^{\mathrm{i}\theta})\) and
\(X(\theta)=\HH Z(\theta)\HH\), where \(\HH\) is the Hadamard gate,
a valid multiplicity vector
\(\mathbf s=(s_x)_{x\in V_X}\), taken modulo \(q\), gives
\begin{equation}\label{eq:legal-unitary}
 \begin{aligned}
 U_{\mathbf s}={}&
 \left(\prod_{x\in V_X}X_x\!\left(\frac{s_x\pi}{q}\right)\right)
 \\
 &{}\times\left(\prod_{z\in V_Z}Z_z\!\left(
 -\frac{\pi}{q}\sum_{x\in N_{A_0}(z)\cap V_X}s_x\right)\right).
 \end{aligned}
\end{equation}
This unitary maps \(|G_{A_0}\rangle\)
to \(|G_{A_0+\Delta}\rangle\), up to
global phase, where \(\Delta\) is the edge change determined by
\(\mathbf s\)~\cite{cp,z}.

For every legal \(\Delta\) and \(L\in\mathcal M\), the graphs \(A_0\) and
\(A_0+\Delta\) have the same signed stabilizer subgroup supported in \(L\).
Every stabilizer supported in a covered set has only \(X\)
or identity on \(V_X\), and only \(Z\) or identity on \(V_Z\), by the
definition of the types. Equation~\eqref{eq:legal-unitary} commutes with
each such stabilizer and acts as the identity on \(V_\perp\).
The old supported subgroup is therefore contained, with its signs,
in the new supported subgroup.
Equation~\eqref{eq:supported-marginal-rank} gives both subgroups the
same order, so the inclusion is equality. Their types are unchanged,
as are the graph generators \(X_x\prod_{z\in N_{A_0}(x)}Z_z\) at
\(x\in V_X\), since no legal edge change meets \(V_X\).

\subsection{Affine test for LU equivalence}
\label{subsec:prescribed-target}

We represent the prescribed target by a graph on the same labelled
vertices as the source.
We seek a legal edge change and an LC taking the resulting graph state
to this target. Across a cut the
state factors exactly when no edge crosses it, by Eq.~\eqref{eq:cut-rank}.
Thus different connected-component partitions rule out LU equivalence.
Connected graphs of order one or two are unique on their labels.
On each larger matched component, we test the source cover on the
target graph \(B\). LU equivalence preserves the minimality of each
covered support, the dimension of its supported label space, and the
set of type-\(\perp\) vertices. At each \(i\in V_X\cup V_Z\), the
target fixes the image of the single covered axis and hence one row
of the unknown local Clifford block \(Q_i\).

Write \(Q_i=\smallmat{\delta_i}{\gamma_i}{\beta_i}{\alpha_i}\)
in row coordinates. The images of the source checks must be target
checks, so \(S_{A'}Q\subseteq S_B\), or equivalently
\begin{equation}\label{eq:main-pair-affine}
 (\Lambda_\delta+A'\Lambda_\beta)B=\Lambda_\gamma+A'\Lambda_\alpha .
\end{equation}
Only the terms \(\Delta \Lambda_\beta B\) and \(\Delta \Lambda_\alpha\) couple
edge changes to \(Q\). The nonzero columns of \(\Delta\) are in
\(V_Z\), where the target fixes the row \((\beta_z,\alpha_z)\).
Equation~\eqref{eq:main-pair-affine} is therefore affine in
\(\boldsymbol{\chi}\) and the remaining entries of \(Q\). For every edge
\(ij\) of \(B\), the local blocks satisfy \(\det Q_i=\det Q_j\).
At a vertex \(v\) with one known row, the condition \(\det Q_v=1\)
is linear in the remaining entries. It enforces invertibility
throughout the component and turns
inclusion into equality. If no axis is fixed, the edge space is zero
and the six possible invertible blocks at one vertex give six affine
systems.

\begin{proof}[Proof of Theorem~\ref{thm:main-code-lu}]
A local unitary preserves code dimension. On each matched
component of order at least three, Theorems~\ref{thm:fixed-cover-coverage}
and~\ref{thm:fp-affine} show that the graph states are LU-equivalent
exactly when at least one affine system is consistent. A solution
gives the legal rotations and a final LC corrected for the target signs.
We compose these gates with the source graph conversion and the
inverse of the target graph conversion. For \(k>0\) the resulting map takes
\(|\Psi_{\mathcal C}\rangle\) to \(|\Psi_{\mathcal D}\rangle\).
Tracing out the reference register gives Eq.~\eqref{eq:code-lu-task}
for the physical factors.

The affine system has \(O(N^2)\) equations in \(O(N)\) unknowns.
Including preprocessing and witness recovery, the graph test takes
\(O(N^4\log^3(N+1))\) bit operations with ordinary elimination or
\(O(N^{1+\omega+\varepsilon})\) with fast linear algebra
(Appendix~\ref{subsec:fast-lu}). Reducing the input tableaux
costs \(O(mn^2)\), and the full graphs have at most \(2n\) vertices.
These bounds give Eq.~\eqref{eq:main-complexity}.
\end{proof}
\section{Local projectors and LU-to-CSS conversion}
\label{sec:affine-criterion}

In the LU-equivalence test of Sec.~\ref{subsec:prescribed-target},
the target fixes the image of the Pauli axis at each vertex where
the cover determines a single axis. In the LU-to-CSS problem, only
the source is given.
We must choose both an allowed graph change \(\Delta\) from
Sec.~\ref{subsec:legal-changes} and local axes that separate the
resulting checks into \(X\) and \(Z\) types. We encode those axes by
local projectors. The fixed cover makes the terms coupling the
projectors to \(\Delta\) cancel.

\subsection{Local projectors for CSS structure}
\label{subsec:lc-projector}

We first recall the local projector characterization of LC-to-CSS
equivalence~\cite{lcCSS}. Let \(\pi_X=\bigoplus_i\pi_{X,i}\), where
\(\pi_{X,i}=\smallmat{1}{0}{0}{0}\), be the projector that retains the
\(X\) coordinates. A stabilizer label space \(S\) is CSS precisely
when \(S\pi_X\subseteq S\):
each label then decomposes into its \(X\) projection and its complementary
\(Z\) projection, both in \(S\). Conjugating this coordinate projection
by a local binary Clifford map gives the criterion below.

\begin{lemma}[Local projector characterization]\label{lem:projector}
A stabilizer label space \(S\) is LC-equivalent to CSS if and only if
there is a block-diagonal map \(P=\bigoplus_iP_i\) such that
\begin{equation}\label{eq:projector-criterion}
 SP\subseteq S,\qquad P_i^2=P_i,\qquad\rank P_i=1.
\end{equation}
\end{lemma}

\begin{proof}
If \(SQ\) is CSS for a local Clifford label map \(Q\), set
\(P=Q\pi_X Q^{-1}\). Conversely, for a map satisfying
Eq.~\eqref{eq:projector-criterion}, choose the columns of \(Q_i\) to be
the nonzero vectors in the column image and kernel of \(P_i\), respectively.
These vectors are independent, and \(P_iQ_i=Q_i\pi_{X,i}\). It follows that
\((SQ)\pi_X=(SP)Q\subseteq SQ\), so \(SQ\) is CSS. Every invertible binary
\(2\times2\) matrix is the label action of a single-qubit Clifford.
\end{proof}

Every rank-one idempotent \(2\times2\) block has trace one. We therefore
parameterize the local blocks of a candidate map by
\begin{equation}\label{eq:local-block}
 P_i=\begin{pmatrix}a_i&b_i\\c_i&1+a_i\end{pmatrix},
 \qquad \tr P_i=1,\qquad P_i^2+P_i=b_ic_iI_2.
\end{equation}
This block parametrization makes preservation linear for a fixed
graph. The remaining products \(b_ic_i\) determine idempotence.

For a graph with adjacency \(A\), put \(u=c\) as in Ref.~\cite{lcCSS}.
In grouped coordinates,
\[
 [I_N\mid A]P
 =[\Lambda_a+A\Lambda_u\mid \Lambda_b+A(I_N+\Lambda_a)].
\]
Membership in \(S_A\) requires the second block to equal the first block
times \(A\), giving
\begin{equation}\label{eq:preserve}
 \Lambda_b+A+A\Lambda_a+\Lambda_aA+A\Lambda_uA=0.
\end{equation}
The diagonal and off-diagonal entries are, respectively,
\begin{align}
 b&=Au,\label{eq:b-from-u}\\
 A_{ij}(a_i+a_j)+\sum_v A_{iv}A_{vj}u_v&=A_{ij},
 \qquad i<j.\label{eq:graph-base}
\end{align}

\begin{lemma}[Propagation of the idempotence defect]\label{lem:defect}
For a local map \(P=\bigoplus_iP_i\) preserving \(S_A\), assume
\(\tr P_i=1\) for every \(i\) and set \(d_i=b_iu_i\).
Then \(A_{ij}(d_i+d_j)=0\). If the graph is connected, one condition
\(d_v=0\) makes every \(P_i\) a rank-one idempotent.
\end{lemma}

\begin{proof}
Since \(P\) preserves \(S_A\), so does
\(P^2+P=\bigoplus_i d_iI_2\). In grouped coordinates this map is
\(\diag(\Lambda_d,\Lambda_d)\), and its preservation condition is
\(A\Lambda_d=\Lambda_dA\). Its \(ij\) entry is the stated edge equation.
Thus \(d_i\) is constant on each connected component. A zero value
on a connected graph makes every block idempotent; its trace one
then forces rank one.
\end{proof}

Since the idempotence defect can differ between connected components,
we choose one anchor \(v\) in each component (Appendix~\ref{app:anchors}).
The condition
\(d_v=0\) is equivalent over \(\F\) to \(u_v=0\) or
\(b_v=(Au)_v=0\). On that component, the LC-to-CSS test has two affine branches,
\begin{equation}\label{eq:anchor-branches}
 \{\eqref{eq:graph-base},\ u_v=0\},
 \qquad
 \{\eqref{eq:graph-base},\ (Au)_v=0\}.
\end{equation}

\subsection{Joint affine test for a CSS representative}
\label{subsec:cancellations}

Substituting \(A_0+\Delta\) into Eq.~\eqref{eq:preserve} introduces
products of \(\Delta\) with the local-map parameters.
The covered subgroups and their types survive every legal edge change
(Sec.~\ref{subsec:legal-changes}).
A local linear map cannot enlarge support. Thus, if \(S[L]\) is
one-dimensional with nonzero label \(s\), every local linear map \(P\)
preserving \(S\) satisfies \(sP\in S[L]=\{0,s\}\).

\begin{lemma}[Necessary local-map constraints]\label{lem:restrictions}
Let \(A'=A_0+\Delta\) with \(\Delta\in\mathcal E_\ell\).
Every local map preserving \(S_{A'}\) whose blocks have the
form~\eqref{eq:local-block}, with \(u=c\), satisfies
\begin{align}
 u_z&=0 &&(z\in V_Z),\label{eq:zero-z}\\
 a_x+a_z&=1 &&(x\in V_X,\ z\in N_{A_0}(x)).\label{eq:star-constraint}
\end{align}
\end{lemma}

\begin{proof}
Choose a covered minimal support containing \(z\in V_Z\). For both graphs,
restriction at \(z\) is injective with image the \(Z\) line.
The unique nonzero label on this support must map to itself or zero.
Since \((0,1)P_z=(u_z,1+a_z)\), either image gives \(u_z=0\).

For \(x\in V_X\) and \(z\in N_{A_0}(x)\), evaluate
Eq.~\eqref{eq:preserve} at \((x,z)\). Since the neighbors of \(x\)
are unchanged and lie in \(V_Z\),
\[
 (A'\Lambda_uA')_{xz}=\sum_{v\in N_{A_0}(x)}u_vA'_{vz}=0.
\]
The remaining equation is \(1+a_x+a_z=0\), proving
Eq.~\eqref{eq:star-constraint} for every such edge.
\end{proof}

Now let \(\Delta\) be any legal change and let \(a,u\) satisfy
Eqs.~\eqref{eq:zero-z}--\eqref{eq:star-constraint}.
Since \(\Delta\) is supported on \(V_Z\times V_Z\),
\begin{equation}\label{eq:u-cancellation}
 \Delta \Lambda_u=\Lambda_u\Delta=0,\qquad \Delta u=0.
\end{equation}
If \(\Delta_{ij}=1\), choose a common neighbor \(x\in V_X\).
Applying Eq.~\eqref{eq:star-constraint} to \(xi\) and \(xj\) gives
\(a_i=1+a_x=a_j\), and therefore
\begin{equation}\label{eq:a-cancellation}
 \Delta \Lambda_a+\Lambda_a\Delta=0.
\end{equation}
For \(A'=A_0+\Delta\), expansion of the preservation equation now yields
\begin{equation}\label{eq:linearization}
 \begin{aligned}
 &\Lambda_b+A'+A'\Lambda_a+\Lambda_aA'+A'\Lambda_uA'\\
 &\hspace{1em}=\Lambda_b+A_0+A_0\Lambda_a+\Lambda_aA_0+A_0\Lambda_uA_0+\Delta.
 \end{aligned}
\end{equation}
All products coupling \(\Delta\) to the projector variables have therefore vanished.

With \(\Delta\) in the coordinates of Eq.~\eqref{eq:edge-coordinates}, the right side of Eq.~\eqref{eq:linearization} has zero diagonal when
\(b=A_0u\). Its off-diagonal entries, together with the necessary
local-map constraints, give the system
\begin{subequations}\label{eq:joint}
\begin{gather}
 \begin{aligned}
 &(A_0)_{ij}(a_i+a_j)
 +\sum_v(A_0)_{iv}(A_0)_{vj}u_v
 \\
 &\qquad+\sum_{t=1}^{r_\Delta}\chi_t\Delta^{(t)}_{ij}
 =(A_0)_{ij},\quad i<j,
 \end{aligned}\label{eq:joint-main}\\
 u_z=0,\qquad z\in V_Z,\label{eq:joint-z}\\
 a_x+a_z=1,\quad x\in V_X,\ z\in N_{A_0}(x).
 \label{eq:joint-star}
\end{gather}
\end{subequations}
This is affine over \(\F\) in the \(2N+r_\Delta\) variables \(a,u,\boldsymbol{\chi}\).

\begin{theorem}[Joint affine criterion]\label{thm:joint}
Let \(A_0\) be connected on \(N\ge3\) vertices with a fixed MLS cover
satisfying Eq.~\eqref{eq:cover-geometry}, and let \(\mathcal E_\ell\)
be its full legal edge space at the level in Eq.~\eqref{eq:level}.
If \(r_\Delta=\dim\mathcal E_\ell>0\), the LU orbit of \(|G_{A_0}\rangle\)
contains a CSS state if and only if Eq.~\eqref{eq:joint} is consistent.
Every solution gives a legal \(\Delta\) and a local projector with
rank-one blocks that preserves \(S_{A_0+\Delta}\), and hence an LU conversion to CSS.
If \(r_\Delta=0\), LU-to-CSS holds if and only if one of the two affine branches
in Eq.~\eqref{eq:anchor-branches}, with \(A=A_0\), is consistent.
\end{theorem}

\begin{proof}
Assume \(r_\Delta>0\) and suppose that \(|G_{A_0}\rangle\) is LU-equivalent
to a CSS state. By Theorem~\ref{thm:fixed-cover-coverage}, that state
is LC-equivalent to \(|G_{A'}\rangle\) for some legal \(A'=A_0+\Delta\).
Lemma~\ref{lem:projector} gives a local projector preserving \(S_{A'}\).
Its rank-one blocks have the form~\eqref{eq:local-block}. Lemma~\ref{lem:restrictions}
yields Eqs.~\eqref{eq:joint-z}--\eqref{eq:joint-star}, so the
cancellations in Eq.~\eqref{eq:linearization} apply; the diagonal of
the preservation equation gives \(b=A'u=A_0u\), and the off-diagonal
entries give Eq.~\eqref{eq:joint-main}.

Conversely, let \((a,u,\boldsymbol{\chi})\) solve Eq.~\eqref{eq:joint}, set
\(A'=A_0+\Delta(\boldsymbol{\chi})\), and choose \(b=A_0u\), \(c=u\).
By Eqs.~\eqref{eq:joint-z}--\eqref{eq:joint-star}, the mixed terms
vanish. Equation~\eqref{eq:joint-main} then sets every off-diagonal
entry on the right of Eq.~\eqref{eq:linearization} to zero. The
diagonal vanishes by the choice of \(b\). Hence \(P\) preserves \(S_{A'}\).

It remains to verify idempotence. By Eq.~\eqref{eq:cut-rank}, a graph
state has Schmidt rank one across a labelled cut precisely when no edge
crosses that cut. Local unitaries preserve Schmidt ranks, so \(G_{A'}\)
is connected because \(G_{A_0}\) is connected. The set \(V_Z\) is
nonempty since \(\mathcal E_\ell\) contains a nonzero matrix supported
on \(V_Z\times V_Z\). For
any \(z\in V_Z\), Eq.~\eqref{eq:joint-z} gives \(b_zu_z=0\), and
Lemma~\ref{lem:defect} forces every block of \(P\) to be a rank-one
idempotent. Lemma~\ref{lem:projector} then yields an LC taking
\(|G_{A'}\rangle\) to CSS. Composing this LC with the local unitary
that maps \(|G_{A_0}\rangle\) to \(|G_{A'}\rangle\) gives the desired
conversion.

If \(r_\Delta=0\), Theorem~\ref{thm:fixed-cover-coverage} places every
LU-equivalent stabilizer state in the LC orbit of \(|G_{A_0}\rangle\).
The two LC-to-CSS branches in Eq.~\eqref{eq:anchor-branches} therefore
decide this case.
\end{proof}

\subsection{Recovering local gates and CSS checks}
\label{subsec:conversion-recovery}

\begin{proof}[Proof of Theorem~\ref{thm:main}]
The criterion applies to a general pure stabilizer input by first
converting it to an LC-equivalent graph state and treating its connected
components separately. The graph state factors over its components, and
local unitaries preserve this factorization. If its image is CSS, each
component factor is CSS because it is a pure marginal of a CSS state, by
Lemma~\ref{lem:css-closure}. Conversely, conversions of all factors combine
to a conversion of the full state. Components of orders one and two are
directly LC-equivalent to CSS. Theorem~\ref{thm:joint} covers all larger
components.

On each connected component of order at least three, we solve a
single affine system if \(r_\Delta>0\) and at most two otherwise.
The solution determines the projector blocks and selects the edge
basis matrices whose sum is \(\Delta\). Adding their stored multiplicity
vectors modulo \(q\) gives the rotations in Eq.~\eqref{eq:legal-unitary}.
At each qubit the image and kernel
of \(P_i\) give the Clifford basis separating the checks. In the
two-register construction, the gates on \(A\) convert the code.
When a product of pure \(X\) checks acts trivially on \(B\), its
restriction to \(A\) is a physical \(X\) check. The same holds for
\(Z\). Appendix~\ref{subsec:witness-recovery} finds
these products by computing left kernels on \(B\).

Each affine system has
\(O(N^2)\) equations in \(O(N)\) unknowns. By Theorem~\ref{thm:code},
a code is LU-equivalent to a CSS code exactly when its canonical
purification is LU-equivalent to a CSS state. The physical marginal
has rank \(2^k\) and therefore \(n-k\) independent checks.
Appendix~\ref{subsec:algorithm-complexity} sums the component costs and
includes input reduction to obtain both bounds in Eq.~\eqref{eq:main-complexity}.
\end{proof}

Once we have found a CSS representative, we can decide whether any
other CSS code on the same qubits is LU-equivalent to the input by
testing LC equivalence with that representative
(Eq.~\eqref{eq:css-orbit-intersection}).
\section{Transversal gates between stabilizer encodings}
\label{sec:examples}

The two algorithms find local gates that convert one stabilizer code
into another whenever the requested conversion exists. These gates
need not be diagonal. Here the CSS input
\(\mathcal D\) and the physical layer \(W=\bigotimes_i W_i\) are
specified independently. Is \(\mathcal C=W\mathcal D\) a stabilizer
code? If so, which logical gate does \(W\) implement between the
two encodings? For a general product layer, Pauli correlations detect
a stabilizer image and test whether the logical operation is Clifford.
For a diagonal layer, Theorem~\ref{thm:coset-phase} also gives the
logical gate explicitly from the phases of the CSS codewords.

\subsection{Testing transversal gates with Pauli correlations}

The two-register state in Eq.~\eqref{eq:purification} depends
only on the code projector. Here we fix a Clifford encoding isometry
\(V_{\mathcal D}\) and entangle each logical input with a reference
qubit. Writing \(V_W=W V_{\mathcal D}\) for the encoder followed by
the given layer, we obtain
\begin{equation}\label{eq:gate-choi}
 |\Omega_W\rangle=2^{-k/2}\sum_{\mathbf b\in\F^k}V_W|\mathbf b\rangle\,|\mathbf b\rangle_R .
\end{equation}
Consider all physical and reference Pauli products \(P\otimes Q_R\)
with expectation \(+1\) or \(-1\) in this state. Their binary labels
form a space \(K_W\), since the corresponding signed Paulis fix the
state and commute. The encoder gives each expectation as
\(2^{-k}\tr(V_W^\dagger P V_W Q_R^{\mathsf T})\).
The projection of \(K_W\) onto the reference labels has a kernel of
dimension \(r_{\rm phys}\) and an image of dimension \(r_{\rm log}\).

\begin{proposition}[Pauli correlations across a change of encoding]
\label{prop:gate-correlations}
The image \(\mathcal C=W\mathcal D\) is a stabilizer code exactly
when \(r_{\rm phys}=n-k\). For a stabilizer image the following
criteria apply.
\begin{enumerate}
\item \(\mathcal C\) is not LC-equivalent to any CSS code if and only
if its stabilizer label space fails the local-projector criterion
of Lemma~\ref{lem:projector}.
\item In Clifford encodings of the two codes, \(W\) implements a
non-Clifford logical gate exactly when \(r_{\rm log}<2k\). Here
\(r_{\rm log}\) is the number of independent input Pauli generators
with physical Pauli representatives at the output.
\end{enumerate}
\end{proposition}

\begin{proof}
For \(s=\pm1\), the operator \(sP\otimes I\) stabilizes
\(|\Omega_W\rangle\) exactly when \(P|\psi\rangle=s|\psi\rangle\)
for every \(|\psi\rangle\in\mathcal C\).
The common eigenspace of \(r_{\rm phys}\) independent checks has dimension
\(2^{n-r_{\rm phys}}\) and contains the \(2^k\)-dimensional image. At \(r_{\rm phys}=n-k\) the dimensions agree, so this eigenspace is
\(\mathcal C\). Conversely, all \(n-k\) checks of
a stabilizer image occur in the kernel. Its labels therefore give the
output stabilizer. Lemma~\ref{lem:projector} tests whether the output
is LC-equivalent to CSS, and Theorem~\ref{thm:css-lu-implies-lc} identifies
the unique class containing a CSS code in this orbit.

For a reference Pauli \(Q_R\), the Bell-state
identity gives
\[
 (P\otimes Q_R)|\Omega_W\rangle=\pm|\Omega_W\rangle
 \quad\Longleftrightarrow\quad P V_W=\pm V_W Q_R^* .
\]
Thus every projected reference label identifies an input logical
Pauli with a Pauli representative on the output. These labels span
all \(2k\) dimensions exactly when the gate normalizes the logical
Pauli group in the two Clifford encodings.
\end{proof}

For a diagonal layer the computational support stays fixed.
Anderson and Jochym-O'Connor studied the allowed rotation angles for
diagonal maps between error-detecting stabilizer codes~\cite{anderson}.
To find the action of a specified layer, we follow its phases on
that support.

\begin{figure*}[t]
\centering
\includegraphics[width=\linewidth]{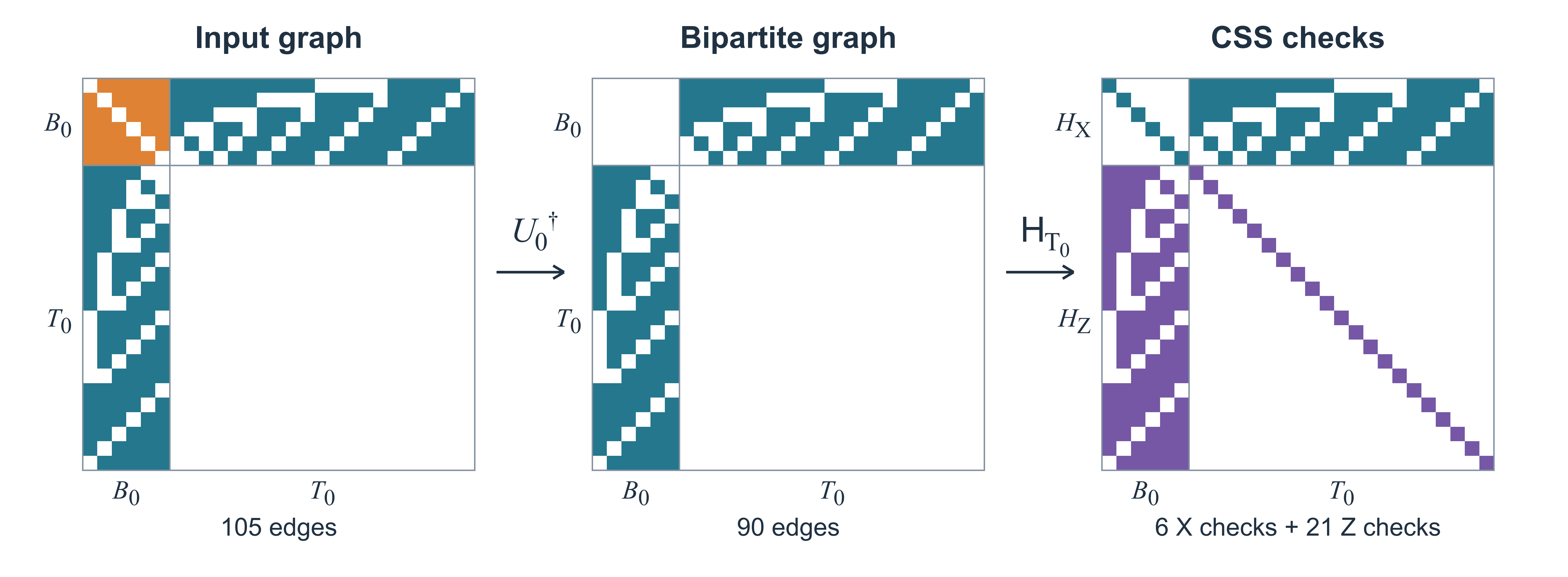}
\caption{Conversion of the 27-qubit graph-state seed to a pure CSS state. The first two
panels show the adjacency matrices of \(G_{\rm clique}\) and
\(G_{\rm bip}\), with rows and columns ordered as \(B_0,T_0\).
Orange entries are the bottom-clique edges removed by the local rotation \(U_0^\dagger\) of
Eq.~\eqref{eq:example-unitary}. Blue entries are the incidence edges.
After Hadamards on \(T_0\), the six \(X\) checks and twenty-one \(Z\) checks in
the last panel fix a pure CSS state. To obtain the \([[27,1,3]]\) CSS code,
we first change the \(Z\)-check basis to \(H_0\) and the twenty checks
in Eq.~\eqref{eq:intrinsic-z-checks}, then remove \(H_0\).}
\label{fig:strict-separation}
\end{figure*}

\subsection{Stabilizer outputs and logical gates from~coset~phases}
\label{subsec:coset-phases}

Given independent CSS generators for \(\mathcal D\), we can choose a
Pauli operator \(P\) that anticommutes with exactly those generators
that have sign \(-1\) [Eq.~\eqref{eq:output-sign-correction}].
The conjugated generators then all have sign \(+1\), and
\(PWP^\dagger\) is still a product of diagonal single-qubit gates.
We work in this basis throughout the proof.

Let \(C_X\) and \(C_Z\) be the \(X\)- and \(Z\)-check spaces of \(\mathcal D\),
respectively, and let \(r_X=\dim C_X\). The computational support
of \(\mathcal D\) is \(C_Z^\perp\). Choose matrices \(G,L\)
whose columns are a basis of \(C_X\) and a complementary basis in
\(C_Z^\perp\), respectively. The logical computational basis of the CSS code is
\begin{equation}\label{eq:coset-encoding}
 |\mathbf b\rangle_{\mathcal D}=2^{-r_X/2}\sum_{\mathbf a\in\F^{r_X}}|G\mathbf a+L\mathbf b\rangle,
 \qquad \mathbf b\in\F^k .
\end{equation}
Here \(\mathbf a\) runs over stabilizer translations, and \(\mathbf b\) labels their
cosets. Write \(u_W(\mathbf a,\mathbf b)\) for the phase that a product of diagonal
single-qubit gates \(W\) gives the physical string \(G\mathbf a+L\mathbf b\). Put
\begin{equation}\label{eq:relative-logical-phase}
 g(\mathbf b)=u_W(0,\mathbf b),\qquad h(\mathbf a,\mathbf b)=u_W(\mathbf a,\mathbf b)/g(\mathbf b).
\end{equation}
A diagonal Clifford phase is the computational-basis phase of a diagonal
Clifford gate. In binary coordinates \(y\) it has the quadratic
form~\cite{dehaene}
\begin{equation}\label{eq:diagonal-clifford}
 d(y)=\mathrm{i}^{\sum_j \lambda_j y_j}(-1)^{\sum_{j<l}v_{jl}y_jy_l},
\end{equation}
up to a constant, with \(\lambda_j\in\mathbb Z/4\mathbb Z\) and
\(v_{jl}\in\F\). The linear terms give powers of \(\mathsf S\), and
each nonzero quadratic term gives a controlled-\(Z\) phase. Conversely, a diagonal
Clifford conjugates \(X_j\) to a Pauli, so \(d(y+e_j)/d(y)\) is a
fourth root of unity times a binary character. Multiplying these ratios
along successive bit flips gives Eq.~\eqref{eq:diagonal-clifford}.

The candidate output basis in Theorem~\ref{thm:coset-phase} is
\begin{equation}\label{eq:output-coset-basis}
 |\mathbf b\rangle_{\mathcal C}=2^{-r_X/2}\sum_{\mathbf a} h(\mathbf a,\mathbf b)|G\mathbf a+L\mathbf b\rangle .
\end{equation}

\begin{proof}[Proof of Theorem~\ref{thm:coset-phase}]
We extend the columns of \([G\ L]\) to an invertible binary matrix.
Its computational-basis permutation is a Clifford encoder taking
\(|\mathbf a,\mathbf b,0\rangle\) to \(|G\mathbf a+L\mathbf b\rangle\).
Applying the inverse encoder leaves the unused qubits in \(|0\rangle\).
On the remaining \(r_X+k\)
qubits each image basis vector has full support in \(\mathbf a\) at its own
fixed \(\mathbf b\), with amplitudes proportional to \(u_W(\mathbf a,\mathbf b)\).

Suppose the image is a stabilizer code. On these \(r_X+k\) qubits its
stabilizers have rank \(r_X\). A stabilizer fixes each basis vector, so
its \(X\) label can translate only \(\mathbf a\). A diagonal Pauli fixing
all basis vectors is the identity since their supports together cover
all strings. Projection of the stabilizer labels onto the \(\mathbf a\)
translations is therefore injective and, by rank, surjective.
For each \(i\) there is a signed stabilizer with translation \(e_i\).
Its action on amplitudes gives
\[
 \frac{u_W(\mathbf a+e_i,\mathbf b)}{u_W(\mathbf a,\mathbf b)}
   = \mathrm{i}^{\lambda_i}(-1)^{p_i\cdot \mathbf a+q_i\cdot \mathbf b}
\]
with \(\lambda_i\in\mathbb Z/4\mathbb Z\) and binary rows \(p_i,q_i\).
For fixed \(\mathbf b\), we obtain \(\mathbf a\) from the zero string
by flipping the bits with \(a_i=1\) in increasing order of \(i\).
Just before bit \(i\) flips, only coordinates
\(j<i\) can contribute to \(p_i\cdot\mathbf a\). Multiplying the
ratios along this path gives
\[
 h(\mathbf a,\mathbf b)=
 \mathrm{i}^{\sum_i\lambda_i a_i}
 (-1)^{\sum_i a_i\left(\sum_{j<i}(p_i)_j a_j+q_i\cdot\mathbf b\right)} .
\]
Thus the relative phase has the diagonal Clifford form in
Eq.~\eqref{eq:diagonal-clifford}.

Conversely, suppose \(h\) is a diagonal Clifford phase. Applying the
corresponding Clifford gate to the translation and logical registers
of \(|+\rangle^{\otimes r_X}|\mathbf b\rangle|0\rangle\) and then
applying the binary encoder gives the states
\(|\mathbf b\rangle_{\mathcal C}\) in Eq.~\eqref{eq:output-coset-basis}.
They therefore form the logical computational basis of a Clifford
encoding.
Restoring the phase on each coset gives
\[
 W|\mathbf b\rangle_{\mathcal D}
 = g(\mathbf b)|\mathbf b\rangle_{\mathcal C}.
\]
These vectors span \(W\mathcal D\), and the displayed action is diagonal
Clifford exactly when \(g\) has the form in Eq.~\eqref{eq:diagonal-clifford}.
Replacing either encoder by another Clifford encoder only composes
the gate with a logical Clifford. Whether the gate is non-Clifford is
therefore independent of these choices.
\end{proof}

Preserving the original CSS code requires \(h=1\), so the phase is
constant within each coset~\cite{huDiagonal}. A diagonal Clifford
phase \(h\) suffices for a stabilizer image, and its ratio along each
elementary translation gives a signed output check.
For transversal powers of \(\mathsf T=\diag(1,e^{\mathrm{i}\pi/4})\),
the image is a stabilizer code exactly when all weighted overlaps of
orders one through three involving a translation column of \(G\) are
even, while preserving the original CSS code requires divisibility by
\(8\), \(4\), and \(2\) at the respective orders
(Appendix~\ref{app:phase-tests}).
For example, \(\mathsf T^{\otimes27}\) maps the CSS code derived from the seed
in Fig.~\ref{fig:strict-separation} to a different stabilizer code.

\subsection{Encoded magic-state preparation by code switching}
\label{subsec:transversal-witnesses}

A single transversal \(\mathsf T\) layer maps the logical \(|+\rangle\)
state of the \([[27,1,3]]\) CSS code directly to the logical
\(\mathsf T^\dagger|+\rangle\) magic state in the output code,
\[
 \mathsf T^{\otimes27}|+\rangle_{\mathcal D_{27}}
 =\frac{|0\rangle_{\mathcal C_{27}}+
 e^{-\mathrm{i}\pi/4}|1\rangle_{\mathcal C_{27}}}{\sqrt{2}} .
\]
The Pauli representative of logical \(X\) in each code fixes the relative
phase of its two basis states. Appendix~\ref{subsec:code-examples} gives
these representatives and the signed checks of both codes.

The construction starts from the 27-qubit graph-state pair of
Tsimakuridze and G\"uhne~\cite{tg}.
In the bipartite graph underlying the CSS input,
six bottom vertices form \(B_0\), and each of the
21 top vertices in \(T_0\) is joined to the four- or five-element
subset of \(B_0\) that labels it. Adding all edges within \(B_0\)
introduces a quadratic sign and gives a graph state with no
LC-equivalent CSS representative. In Fig.~\ref{fig:strict-separation},
\(U_0^\dagger\) maps the clique state to the bipartite graph state,
and Hadamards on \(T_0\) give the CSS state. In this Hadamard basis,
the rotation \(U_0\) from the bipartite graph state to the clique state acts as
\(\HH_{T_0}U_0\HH_{T_0}=\mathsf T^{\otimes27}\).

Each transformed seed state is fixed by the \(Z\) check \(H_0\) and
the 26 independent checks of the corresponding code in
Eq.~\eqref{eq:intrinsic-27-checks}. Releasing \(H_0\) encodes one
qubit, labelled by its eigenvalue \((-1)^b\).
The \([[30,2,3]]\) and \([[34,5,3]]\) extensions of
the \([[27,1,3]]\) pair retain this qubit, and in all three pairs neither
code factors across a nontrivial bipartition of the physical qubits
(Appendix~\ref{app:code-factorization}). Their logical label is \(\mathbf b=(b,\mathbf c)\),
where \(\mathbf c\in\F^{k-1}\) labels the remaining qubits, and
\(\mathbf a\in\F^6\) indexes the stabilizer translations. The layer
\(W=\mathsf T^{\otimes27}\otimes I^{\otimes(n-27)}\) acts only on the
original 27 wires, so the weight identity in Eq.~\eqref{eq:intrinsic-phase}
gives the same phase factors for all three CSS encodings \(\mathcal D_n\),
\begin{equation}\label{eq:witness-relative-phase}
 \begin{aligned}
 h(\mathbf a,b,\mathbf c)&=(-1)^{\sum_{i<j}a_i a_j+b\sum_i a_i},\\
 g(b,\mathbf c)&=e^{-\mathrm{i}\pi b/4}.
 \end{aligned}
\end{equation}
The clique contributes the phase \((-1)^{\sum_{i<j}a_i a_j}\). Flipping \(b\)
changes the sign of the phase ratio associated with each elementary
translation. Since \(h\) is a
diagonal Clifford phase, Theorem~\ref{thm:coset-phase} gives a
stabilizer image \(\mathcal C_n\). In the logical bases defined by
Eqs.~\eqref{eq:coset-encoding} and~\eqref{eq:output-coset-basis},
the remaining phase \(g\) gives
\begin{equation}\label{eq:code-changing-t}
 W|b,\mathbf c\rangle_{\mathcal D_n}
   =e^{-\mathrm{i}\pi b/4}|b,\mathbf c\rangle_{\mathcal C_n}.
\end{equation}
For all three pairs the logical gate in these bases is
\(\mathsf T^\dagger\otimes I^{\otimes(k-1)}\).
On the first logical qubit, conjugation by \(\mathsf T^\dagger\)
leaves \(Z\) unchanged and maps \(X\) to \((X-Y)/\sqrt{2}\).
The Pauli correlations therefore have rank \(r_{\rm log}=2k-1\)
(Proposition~\ref{prop:gate-correlations}). This rank is invariant under
independent logical Clifford changes of basis at the two ends.

To see why the output is not LC-equivalent to any CSS code,
consider its signed checks. A separating local projector
would have to express the bottom clique as a binary sum of edge sets.
In the 30- and 34-qubit extensions, the additional checks force the
coefficient of every new vertex in this sum to vanish
(Appendix~\ref{app:code-obstructions}). Only vertices in \(T_0\) can
contribute, each supplying six or ten edges from the pairs among its
four or five neighbors. Any binary sum of these sets has even weight,
whereas the bottom clique has fifteen edges. For the triorthogonal
27-qubit input, a diagonal Clifford correction maps the output code
space onto the original CSS code~\cite[Sec.~IV]{bravyiHaahDistillation}. The parity
obstruction implies that any such correction must couple physical
qubits. Propositions~\ref{prop:intrinsic-27}
and~\ref{prop:intrinsic-extensions} establish distance three for each
pair, so a fault on one wire remains correctable at the output.
\section{Conclusion}
\label{sec:conclusion}

In this work, we have shown that once we find a CSS code in a
local-unitary orbit, we can reach every other CSS code in that orbit
using local Clifford gates alone. The challenge is to find the first
one. Even when the orbit contains exponentially many stabilizer LC
classes, minimal stabilizer supports allow us to search for a CSS
representative directly by solving binary affine equations. The same
approach lets us test LU equivalence between two given stabilizer
codes. For any number of logical qubits, both algorithms construct
the physical gates in polynomial time whenever a conversion exists.

Fixing the input and output codes still leaves open how the physical
gates act on the encoded information. Allowing a transversal
diagonal gate to change the encoding gives us additional freedom in
designing its logical action. We can use the relative phases within
each coset to change the stabilizer checks while controlling the
logical operation through the phases of the coset representatives.

We can thus prepare an encoded magic state by switching codes.
In our constructions, a single transversal
\(\mathsf T\) layer takes an encoded \(|+\rangle\) directly to
\(\mathsf T^\dagger|+\rangle\) in the new encoding. The switch preserves
the distance and all correctable erasure patterns, even though no
choice of local Pauli axes makes the output code CSS.

Our constructions increase the number of logical qubits while keeping
the distance fixed. A natural next step is to determine how fast the
distance can grow at a nonvanishing encoding rate when neither code
factors into smaller codes on disjoint sets of qubits. The goal is to improve on the rate--distance tradeoffs of CSS
codes with code-preserving transversal \(\mathsf T\)
gates~\cite{willsTransversalT,linAddressableT} while keeping the same
constraints on the physical layer and its logical action.
\begin{acknowledgments}
This work was supported by NSF grants 1941583, 2346089, 2402861,
2522101, and 2615830.
\end{acknowledgments}
\declaration{Data Availability}
The code repository~\cite{luCssSoftware} contains implementations of
both algorithms, generators for the three example code pairs, and the
scripts and results for verifying their distances and logical gates.

\declaration{AI Use Disclosure}
The author used OpenAI Codex (\texttt{gpt-6.2-astra}) to assist with code
implementation, debugging, and verification of the computational examples.
During manuscript revision, suggestions from Codex were reviewed and
selectively adopted to improve clarity and flow.
The author specified the algorithms and verification criteria,
reviewed the generated code and computational results, and takes
responsibility for the manuscript and its conclusions.

\renewcommand{\bibsection}{\section*{References}}
\onecolumngrid
\appendix
\setsectionreferences
\renewcommand{\theequation}{\Alph{section}\arabic{equation}}
\section{Signed tableaux and local transformations}
\label{app:signs}

We use interleaved Pauli labels with the Hermitian phase
convention~\eqref{eq:pauli-convention} and the Clifford right
action~\eqref{eq:clifford-row-action}.

\subsection{Clifford conjugation and signed row products}

Write \(\mathsf S=Z(\pi/2)=\diag(1,\mathrm{i})\).
Table~\ref{tab:local-cliffords} fixes a physical representative of
each invertible binary \(2\times2\) map, following
Ref.~\cite[Appendix~B]{lcCSS}. Products of physical gates act
rightmost first, whereas their row-action matrices satisfy
\(Q_{L_1L_2}=Q_{L_2}Q_{L_1}\).

\begin{table}[htbp]
\centering
\begin{tabular}{c c c c}
\hline
\(L\) & \(Q_L\) & \(LXL^\dagger\) & \(LZL^\dagger\)\\
\hline
\(I\) & \(\smallmat{1}{0}{0}{1}\) & \(X\) & \(Z\)\\
\(\HH\) & \(\smallmat{0}{1}{1}{0}\) & \(Z\) & \(X\)\\
\(\mathsf S\) & \(\smallmat{1}{1}{0}{1}\) & \(Y\) & \(Z\)\\
\(\HH\mathsf S\) & \(\smallmat{1}{1}{1}{0}\) & \(-Y\) & \(X\)\\
\(\mathsf S\HH\) & \(\smallmat{0}{1}{1}{1}\) & \(Z\) & \(Y\)\\
\(\HH\mathsf S\HH\) & \(\smallmat{1}{0}{1}{1}\) & \(X\) & \(-Y\)\\
\hline
\end{tabular}
\caption{Single-qubit Clifford gates realizing the six invertible
binary maps on Pauli labels. The rows of \(Q_L\) give the labels of
the displayed images of \(X\) and \(Z\). Their signs are tracked
separately.}
\label{tab:local-cliffords}
\end{table}

For a signed row \((-1)^\eta\sigma(s)\), conjugation on qubit \(i\)
has the following updates, evaluated on the bits before the gate:
\begin{align}
 \HH_i:\quad &(x_i,z_i)\longmapsto(z_i,x_i),
 &\eta&\longmapsto\eta+x_i z_i,\label{eq:app-h-sign}\\
 \mathsf S_i:\quad &(x_i,z_i)\longmapsto(x_i,z_i+x_i),
 &\eta&\longmapsto\eta+x_i z_i.\label{eq:app-s-sign}
\end{align}
The sign changes account for
\(\HH Y\HH=-Y\) and \(\mathsf S Y\mathsf S^\dagger=-X\).
For a product of gates, these updates follow the order in which
the gates act.

For row multiplication, we write a label \(s\) in terms of its
\(X\) and \(Z\) bits \(x,z\).
For another label \(s'\) with bits \(x',z'\), define the integer
\[
 \kappa(s,s')=\nu(s)+\nu(s')-\nu(s+s')+2z\cdot x',
 \qquad \nu(s)=\sum_i x_i z_i.
\]
Here \(s+s'\) is the binary sum, but every dot product and every
\(\nu\) in this formula is evaluated over the integers.
Commuting \(Z^z\) past \(X^{x'}\) gives
\(\sigma(s)\sigma(s')=\mathrm{i}^{\kappa(s,s')}\sigma(s+s')\).
For commuting rows, \(\kappa(s,s')\) is even, and the product has
sign bit
\begin{equation}\label{eq:app-row-product}
 \eta+\eta'+\frac{\kappa(s,s')}{2}\pmod2.
\end{equation}

More generally, let the commuting input rows have labels \(s_j\),
with \(X\)- and \(Z\)-bit vectors \(\mathbf x_j,\mathbf z_j\), and signs \(\eta_j\).
For binary coefficients \(w_j\), put
\(s(w)=\sum_j w_j s_j\). Multiplication in increasing row order
gives the sign
\begin{equation}\label{eq:app-row-combination}
\begin{split}
 \eta(w)={}&\sum_j w_j\eta_j\\
 &+\frac12\left[
   \sum_j w_j\nu(s_j)-\nu(s(w))
   +2\sum_{i<j}w_iw_j \mathbf z_i\cdot\mathbf x_j
 \right]\pmod2.
\end{split}
\end{equation}
The quantity in brackets is even because the selected rows commute.
The cross terms arise when each selected \(Z\) string passes the later
\(X\) strings.

\subsection{Signs for the vectorized code projector and its marginals}
\label{app:canonical-tableau}

To verify independence of the generators in Eq.~\eqref{eq:doubled-generators},
consider a binary relation among their labels and restrict it to
register \(A\). Its image in
\(S^{\perp_s}/S\) is a relation among the \(2k\) logical basis classes,
so all logical coefficients vanish. Independence of the original
\(r\) stabilizers then makes the remaining coefficients vanish on
each register separately. The total rank is \(2r+2k=2n\).
Since the normalized vector \(|\Psi_{\mathcal C}\rangle\) is fixed by all
generators, their signed group does not contain \(-I\).

Complex conjugation in the computational basis satisfies
\begin{equation}\label{eq:app-conjugate-sign}
 \sigma(s)^*=(-1)^{\nu(s)}\sigma(s).
\end{equation}
Thus a generator \(g=(-1)^\eta\sigma(s)\) contributes signs
\(\eta\) and \(\eta+\nu(s)\pmod2\) to \(g\otimes I\) and
\(I\otimes g^*\), respectively, in
Eq.~\eqref{eq:doubled-generators}. If a Hermitian logical
representative has label \(l\), then its doubled operator
\(\bar P\otimes\bar P^*\) has label \((l,l)\) and sign
\(\nu(l)\pmod2\): the chosen sign of \(\bar P\) occurs twice
and cancels. The doubled label concatenates register \(A\) and
register \(B\), with interleaved coordinates within each register.

After the output tableau has been reduced to independent pure
checks, let \(\widehat\eta_X,\widehat\eta_Z\) be their sign columns.
Let the rows of \(K_X\) and \(K_Z\) form bases of the combinations of
the respective checks that act trivially on the reference register.
Products within one pure Pauli type have no additional Pauli phase,
so the physical checks in Eq.~\eqref{eq:marginal-checks} have signs
\begin{equation}\label{eq:app-marginal-signs}
 \eta_X=K_X\widehat\eta_X,\qquad
 \eta_Z=K_Z\widehat\eta_Z.
\end{equation}
These sign bits give the right-hand side of Eq.~\eqref{eq:output-sign-correction}
for the Pauli correction that makes all the chosen generators positive.
\section{Legal multiplicities, componentwise anchors, and single-qubit references}
\label{app:algorithm}

\subsection{From incidence congruences to legal edge changes}
\label{app:incidence}

Let \(A_0\) satisfy the fixed-cover conditions in Eq.~\eqref{eq:cover-geometry}
and write \(q=2^\ell\) at level \(\ell\ge1\). Choose integer representatives of the
multiplicities \(s_x\in\mathbb Z/q\mathbb Z\). For \(T\subseteq V\),
define the weighted common-neighbor count
\[
 c_{\mathbf s}(T)=\sum_{\substack{x\in V_X\\T\subseteq N_{A_0}(x)}}s_x.
\]
The admissible multiplicities form a module
\(\mathcal K_\ell\subseteq(\mathbb Z/q\mathbb Z)^{V_X}\).
For subsets \(T\subseteq V_Z\), its incidence conditions are
\begin{align}
 c_{\mathbf s}(T)&\equiv0\pmod{2^{\ell-1}},
 &&|T|=2,\label{eq:app-pair-incidence}\\
 c_{\mathbf s}(T)&\equiv0\pmod{2^{\ell-|T|+2}},
 &&3\le |T|\le\ell+1.\label{eq:app-higher-incidence}
\end{align}
These are the generalized-complementation conditions of
Ref.~\cite[Definitions~1--2]{cp}, restricted to the prescribed
independent set \(V_X\); see also
Ref.~\cite[Definition~2.2 and Lemma~2.4]{z}.
Any set containing a vertex outside \(V_Z\) has zero
common-neighbor count from \(V_X\), by
Eq.~\eqref{eq:cover-geometry}. At \(\ell=1\), the pair condition is vacuous.

The associated edge matrix is
\begin{equation}\label{eq:app-edge-map}
 f_\ell(\mathbf s)_{ij}=\frac{2c_{\mathbf s}(\{i,j\})}{q}\pmod2
 \quad(i,j\in V_Z,\ i\ne j),
\end{equation}
with zero entries elsewhere and zero diagonal.
The pair condition makes the quotient integral. Changing an
integer lift of \(\mathbf s\) by \(q\mathbf v\) changes that quotient by an even
integer. Consequently \(f_\ell\) is well-defined and, for
\(\mathbf s,\mathbf s'\in\mathcal K_\ell\) and \(c\in\mathbb Z/q\mathbb Z\), satisfies
\begin{equation}\label{eq:app-edge-additive}
 f_\ell(\mathbf s+\mathbf s')=f_\ell(\mathbf s)+f_\ell(\mathbf s'),\qquad
 f_\ell(c\mathbf s)=(c\bmod2)f_\ell(\mathbf s).
\end{equation}
In particular, \(\mathcal E_\ell=f_\ell(\mathcal K_\ell)\).

The conditions can also be read directly from the rotation phase.
For fixed computational bits \(y\) outside \(V_X\), the \(X\)
eigenvalue at \(x\in V_X\) is
\((-1)^{\bigoplus_{z\in N_{A_0}(x)}y_z}\). The unitary
in Eq.~\eqref{eq:legal-unitary} contributes
\(\exp(\mathrm{i}\pi Q_{\mathbf s}(y)/q)\), where
\begin{equation}\label{eq:app-phase-expansion}
\begin{split}
 Q_{\mathbf s}(y)
 &=\sum_{x\in V_X}s_x
   \left(\bigoplus_{z\in N_{A_0}(x)}y_z
                -\sum_{z\in N_{A_0}(x)}y_z\right)\\
 &=\sum_{\substack{T\subseteq V_Z\\|T|\ge2}}
      (-2)^{|T|-1}c_{\mathbf s}(T)\prod_{z\in T}y_z .
\end{split}
\end{equation}
The second equality is the integer multilinear expansion of
binary parity. The pair coefficients reduce modulo \(2q\) to
\(q f_\ell(\mathbf s)_{ij}\); every higher coefficient vanishes modulo
\(2q\) by Eq.~\eqref{eq:app-higher-incidence}, or automatically
when \(|T|\ge\ell+2\). The resulting phase adds the edges \(f_\ell(\mathbf s)\).
For the converse, the coefficient \(p_T\) of \(\prod_{v\in T}y_v\)
in any multilinear polynomial \(\mathcal P\) is recovered by
\begin{equation}\label{eq:fp-mobius}
 p_T=\sum_{J\subseteq T}(-1)^{|T|-|J|}\mathcal P(1_J),
\end{equation}
where \(1_J\) is the binary string with support \(J\).
This identity holds modulo \(2q\). A graph phase with edge change
\(\Delta\) therefore requires pair coefficients \(q\Delta_{ij}\)
and zero higher coefficients modulo \(2q\) in \(Q_{\mathbf s}\).
These are exactly the incidence conditions with \(f_\ell(\mathbf s)=\Delta\).

Multiplying the pair congruences by \(2\) and each higher-order
congruence by \(2^{|T|-2}\) gives linear equations modulo \(q\).
Their kernel \(\mathcal K_\ell\) need not be free, as the kernel
\(\{0,2\}\) of \(2s=0\bmod4\) illustrates.
Theorem~\ref{thm:fp-edge-space} computes at most \(|V_X|\) generators
using weighted incidence closure~\cite{z}. By Eq.~\eqref{eq:app-edge-additive},
their images span the edge space.

For LU-to-CSS, rejection in the affine stage has a binary certificate. For an
inconsistent system \(\mathsf A_{\rm aff}w=\beta\), elimination
gives a row \(\lambda^{\mathsf T}\) satisfying
\(\lambda^{\mathsf T}\mathsf A_{\rm aff}=0\) and
\(\lambda^{\mathsf T}\beta=1\). One such row certifies rejection on a
component with \(r_\Delta>0\). For \(r_\Delta=0\), both anchor branches need a
certificate.

\subsection{Why anchors must be imposed componentwise}
\label{app:anchors}

Let \(G\) be the six-vertex wheel, with hub \(1\) and rim cycle
\(2,3,4,5,6,2\). Its base preservation system
\eqref{eq:graph-base} has exactly the solutions
\begin{equation}\label{eq:app-wheel}
 u=(1,1,1,1,1,1),\qquad
 a=(\alpha,\alpha+1,\alpha+1,\alpha+1,\alpha+1,\alpha+1),
 \quad\alpha\in\F.
\end{equation}
Indeed, two nonadjacent rim vertices have common neighbors
consisting of the hub and their intermediate rim vertex.
Their equations force all \(u_i\) equal. Summing the five
adjacent-rim equations then gives \(u_1=1\). Each such equation
now makes the two rim \(a_i\) equal, and the hub--rim equations
give the opposite value at the hub. Substitution verifies all
remaining equations.

Every vertex has odd degree, so \(b=Au=(1,1,1,1,1,1)\).
Thus all local idempotence defects \(u_i b_i\) are one.
The coefficient rank of the base system is eleven, but neither
anchor branch in Eq.~\eqref{eq:anchor-branches} is consistent.
This also gives an \(r_\Delta=0\) fixed-cover example. The minimal
supports \(\{1,2,3,4\}\) and \(\{1,4,5,6\}\) have, respectively,
the following nonidentity Pauli labels, with signs omitted:
\[
 \{ZZXZII,\ XYZYII,\ YXYXII\},\qquad
 \{ZIIZXZ,\ XIIYZY,\ YIIXYX\}.
\]
For the first set, a graph label \((x,xA)\) is supported there
precisely when \(x_5=x_6=0\) and \(x_2=x_4=x_1\).
The free coordinates \(x_1,x_3\) give dimension two; a rim
rotation gives the same dimension for the second set.
All three nonzero labels have the full indicated support,
so both sets are minimal.
Together they cover all vertices and give type \(\perp\) at
each vertex. Hence \(V_X=V_Z=\varnothing\) and
\(\mathcal E_\ell=\{0\}\).

Adding an isolated vertex \(7\) allows either solution in
Eq.~\eqref{eq:app-wheel} to be extended by \(u_7=b_7=0\) and \(a_7=1\).
All base equations and an anchor placed only at vertex \(7\)
are satisfied, although the defects on the wheel remain one.

\subsection{Testing LU and LC equivalence to CSS with one reference qubit for \texorpdfstring{\(k=1\)}{k=1}}
\label{app:k-one}

For \(k=1\), we can represent the code by a pure stabilizer state
with just one reference qubit. Choose independent signed stabilizers
\(g_1,\ldots,g_{n-1}\) of \(\mathcal C\) and a Hermitian logical pair
\(\bar X,\bar Z\), let \(|\bar0\rangle\) be the codeword with
\(\bar Z\) eigenvalue \(+1\), and put
\(|\bar1\rangle=\bar X|\bar0\rangle\). Define
\begin{equation}\label{eq:app-k-one-state}
 |\Phi_{\mathcal C}\rangle
 =\frac{|\bar0\rangle_A|0\rangle_R+
             |\bar1\rangle_A|1\rangle_R}{\sqrt2}.
\end{equation}
Its independent generators are
\[
 g_j\otimes I_R\quad(1\le j\le n-1),\qquad
 \bar X\otimes X_R,\qquad \bar Z\otimes Z_R,
\]
and its physical marginal is \(\Pi_{\mathcal C}/2\).

\begin{proposition}\label{prop:app-k-one}
For any choice of the logical pair in
Eq.~\eqref{eq:app-k-one-state}, the \([[n,1]]\) code
\(\mathcal C\) is LU-equivalent to a CSS code if and only if
\(|\Phi_{\mathcal C}\rangle\) is LU-equivalent to a pure CSS state.
The same equivalence holds with LU replaced by LC, and applies to
any pure stabilizer state on \(A\) and one reference qubit with
physical marginal \(\Pi_{\mathcal C}/2\).
\end{proposition}
\begin{proof}
If a physical LU \(U\) maps \(\mathcal C\) to a CSS code
\(\mathcal D\), choose pure logical \(X,Z\) representatives for
\(\mathcal D\). The corresponding state
\(|\Phi_{\mathcal D}\rangle\) is CSS. This state and
\((U\otimes I_R)|\Phi_{\mathcal C}\rangle\) have the same physical
marginal, so they differ by a unitary \(W_R\) on the reference
(uniqueness of purification)~\cite{wilde}. Since \(R\) is one qubit,
\(U\otimes W_R\) is local. Conversely, partial trace of any CSS
output gives \(\Pi_{\mathcal D}/2\) for a two-dimensional CSS code
\(\mathcal D\), by Lemma~\ref{lem:css-closure}. The factors on the
physical register convert \(\mathcal C\) to \(\mathcal D\).

For LC, the transformed stabilizer state correlates a logical
Pauli pair with an anticommuting reference Pauli pair. Choose pure
logical representatives \(\bar X_{\mathcal D},\bar Z_{\mathcal D}\);
their correlations are
\(\bar X_{\mathcal D}\otimes p_R,\bar Z_{\mathcal D}\otimes q_R\).
A reference Clifford sends the signed pair \(p_R,q_R\) to \(X_R,Z_R\),
making the joint state CSS. Partial trace proves the reverse.
For any two pure stabilizer states on \(A,R\) with the same marginal
\(\Pi_{\mathcal C}/2\) on \(A\), matching the reference Pauli pairs gives
a reference Clifford between them.
\end{proof}

Zhang used one reference qubit for \(k=1\) code equivalence~\cite[Corollary~4.8]{z}.
With \(k>1\) reference qubits, the unitary relating two pure states
with physical marginal \(\Pi_{\mathcal C}/2^k\) can couple the reference
qubits. For the vectorized code projector, Eq.~\eqref{eq:covariance}
gives the reference action \(U^*\), a product whenever \(U\) is.
\section{Code constructions and tests for transversal diagonal gates}
\label{app:separation}

Here \(\mathcal C_n\) denotes the input to the LU-to-CSS problem
and \(\mathcal D_n\) its CSS representative. The transversal gate of
Sec.~\ref{sec:examples} acts in the reverse direction, from
\(\mathcal D_n\) to \(\mathcal C_n\).

\subsection{A stabilizer state that is LU-equivalent but not LC-equivalent to CSS}
\label{subsec:strict-separation}

Consider the 27-qubit construction of Tsimakuridze and
G\"uhne~\cite{tg}. Let \(B_0=\{1,\ldots,6\}\) be a set of six
vertices and introduce
\[
 T_0=\{t_J:J\subseteq B_0,\ |J|\in\{4,5\}\}.
\]
There are \(\binom64+\binom65=21\) vertices in \(T_0\).
We call the vertices in \(B_0\) bottom vertices and those in \(T_0\) top vertices.
Join \(i\in B_0\) to \(t_J\) exactly when \(i\in J\), and write
\(F\in\F^{6\times21}\) for this incidence matrix. In the coordinate
order \(B_0,T_0\), the resulting bipartite graph and the input graph
have adjacency matrices
\begin{equation}\label{eq:example-adjacencies}
 A_{\rm bip}=\begin{pmatrix}0&F\\F^{\mathsf T}&0\end{pmatrix},
 \qquad
 A_{\rm clique}=A_{\rm bip}+\Delta_0,
\end{equation}
where \(\Delta_0\) adds all fifteen edges within \(B_0\).
The two graphs have 90 and 105 edges, respectively.
Figure~\ref{fig:strict-separation} shows the conversion from the
clique input to a CSS state through the bipartite graph.

An explicit local unitary relating the two graph states is
\begin{equation}\label{eq:example-unitary}
 \begin{aligned}
 U_0&=
 \prod_{t\in T_0}X_t(\pi/4)
 \prod_{i\in B_0}Z_i(-15\pi/4)
 \\
 &=
 \prod_{t\in T_0}X_t(\pi/4)
 \prod_{i\in B_0}Z_i(\pi/4).
 \end{aligned}
\end{equation}
This unitary maps \(|G_{\rm bip}\rangle\) to
\(|G_{\rm clique}\rangle\).
Returning with \(U_0^\dagger\)
and then applying \(\HH_{T_0}\) gives the pure CSS state whose checks
have sign \(+1\) and binary check matrices
\begin{equation}\label{eq:example-css-checks}
 H_X=[I_6\mid F],\qquad
 H_Z=[F^{\mathsf T}\mid I_{21}].
\end{equation}
Their ranks are six and twenty-one, and \(H_XH_Z^{\mathsf T}=0\).

The two graph states are not LC-equivalent~\cite{tg}.
If \(|G_{\rm clique}\rangle\) had an LC-equivalent CSS representative,
that representative and \(\HH_{T_0}|G_{\rm bip}\rangle\) would be
LU-equivalent CSS states. By Theorem~\ref{thm:css-lu-implies-lc}, they would
then be LC-equivalent, contradicting the known inequivalence of
\(|G_{\rm clique}\rangle\) and \(|G_{\rm bip}\rangle\). Hence
\begin{equation}\label{eq:strict-separation}
 |G_{\rm clique}\rangle
 \in\mathcal O_{\mathrm{LU}}(\mathrm{CSS})
       \setminus\mathcal O_{\mathrm{LC}}(\mathrm{CSS}),
\end{equation}
where the orbit of a family denotes the union of its members' orbits.
Appendix~\ref{subsec:seed-lc-obstruction} verifies the LC exclusion
directly from the local-projector equations.
Claudet's result that LU
equivalence implies LC equivalence for pure stabilizer states on at
most 26 qubits~\cite[Corollary~1]{cl27} also makes 27 the smallest
possible number of qubits for this separation among pure stabilizer states.

\subsection{The clique phase and a fixed MLS cover}

For the clique change \(\Delta_0\), take \(\ell=2\), \(q=4\),
and multiplicity one on every vertex of \(T_0\).
Each bottom vertex has fifteen top neighbors,
so Eq.~\eqref{eq:legal-unitary} gives \(U_0\) in
Eq.~\eqref{eq:example-unitary}.
To see the added clique phase, condition on the bottom bit string
\(y\in\{0,1\}^6\). The top qubit \(t_J\) is an \(X\) eigenstate
with eigenvalue \((-1)^{\bigoplus_{i\in J}y_i}\).
Writing \(w=|y|\), the total phase from \(U_0\) is
\[
 \exp\!\left[\frac{\mathrm{i}\pi}{4}\bigl(f(w)-15w\bigr)\right],
 \qquad
 f(w)=\sum_{\substack{J\subseteq B_0\\|J|\in\{4,5\}}}
           \left(\bigoplus_{i\in J}y_i\right).
\]
The incidence family is invariant under permutations of \(B_0\), so
\(f\) depends only on \(w\). For \(w=0,\ldots,6\), its values are
\(0,15,10,9,12,11,6\). They satisfy
\begin{equation}\label{eq:example-phase}
 f(w)-15w\equiv4\binom w2\pmod8.
\end{equation}
The phase is therefore \((-1)^{\binom w2}\), exactly the phase
introduced by the clique on \(B_0\).

The supports \(\{t_J\}\cup J\) of the top graph generators form an MLS
cover of either graph.
Deleting any one column of \(F\) leaves rank six: the six
five-subset columns are independent, and if one is deleted, a
four-subset column containing its omitted vertex restores the rank.
For a stabilizer supported inside \(\{t_J\}\cup J\), the coordinates at
the other top vertices then force all bottom \(X\) coordinates to
vanish. Only that top vertex's graph generator remains, so the
support is minimal. Thus the Pauli axes determined by the cover give
\(V_X=T_0\), \(V_Z=B_0\), and \(V_\perp=\varnothing\).
These sets satisfy Eq.~\eqref{eq:cover-geometry} in the displayed
coordinate order. The level-two multiplicities embed at the level
in Eq.~\eqref{eq:level} by multiplication by \(2^{\ell-2}\).
With \(A_0=A_{\rm clique}\), the legal change
\(\Delta_0\) and the coordinates
\begin{equation}\label{eq:example-joint-solution}
 a_i=1\ (i\in B_0),\qquad
 a_t=0\ (t\in T_0),\qquad u=0
\end{equation}
satisfy Eq.~\eqref{eq:joint}. Here \(b=A_0u=0\), so the recovered
local projectors select \(X\) on \(B_0\) and \(Z\) on \(T_0\).
Their Clifford lift is precisely \(\HH_{T_0}\).

\subsection{The level-one and level-two edge images}

Let \(M_{\rm pair}\in\F^{15\times21}\) have rows indexed by
unordered pairs \(\{i,j\}\subseteq B_0\), columns indexed by
\(J\subseteq B_0\) of size four or five, and entries
\begin{equation}\label{eq:app-clique-incidence}
 (M_{\rm pair})_{\{i,j\},J}=
 \begin{cases}1,&\{i,j\}\subseteq J,\\0,&\text{otherwise}.\end{cases}
\end{equation}
Ordinary local complementation at \(t_J\) toggles the edges of the clique on
\(J\), so the level-one edge image is \(\im M_{\rm pair}\).
Each column has weight six or ten. Hence every image has
even total edge parity.

In fact, \(\rank M_{\rm pair}=14\). To prove this, let
\(y\in\ker M_{\rm pair}^{\mathsf T}\), and write
\(\tau=\sum_{i<j}y_{ij}\) over \(\F\).
The sums of \(y\) over the cliques on
\(B_0\setminus\{i\}\), \(B_0\setminus\{j\}\), and
\(B_0\setminus\{i,j\}\) all vanish. Adding these three
identities counts an edge disjoint from \(ij\) three times, an edge
meeting \(ij\) at one endpoint once, and \(ij\) zero times. Over
\(\F\) this gives \(\tau+y_{ij}=0\). Thus \(y\) is constant on all fifteen
pairs. Conversely, the all-one vector annihilates every
column because their weights are even. The annihilator is
therefore one-dimensional, proving the rank claim and
\begin{equation}\label{eq:app-even-edge-space}
 \im M_{\rm pair}=
 \left\{\delta\in\F^{15}:\sum_{i<j}\delta_{ij}=0\right\}.
\end{equation}

At level two, give every top vertex multiplicity one.
A bottom pair has ten common top neighbors, and a bottom
triple has six. Both counts are even, so the vector is
admissible by Eqs.~\eqref{eq:app-pair-incidence}--\eqref{eq:app-higher-incidence}.
Its image has value \(10/2=1\pmod2\) on every bottom pair:
it is the clique vector \(\delta_0\) corresponding to
\(\Delta_0\). This vector has odd edge parity.
Moreover, multiplicity \(2\) at any single top vertex is
level-two admissible and realizes the corresponding
column of \(M_{\rm pair}\). Consequently
\begin{equation}\label{eq:app-full-edge-space}
 \mathcal E_1\cong\im M_{\rm pair},\quad
 \dim\mathcal E_1=14,\qquad
 \mathcal E_2\cong\F^{15},\quad
 \dim\mathcal E_2=15.
\end{equation}
The identification records only the bottom-pair entries of
the symmetric edge matrices.

Given \(\delta\in\F^{15}\), put \(p_\delta=\sum_{i<j}\delta_{ij}\in\F\).
Since \(\delta+p_\delta\delta_0\) has even parity, the equation
\(M_{\rm pair}v=\delta+p_\delta\delta_0\) has a solution over \(\F\).
Using the bit representatives of \(v_J\) and \(p_\delta\), we set
\begin{equation}\label{eq:app-explicit-preimage}
 s_{t_J}=2v_J+p_\delta\pmod4.
\end{equation}
Additivity in Eq.~\eqref{eq:app-edge-additive} proves that
this vector is admissible and realizes \(\delta\).
All these statements hold for either input adjacency,
since adding edges within \(B_0\) preserves every top
neighborhood.

\subsection{LC obstruction and ranks of the affine systems for the seed}
\label{subsec:seed-lc-obstruction}

To exclude every CSS target in the input's LC orbit, apply
Eq.~\eqref{eq:graph-base} directly to \(A_{\rm clique}\).
For the two top vertices indexed by \(B_0\setminus\{i\}\) and
\(B_0\setminus\{j\}\), it gives
\[
 \sum_{v\in B_0\setminus\{i,j\}}u_v=0.
\]
Comparing these equations makes all six bottom \(u_v\) equal.
A four-element and a five-element subset with intersection of size
three then force their common value to vanish.
On a top--bottom edge \(t_Ji\), the same preservation equation now
reduces to \(a_{t_J}+a_i=1\). Every pair of bottom vertices belongs
to a common \(J\), so all bottom \(a_i\) are equal.
Consequently, each bottom edge \(ij\) requires
\begin{equation}\label{eq:example-lc-obstruction}
 \sum_{J\supseteq\{i,j\}}u_{t_J}=1.
\end{equation}
Equivalently, \(M_{\rm pair} u_{T_0}=\delta_0\), which is impossible
by Eq.~\eqref{eq:app-even-edge-space} because \(\delta_0\) has odd
edge parity.

For either adjacency, Eq.~\eqref{eq:graph-base} has
54 unknowns, \(a,u\in\F^{27}\). In its homogeneous system,
the top--top equations force \(u_i=0\)
for all \(i\in B_0\). Each top--bottom edge equation
then gives \(a_{t_J}=a_i\), and the connected incidence
graph makes all 27 entries of \(a\) equal.
Top--bottom nonedge equations impose nothing further.
The remaining bottom-pair equations are exactly
\[
 M_{\rm pair}\,u_{T_0}=0.
\]
The free parameters are the common value of \(a\) and
\(u_{T_0}\in\ker M_{\rm pair}\), giving nullity \(1+(21-14)=8\) and
coefficient rank
\begin{equation}\label{eq:app-affine-rank}
 54-8=46.
\end{equation}

For \(A_{\rm bip}\), the assignment \(a_i=1\) on \(B_0\),
\(a_t=0\) on \(T_0\), and \(u=0\) solves the inhomogeneous
system. Its augmented rank remains 46. For \(A_{\rm clique}\),
the inconsistency proved above raises the augmented rank to 47.

\subsection{Error-correcting codes from the 27-qubit seed}
\label{subsec:code-examples}

Sarvepalli and Raussendorf used concatenation to construct larger
pairs of LU-equivalent pure stabilizer states in distinct LC
classes~\cite{sarvepalliRaussendorf}. Here we release one stabilizer
constraint of the 27-qubit seed to obtain a \([[27,1,3]]\) code,
then extend the construction to codes with additional logical qubits.

Applying \(\HH_{T_0}\) to the clique and bipartite seed states gives
\begin{equation}\label{eq:code-seed}
 \begin{gathered}
 |\chi\rangle=\HH_{T_0}|G_{\rm clique}\rangle,\qquad
 |\phi\rangle=\HH_{T_0}|G_{\rm bip}\rangle,\\
 |\chi\rangle=\mathsf T^{\otimes27}|\phi\rangle,\qquad
 \mathsf T=\diag(1,e^{\mathrm{i}\pi/4}).
 \end{gathered}
\end{equation}
For \(i\in B_0\) and \(J\subseteq B_0\) of size four or five, put
\begin{equation}\label{eq:intrinsic-seed-checks}
 \begin{aligned}
 A_i&=X_i\prod_{J\ni i}X_{t_J},\\
 G_i&=A_i\prod_{j\in B_0\setminus\{i\}}Z_j,\\
 H_J&=Z_{t_J}\prod_{i\in J}Z_i.
 \end{aligned}
\end{equation}
The \(G_i,H_J\) stabilize \(|\chi\rangle\), while the \(A_i,H_J\)
stabilize \(|\phi\rangle\), with positive generator signs.
Fix \(J_0=\{1,2,3,4\}\), write \(H_0=H_{J_0}\), and retain
the twenty pure \(Z\) checks
\begin{equation}\label{eq:intrinsic-z-checks}
 \mathcal Z_0=
 \{H_JH_0:|J|=4,\ J\ne J_0\}
 \cup\{H_J:|J|=5\}.
\end{equation}
The signed stabilizer groups of the two codes are
\begin{equation}\label{eq:intrinsic-27-checks}
 \begin{aligned}
 \mathcal S_{\mathcal C_{27}}
   &=\langle G_iH_0\ (i\in B_0),\ \mathcal Z_0\rangle,\\
 \mathcal S_{\mathcal D_{27}}
   &=\langle A_i\ (i\in B_0),\ \mathcal Z_0\rangle.
 \end{aligned}
\end{equation}
Adding \(H_0\) to either
group restores the corresponding seed state.

\begin{proposition}[A distance-three code LU-equivalent but not LC-equivalent to CSS]
\label{prop:intrinsic-27}
The codes \(\mathcal C_{27}\) and \(\mathcal D_{27}\) have parameters
\([[27,1,3]]\), and
\[
 (\mathsf T^\dagger)^{\otimes27}
 \Pi_{\mathcal C_{27}}\mathsf T^{\otimes27}
 =\Pi_{\mathcal D_{27}}.
\]
The code \(\mathcal C_{27}\) is not LC-equivalent to any CSS code.
\end{proposition}
\begin{proof}
Each group in Eq.~\eqref{eq:intrinsic-27-checks} has 26 independent
generators. Let \(\mathbf v_4\in\F^{21}\) indicate the fifteen four-subset
coordinates. An orthonormal basis of \(\mathcal D_{27}\) is
\begin{equation}\label{eq:intrinsic-css-basis}
 |\phi_b\rangle=2^{-3}\sum_{\mathbf a\in\F^6}
       |\mathbf a,F^{\mathsf T}\mathbf a+b\mathbf v_4\rangle,\qquad b\in\F.
\end{equation}
For \(w=|\mathbf a|\), counting odd intersections with four- and five-subsets
gives
\begin{equation}\label{eq:intrinsic-phase}
 |\mathbf a|+|F^{\mathsf T}\mathbf a+b\mathbf v_4|
 \equiv4\binom w2+15b+4bw\pmod8.
\end{equation}
Indeed, the four-subset contributions at \(w=0,\ldots,6\) are
\(0,10,8,6,8,10,0\), congruent to \(2w\) modulo four;
the total counts obey Eq.~\eqref{eq:example-phase}.
Consequently,
\begin{equation}\label{eq:intrinsic-basis-conversion}
 \mathsf T^{\otimes27}|\phi_b\rangle
 =e^{15\pi\mathrm{i}b/4}\overline X_0^{\,b}|\chi\rangle,\qquad
 \overline X_0=Z_{B_0}\prod_{|J|=4}X_{t_J}.
\end{equation}
Here \(Z_{B_0}=\prod_{i\in B_0}Z_i\). The operator \(\overline X_0\)
commutes with the checks of \(\mathcal C_{27}\) and anticommutes with
\(H_0\). Hence \(|\chi\rangle\) and \(\overline X_0|\chi\rangle\) lie in
opposite \(H_0\) eigenspaces and span \(\mathcal C_{27}\). On the CSS side
\(\prod_{|J|=4}X_{t_J}\) exchanges the two states of
Eq.~\eqref{eq:intrinsic-css-basis}. On the other side \(\overline X_0\)
exchanges \(|\chi\rangle\) and \(\overline X_0|\chi\rangle\).
These physical Paulis fix the relative phases in the logical bases
\[
 |b_L\rangle_{\mathcal D_{27}}=|\phi_b\rangle,\qquad
 |b_L\rangle_{\mathcal C_{27}}=\overline X_0^{\,b}|\chi\rangle,
\]
so the phase \(e^{15\pi\mathrm{i}b/4}=e^{-\mathrm{i}\pi b/4}\) is exactly the logical
\(\mathsf T^\dagger\).

For the distance, put
\[
 C_X=\{(\mathbf a,F^{\mathsf T}\mathbf a):\mathbf a\in\F^6\},\qquad
 C_Z^\perp=C_X+\langle(0,\mathbf v_4)\rangle.
\]
Here \(C_X,C_Z\) are the two check spaces of \(\mathcal D_{27}\).
Nonzero words of \(C_X\) have weight at least 12.
The weights of \((\mathbf a,F^{\mathsf T}\mathbf a+\mathbf v_4)\), for \(w=0,\ldots,6\),
are \(15,11,11,15,15,11,27\).
For any Pauli in the normalizer, its \(X\) label lies in \(C_Z^\perp\).
If that label is nonzero, the Pauli has weight at least 11.
A \(Z\)-type Pauli of weight one or two in the normalizer would give
a zero column or two equal columns of \([I_6\mid F]\).
Neither occurs. Finally,
\begin{equation}\label{eq:intrinsic-logical-z}
 \begin{aligned}
 \overline Z_0
 &=H_{\{1,2,3,4\}}H_{\{1,2,3,4,5\}}\\
 &=Z_5Z_{t_{\{1,2,3,4\}}}Z_{t_{\{1,2,3,4,5\}}}
 \end{aligned}
\end{equation}
is a weight-three logical Pauli: it commutes with the code checks
and anticommutes with the logical shift on the four-subset
coordinates. Hence \(d=3\) for \(\mathcal D_{27}\) and its LU image
\(\mathcal C_{27}\).
Appendix~\ref{app:code-obstructions} excludes LC-to-CSS by the
local-projector criterion of Lemma~\ref{lem:projector}.
\end{proof}

The six rows of \([I_6\mid F]\) and the logical \(X\) row
\((0,\mathbf v_4)\) form a triorthogonal matrix~\cite{bravyiHaahDistillation}.
Every pair of distinct rows overlaps on ten qubits and every triple
on six. Thus the CSS code \(\mathcal D_{27}\) falls within Nezami and
Haah's classification of triorthogonal codes with \(n+k\leq38\)~\cite{nezamiHaahClassification}.

To encode more logical qubits, we add \(p\in\{3,7\}\) qubits
\(q_1,\ldots,q_p\). Their neighborhoods in \(B_0\) are the first
\(p\) members of the ordered list
\begin{equation}\label{eq:intrinsic-new-neighborhoods}
 \begin{gathered}
 J_1=\{1,2\},\ J_2=\{2,3\},\ J_3=\{3,4\},\\
 J_4=\{4,5\},\ J_5=\{5,6\},\
 J_6=\{6,1\},\ J_7=\{1,4\}.
 \end{gathered}
\end{equation}
Let \(M_p\in\F^{6\times p}\) be their incidence matrix, and define
\[
 \begin{aligned}
 \widetilde A_i&=A_i\prod_{j:\,i\in J_j}X_{q_j},\\
 \widetilde G_i&=G_i\prod_{j:\,i\in J_j}X_{q_j},\\
 L_j&=Z_{q_j}\prod_{i\in J_j}Z_i.
 \end{aligned}
\]
The matrix \(R_p\) consists of the first \(p\) columns of
\begin{equation}\label{eq:intrinsic-parity-matrix}
 R=\begin{pmatrix}
 1&0&1&0&1&0&1\\
 0&1&1&0&0&1&1\\
 0&0&0&1&1&1&1
 \end{pmatrix},
\end{equation}
with the zero row removed when \(p=3\). Thus \(R_3\) has rank
\(r_3=2\) and \(R_7\) has rank \(r_7=3\). Each row \(w\) of \(R_p\) defines the check
\(L(w)=\prod_{j=1}^pL_j^{w_j}\).
The extended code groups are
\begin{equation}\label{eq:intrinsic-extended-checks}
 \begin{aligned}
 \mathcal S_{\mathcal C_{27+p}}
   &=\langle\widetilde G_iH_0,\ \mathcal Z_0,\ L(w)\rangle,\\
 \mathcal S_{\mathcal D_{27+p}}
   &=\langle\widetilde A_i,\ \mathcal Z_0,\ L(w)\rangle.
 \end{aligned}
\end{equation}
The indices range over \(i\in B_0\) and the rows \(w\) of \(R_p\).
The extended CSS code \(\mathcal D_{27+p}\) retains six independent
\(X\) checks. Each added qubit \(q_j\) appears in the two checks
indexed by the vertices in \(J_j\).
The new \(Z\) checks use the parity relations in
Eq.~\eqref{eq:intrinsic-parity-matrix}.

\begin{proposition}[Extensions to several logical qubits]
\label{prop:intrinsic-extensions}
For \(p=3,7\), Eq.~\eqref{eq:intrinsic-extended-checks} gives,
respectively, \([[30,2,3]]\) and \([[34,5,3]]\) stabilizer codes.
In the direction of conversion to CSS, \(\mathcal C_{27+p}\) maps
to \(\mathcal D_{27+p}\) under
\begin{equation}\label{eq:intrinsic-extended-lu}
 V_p=(\mathsf T^\dagger)^{\otimes27}\otimes I^{\otimes p},
\end{equation}
and neither \(\mathcal C_{30}\) nor \(\mathcal C_{34}\) is LC-equivalent to a CSS code.
\end{proposition}
\begin{proof}
There are \(26+r_p\) independent checks, so
\(k=(27+p)-(26+r_p)=1+p-r_p\).
Let \(E_p=\ker R_p\). An orthonormal basis of \(\mathcal D_{27+p}\) is
\begin{equation}\label{eq:intrinsic-extended-basis}
 \begin{aligned}
 |\phi_{b,c}^{(p)}\rangle
 &=2^{-3}\sum_{\mathbf a\in\F^6}
 |\mathbf a,F^{\mathsf T}\mathbf a+b\mathbf v_4\rangle\\
 &\hspace{3em}\otimes|M_p^{\mathsf T}\mathbf a+c\rangle,
 \end{aligned}
\end{equation}
where \(b\in\F\) and \(c\in E_p\subseteq\F^p\). In a fixed basis of \(E_p\),
the coordinates of the word \(c\) are the \(k-1\) logical bits \(\mathbf c\)
of Sec.~\ref{subsec:transversal-witnesses}.
For every \(c\), Eq.~\eqref{eq:intrinsic-phase} gives the phase acquired
by the first 27 qubits under \(V_p^\dagger\). The phase factors as
\(e^{15\pi\mathrm{i}b/4}(-1)^{f_b(\mathbf a)}\), where
\(f_b(\mathbf a)=\binom{|\mathbf a|}{2}+b|\mathbf a|\).
The operator \(\widetilde G_iH_0\) shifts \(\mathbf a\) to \(\mathbf a+e_i\) and
contributes the sign \((-1)^{\sum_{j\ne i}a_j+b}\), exactly the ratio
of the two phases. The diagonal checks in
Eq.~\eqref{eq:intrinsic-extended-checks} still fix every basis term.
Thus \(V_p^\dagger\) maps \(\mathcal D_{27+p}\) onto \(\mathcal C_{27+p}\)
by equality of dimensions. In the output basis with phases
\((-1)^{f_b(\mathbf a)}\), it implements logical \(\mathsf T^\dagger\)
on \(b\) and leaves the logical coordinates of \(c\) unchanged.

The computational support of the CSS code is
\[
 \begin{split}
 C_p=\bigl\{&(\mathbf a,F^{\mathsf T}\mathbf a+b\mathbf v_4,M_p^{\mathsf T}\mathbf a+c):\\
            &\mathbf a\in\F^6,\ b\in\F,\ c\in E_p\bigr\}.
 \end{split}
\]
A word with \((\mathbf a,b)\ne(0,0)\) has weight at least 11 on its
first 27 coordinates. Otherwise it is a word of \(E_p\), whose
minimum nonzero weight is three because the columns of \(R_p\)
are nonzero and distinct, and its first three columns sum to zero.
Thus every Pauli in the normalizer with a nonzero \(X\) label has
weight at least three. The columns of \([I_6\mid F\mid M_p]\) are also
nonzero and distinct: the new columns have weight two, whereas
the old columns have weights one, four, or five. Hence no \(Z\)-type Pauli
in the normalizer has weight one or two.
The operator \(X_{q_1}X_{q_2}X_{q_3}\) is a nontrivial logical
Pauli of weight three, so both codes have \(d=3\).
The common LC obstruction is proved in
Appendix~\ref{app:code-obstructions}.
\end{proof}

\subsubsection{Tensor factors across physical cuts}
\label{app:code-factorization}

Neither code in any of the three pairs factors as a tensor product of
subspaces on a nontrivial bipartition of the physical qubits. To see this
for the CSS code, its pure \(X\)-check space is generated by the rows
of \([I_6\mid F\mid M_p]\), with the last block omitted at \(p=0\).
If the code factored across a cut, each \(X\) check would act as a scalar
on each factor when restricted to that side. Its restricted binary label,
padded by zeros on the other side, would therefore also be an \(X\)-check
label. Restrict row \(i\) to the side opposite bottom qubit \(i\).
The restricted row vanishes on all six bottom qubits, so the identity
block forces it to vanish everywhere. Thus every qubit in row \(i\)
lies on the same side as \(i\). Any two bottom qubits share a
four-subset neighbor, and every other qubit occurs in a bottom row.
All qubits must lie on one side. The product unitary \(W\) preserves
factorization across each physical cut in both directions, so the
same conclusion holds for the other code.

\subsection{LC obstruction for the error-correcting codes}
\label{app:code-obstructions}

We prove the LC exclusions in Propositions~\ref{prop:intrinsic-27}
and~\ref{prop:intrinsic-extensions} together. Let \(p=0,3,7\). Use the
coordinate order
\(B_0,T_0,(q_1,\ldots,q_p)\), and let \(\Delta_B=\Delta_0[B_0,B_0]\) denote the clique adjacency on these six bottom vertices.
Write the \(X\) and \(Z\) parts of a stabilizer label of \(\mathcal C_{27+p}\) as columns.
Equations~\eqref{eq:intrinsic-27-checks} and~\eqref{eq:intrinsic-extended-checks} give
\begin{equation}\label{eq:app-code-labels}
 \begin{gathered}
 x=\begin{pmatrix}x_B\\ F^{\mathsf T}x_B\\ M_p^{\mathsf T}x_B\end{pmatrix},\qquad
 z=\begin{pmatrix}\Delta_B x_B+Fz_T+M_p z_q\\ z_T\\ z_q\end{pmatrix},\\
 x_B\in\F^6,\quad z_T\in\F^{21},\quad
 \mathbf v_4^{\mathsf T}z_T=\sum_{i=1}^6(x_B)_i,\quad
 z_q^{\mathsf T}\in\row R_p.
 \end{gathered}
\end{equation}
For \(p=0\), omit \(M_p,z_q,R_p\). In particular, a nonzero
\(X\) label has weight at least 12 on the original 27 coordinates,
by the weight count in Proposition~\ref{prop:intrinsic-27}.

Suppose a local map \(P\) satisfying Lemma~\ref{lem:projector} exists,
and write its blocks as in Eq.~\eqref{eq:local-block},
\[
 P_v=\begin{pmatrix}a_v&b_v\\
                     c_v&1+a_v\end{pmatrix}.
\]
The twenty checks in \(\mathcal Z_0\) have weight at most six and
cover all original coordinates. The added checks \(L(w)\) cover
every new coordinate and have weight at most ten. Applying \(P\)
to any of these pure \(Z\) labels gives an \(X\) label supported
on fewer than twelve coordinates, so that label must vanish.
Coverage therefore forces \(c_v=0\) at every coordinate.

We now apply the preservation condition to the generator
\(\widetilde G_iH_0\), or
\(G_iH_0\) when \(p=0\). Its bottom \(X\) label is the \(i\)th
unit vector. Equation~\eqref{eq:app-code-labels} consequently requires
\(a_{t_J}=a_i\) whenever \(i\in J\), and
\(a_{q_j}=a_i\) whenever \(i\in J_j\).
These incidences connect all coordinates, so all \(a_v\)
are equal. Replacing \(P\) by \(I+P\) if needed, assume
\(a_v=1\) everywhere.

For \(p>0\), the new-register \(Z\) column in the image of the \(i\)th
generator must satisfy
\[
 z_q^{\mathsf T}=\bigl(b_{q_1}(M_p)_{i1},\ldots,b_{q_p}(M_p)_{ip}\bigr)\in\row R_p.
\]
When \(p=7\), this vector has weight at most three, since each
bottom vertex has at most three new neighbors. Every nonzero
word of \(\row R_7\) has weight four, so the vector is zero.
As every new vertex has a bottom neighbor, all \(b_{q_j}=0\).
When \(p=3\), the nonzero words of \(\row R_3\) have weight two.
The endpoint vertices \(1,4\) first force
\(b_{q_1}=b_{q_3}=0\); vertex \(2\) then forces
\(b_{q_2}=0\).

It remains to examine bottom coordinate \(j\ne i\) in the image
of the \(i\)th generator. Its \(Z\) label there is zero, whereas
Eq.~\eqref{eq:app-code-labels}, with all new-register coefficients
zero, requires
\begin{equation}\label{eq:app-code-parity-obstruction}
 \sum_{J\supseteq\{i,j\}}b_{t_J}=1
 \qquad(\{i,j\}\subseteq B_0).
\end{equation}
This requires \(M_{\rm pair}b_{T_0}=\delta_0\), contrary to
Eq.~\eqref{eq:app-even-edge-space}. Lemma~\ref{lem:projector}
therefore excludes LC-to-CSS conversion for all three codes.

\subsection{Output checks and weighted overlaps}
\label{app:phase-tests}

For a general CSS input, flipping one translation bit in the coset
coordinates of Sec.~\ref{subsec:coset-phases} determines a signed
output check whenever the diagonal layer has a stabilizer image.

\begin{corollary}[Output checks and departure from the CSS class]
\label{cor:phase-checks}
Suppose \(h\) is a diagonal Clifford phase, as in Theorem~\ref{thm:coset-phase}.
For each translation coordinate
choose \(\lambda_i\in\mathbb Z/4\mathbb Z\) and a physical binary vector
\(z_i\) satisfying
\begin{equation}\label{eq:output-physical-derivative}
 \frac{h(\mathbf a+e_i,\mathbf b)}{h(\mathbf a,\mathbf b)}
 =\mathrm{i}^{\lambda_i}(-1)^{z_i\cdot(G\mathbf a+L\mathbf b)} .
\end{equation}
Writing \(G_{\cdot i}\) for column \(i\) of \(G\), the output checks are \(Z^z\) as \(z\) ranges over a basis of \(C_Z\),
together with \(\mathrm{i}^{\lambda_i}X^{G_{\cdot i}}Z^{z_i}\) for \(1\le i\le r_X\). Let \(S_h\) be their
binary label space. The output is not LC-equivalent to any CSS code
if and only if no local projector satisfies Eq.~\eqref{eq:projector-criterion}
for \(S_h\). The logical gate is non-Clifford if and only if \(g\) fails
Eq.~\eqref{eq:diagonal-clifford} up to a constant phase.
\end{corollary}

\begin{proof}
The phase ratio in Eq.~\eqref{eq:output-physical-derivative} is a
fourth root of unity times a binary character of \((\mathbf a,\mathbf b)\) by
Eq.~\eqref{eq:diagonal-clifford}. Since \([G\ L]\) has full column
rank, that character extends to a physical \(Z^{z_i}\), uniquely
modulo \(C_Z\). The ratio then shows that the stated Pauli takes each
summand of Eq.~\eqref{eq:output-coset-basis} to the one indexed by
\(\mathbf a+e_i\), including its phase. The diagonal checks fix the common
support. The translation columns are independent, giving
\(r_X+\dim C_Z=n-k\) independent checks in all. The two tests now
follow from Lemma~\ref{lem:projector}, Theorem~\ref{thm:css-lu-implies-lc},
and the logical action in Theorem~\ref{thm:coset-phase}.
\end{proof}

In the given physical axes, the output is CSS precisely when all
translations can be chosen as pure \(X\) checks with fixed signs.
Equivalently, \(h(\mathbf a,\mathbf b)=(-1)^{\eta_X\cdot \mathbf a}\)
for some \(\eta_X\in\F^{r_X}\).

\par\noindent\textit{Transversal powers of \(\mathsf T\).}

For \(W=\bigotimes_{v=1}^n\mathsf T^{m_v}\), with
\(\mathsf T=\diag(1,e^{\mathrm{i}\pi/4})\) and \(m_v\in\mathbb Z/8\mathbb Z\),
Theorem~\ref{thm:coset-phase} is a test of weighted overlaps.
Write \(y=(\mathbf a,\mathbf b)\). For a set \(I\) of columns of \([G\ L]\), their
weighted overlap is \(w_I=\sum_{v=1}^n m_v\prod_{i\in I}[G\ L]_{vi}\). Expanding the parity
on each physical wire gives \(u_W(\mathbf a,\mathbf b)=e^{\mathrm{i}\pi F_W(y)/4}\) with
\begin{equation}\label{eq:overlap-phase}
\begin{aligned}
 F_W(y)={}&\sum_i w_i y_i-2\sum_{i<j}w_{ij}y_iy_j\\
       &+4\sum_{i<j<l}w_{ijl}y_iy_jy_l\pmod 8 .
\end{aligned}
\end{equation}
Here subscripts on \(w\) denote subsets. Higher terms have coefficients
divisible by eight. The multilinear coefficients are unique modulo
eight by inclusion--exclusion on Boolean strings. In
\(F_W(\mathbf a,\mathbf b)-F_W(0,\mathbf b)\) only terms meeting a translation coordinate remain.
Equation~\eqref{eq:diagonal-clifford} requires their linear
coefficients to be even, their quadratic coefficients to be multiples
of four, and their cubic coefficients to vanish. Consequently the
output is a stabilizer code exactly when
\begin{equation}\label{eq:cross-overlaps}
 w_I=0\pmod 2,\qquad 1\le |I|\le3,\quad I\cap[r_X]\ne\varnothing ,
\end{equation}
where \([r_X]\) indexes the translation columns. When this condition
holds, a non-Clifford logical gate occurs precisely when at least one
overlap of order one, two, or three involving only logical columns is
odd. Its full phase is \(e^{\mathrm{i}\pi F_W(0,\mathbf b)/4}\).

For the original CSS code to be preserved, \(h=1\)~\cite{huDiagonal}.
The overlaps touching a translation column must then vanish modulo eight,
four, and two at orders one, two, and three, respectively. In the
Bravyi--Haah triorthogonal construction the distinct row pairs and triples
have even overlap, and odd-weight rows label logical qubits. The Clifford
correction that returns the block to its original encoding can include
controlled-\(Z\) gates~\cite[Lemma~2]{bravyiHaahDistillation}. Whether
the new checks admit a \emph{local} Clifford conversion to CSS is
decided by Corollary~\ref{cor:phase-checks}.
\section{Graph transformations and target axes for a fixed cover}
\label{app:fast-preprocessing}

\subsection{Supported label spaces and local moves}
\label{app:fp-spaces}

For \(L\subseteq V\), we compute a basis of \(\ker A[V\setminus L,L]\).
Extending each basis column by zeros outside \(L\) and transposing it
gives a row \(d\). The labels \((d,dA)\) form a
basis of \(S_A[L]\), since the kernel equation makes their \(Z\)
coordinates vanish outside \(L\). Stacking the rows \(d\) into a
matrix lets us compute all products \(dA\) in one matrix multiplication.
With ordinary elimination, the entire calculation takes \(O(N^3)\)
binary operations. Lemma~\ref{lem:fast-linear-algebra} gives the fast bound.

\subsubsection{Transport under complementations and pivots}
\label{app:fp-moves}

Write \(G\star v\) for local complementation at \(v\).
Let \(e_v\) denote the standard basis column at vertex \(v\).
For a row label \((d,z)\), put \(z=dA\) and \(b=Ae_v\).
The adjacency \(A^{\rm lc}\) of \(G\star v\) and the transported label satisfy
\begin{align}
 A^{\rm lc}&=A+bb^{\mathsf T}+\diag(b),\label{eq:fp-lc-graph}\\
 d'&=d+z_v e_v^{\mathsf T},&
 z'&=z+d\diag(b).\label{eq:fp-lc-label}
\end{align}
Since \(db=z_v\), \(b_v=0\), and
\(e_v^{\mathsf T}A^{\rm lc}=b^{\mathsf T}\), expansion gives \(d'A^{\rm lc}=z'\).
At the center the map is \((x,z)\mapsto(x+z,z)\); at an old
neighbor it is \((x,z)\mapsto(x,z+x)\).
Both are invertible and preserve whether a local label vanishes.
Thus they map \(S_A[L]\) onto \(S_{A^{\rm lc}}[L]\) for every \(L\).

After each move, we update all stored bases using the corresponding
local maps. With at most \(N\)
cover members and at most two rows per member, the adjacency,
bases, and types can be updated in \(O(N^2)\) operations.
The transformation from \(|G\rangle\) to \(|G\star v\rangle\) is realized up to global
phase by~\cite[Proposition~8, Eq.~(49)]{heinGraphEntanglement}
\begin{equation}\label{eq:fp-lc-unitary}
 U_{\star v}(G)=e^{-\mathrm{i}\pi X_v/4}
          \prod_{w\in N_G(v)}e^{\mathrm{i}\pi Z_w/4}.
\end{equation}
The ordered product of these single-qubit Clifford factors gives the
physical transformation.

For an edge \(uv\), the fixed-label pivot is
\begin{equation}\label{eq:fp-pivot}
 G\wedge uv=G\star u\star v\star u.
\end{equation}
Its net label action swaps \(X,Z\) at the endpoints and is the
identity elsewhere. Write \(A^{\rm piv}\) for the adjacency of \(G\wedge uv\). For distinct \(w,t\) outside the endpoints,
\begin{align}
 A^{\rm piv}_{wt}&=A_{wt}+A_{wu}A_{vt}+A_{wv}A_{ut},
       \label{eq:fp-pivot-outer}\\
 A^{\rm piv}_{uw}&=A_{vw},&A^{\rm piv}_{vw}&=A_{uw}.\label{eq:fp-pivot-ends}
\end{align}
The edge \(uv\) remains, and the diagonal is zero.

\subsection{Why generalized local complementations centered in \texorpdfstring{\(V_X\)}{V\_X} suffice}
\label{app:fp-coverage}

The argument starts from a connected graph of order \(N\ge3\)
satisfying Eq.~\eqref{eq:cover-geometry}.

\begin{lemma}[Axes constrained by a fixed cover]\label{lem:fp-axes}
A product unitary taking a connected graph state on \(N\ge3\)
qubits to a stabilizer state is Clifford at every type-\(\perp\)
vertex. At a vertex of type \(X\), \(Y\), or \(Z\), it maps the Pauli axis determined by the cover
to a signed target Pauli axis. The target has the same
type-\(\perp\) vertices relative to the same cover.
\end{lemma}
\begin{proof}
Marginal ranks determine the supported-space dimensions by
Eq.~\eqref{eq:supported-marginal-rank}, making minimal supports
LU invariant. Let \(L\) be a minimal support in the cover.
If \(\dim S[L]=1\), the reduced state on \(L\) is
\(2^{-|L|}(I+g_L)\). The reduced state of the target on \(L\)
has the same form with \(g_L\) replaced by a signed Pauli product
\(g'_L\). The local unitaries on \(L\)
must therefore conjugate each Pauli factor of \(g_L\) to the
corresponding factor of \(g'_L\) up to sign.
Two distinct covered axes at a vertex force a Clifford.

If \(\dim S[L]=2\), the three nonidentity labels
use all three axes at every vertex, by the injectivity of local restriction
established in Sec.~\ref{subsec:fixed-mls-cover}.
Local anticommutation forces \(|L|\) to be even. Size two would give
a pure Bell marginal and hence a disconnected factor, so \(|L|\ge4\).
Across \(\{u,v\}\mid L\setminus\{u,v\}\), write
\[
 2^{|L|}\rho_L-I=\sum_{j=1}^3 A_j\otimes B_j.
\]
The remaining Pauli tensors \(B_j\) are mutually orthogonal, so
the operator Schmidt support on \(u,v\) is the span of the three
matched Pauli products \(A_j\). Order their local axes so that
this span is the diagonal subspace of \(3\times3\) coefficient
matrices, in both source and target. If \(O_u,O_v\) describe
local conjugation, every
\((O_ue_j)(O_ve_j)^{\mathsf T}\) must be a rank-one diagonal matrix.
For each \(j\), the vectors \(O_ue_j\) and \(O_ve_j\) are therefore
supported on the same coordinate. Since the columns of each orthogonal
matrix form an orthonormal basis, both \(O_u\) and \(O_v\) are signed
permutation matrices. Hence both gates are Clifford.
Varying \(u,v\) covers all vertices of \(L\).

A signed permutation preserves the number of covered axes. At a
vertex with a single covered axis all its occurrences have the same
image under the local unitary. Applying the same argument to the
inverse map gives equality of the two type-\(\perp\) sets. The same local-axis
restriction appears in the proof of Lemma~5.2 of Ref.~\cite{z}.
\end{proof}

\begin{proof}[Proof of Theorem~\ref{thm:fixed-cover-coverage}]
The edge rule and the phase calculation in
Appendix~\ref{app:incidence} prove the first two assertions.
For the third, take a stabilizer state \(|\psi\rangle\) in the LU orbit of
\(|G_{A_0}\rangle\) and choose its phase so that \(U|G_{A_0}\rangle=|\psi\rangle\).
Lemma~\ref{lem:fp-axes} gives \(U=L_{\rm axes}R\), with scalar phases absorbed
into the local Clifford \(L_{\rm axes}=\bigotimes_v L_v\) and
\[
 R=\prod_{x\in V_X}X_x(\theta_x)
        \prod_{z\in V_Z}Z_z(\theta_z).
\]
Indeed, at a vertex \(v\in V_X\cup V_Z\), choose \(L_v\) with the same signed
image of the Pauli axis determined by the cover as \(U_v\). Then
\(L_v^\dagger U_v\) commutes with that Pauli and is, up to a phase,
a rotation about its axis. At a type-\(\perp\) vertex take
\(L_v=U_v\), so the residual gate is the identity.
For each \(x\in V_X\), the graph generator gives
\(X_x|G_{A_0}\rangle=Z_{N_{A_0}(x)}|G_{A_0}\rangle\), where
\(Z_{N_{A_0}(x)}=\prod_{z\in N_{A_0}(x)}Z_z\).
Expand each rotation as
\[
 X_x(\theta_x)
 =\frac{1+e^{\mathrm{i}\theta_x}}2 I
  +\frac{1-e^{\mathrm{i}\theta_x}}2 X_x.
\]
Since \(V_X\) is independent and \(N_{A_0}(V_X)\subseteq V_Z\), these
substitutions commute with the rotations and substitutions at every
other center. On a computational string \(y\in\{0,1\}^N\), the substituted
factor is \(1\) for even neighborhood parity and \(e^{\mathrm{i}\theta_x}\)
for odd neighborhood parity. Thus
\begin{equation}\label{eq:fp-real-ratio}
 \frac{\langle y|R|G_{A_0}\rangle}
      {\langle y|G_{A_0}\rangle}
 =\exp\!\left[
 \mathrm{i}\sum_{x\in V_X}\theta_x
       \bigoplus_{z\in N_{A_0}(x)}y_z
 +\mathrm{i}\sum_{z\in V_Z}\theta_z y_z\right].
\end{equation}
This ratio has unit modulus and depends only on the bits \(y_z\) with \(z\in V_Z\).
Put \(|\varphi\rangle=R|G_{A_0}\rangle\) and
\(\varphi(y)=\langle y|\varphi\rangle\).
Since \(L_{\rm axes}\) is Clifford,
\(|\varphi\rangle=L_{\rm axes}^\dagger|\psi\rangle\) is a stabilizer state.
The unit-modulus ratio above shows that it has full computational support. We derive its amplitudes
with the signed Pauli convention of Eq.~\eqref{eq:pauli-convention}.

Full computational support excludes a nonidentity diagonal
stabilizer, so projection of the label space onto its \(X\)
coordinates is an isomorphism. Choose the unique stabilizer with
\(X\) row \(e_v^{\mathsf T}\), and write
\[
 g_v=(-1)^{\eta_v}\mathrm{i}^{z_v^{(v)}}
       X_v\prod_wZ_w^{z_w^{(v)}}.
\]
Commutation gives \(z_v^{(u)}=z_u^{(v)}\) for \(u\ne v\).
The coefficient of \(|y+e_v\rangle\) in
\(g_v|\varphi\rangle=|\varphi\rangle\) therefore gives
\begin{equation}\label{eq:fp-amplitude-recurrence}
 \varphi(y+e_v)
 =(-1)^{\eta_v}\mathrm{i}^{z_v^{(v)}}
      (-1)^{\sum_w z_w^{(v)}y_w}\varphi(y),
\end{equation}
where \(y+e_v\) is binary addition and the exponent is an integer.
Iterating this recurrence from \(y=0\), with
\(\lambda_v=z_v^{(v)}+2\eta_v\bmod4\) and
\(b_{uv}=z_u^{(v)}=z_v^{(u)}\), gives
\begin{equation}\label{eq:fp-full-support-phase}
 \varphi(y)=\varphi(0)\,
 \mathrm{i}^{\sum_v\lambda_v y_v}(-1)^{\sum_{u<v}b_{uv}y_uy_v},
 \qquad\lambda_v\in\mathbb Z/4\mathbb Z,\quad b_{uv}\in\F.
\end{equation}
Equation~\eqref{eq:fp-real-ratio} at \(y=0\) fixes
\(\varphi(0)=2^{-N/2}\).

Set \(\Delta_{uv}=b_{uv}+(A_0)_{uv}\) over \(\F\) for \(u<v\),
extend symmetrically, and set the diagonal to zero. Dividing
Eq.~\eqref{eq:fp-full-support-phase} by the input graph amplitude
gives \(\mathrm{i}^{\sum_v\lambda_v y_v}(-1)^{\sum_{u<v}\Delta_{uv}y_uy_v}\).
For \(v\notin V_Z\), its value at \(e_v\) equals its value at zero,
so \(\lambda_v=0\pmod4\). If \(u\notin V_Z\) and \(v\ne u\), its
values at \(e_u+e_v\) and \(e_v\) are equal. Their quotient is
\(\mathrm{i}^{\lambda_u}(-1)^{\Delta_{uv}}=(-1)^{\Delta_{uv}}\), so
\(\Delta_{uv}=0\). Hence \(\Delta\) is supported on \(V_Z\times V_Z\),
and
\[
 R|G_{A_0}\rangle=L_{\rm diag}|G_{A_0+\Delta}\rangle,\qquad
 L_{\rm diag}=\prod_{z\in V_Z}Z_z(\lambda_z\pi/2).
\]
Absorb the Clifford \(L_{\rm diag}\) into \(L_{\rm axes}\). The residual
\(\widetilde R=L_{\rm diag}^\dagger R\) has angles \(\theta_x\) on \(V_X\)
and \(\widetilde\theta_z=\theta_z-\lambda_z\pi/2\) on \(V_Z\). It maps \(|G_{A_0}\rangle\)
directly to \(|G_{A_0+\Delta}\rangle\). Both graph phases are
one on a single-bit string. Evaluating the new ratio at \(e_z\)
therefore gives
\begin{equation}\label{eq:fp-linear-angle-cancellation}
 \widetilde\theta_z+\sum_{\substack{x\in V_X\\z\in N_{A_0}(x)}}\theta_x
       \equiv0\pmod{2\pi},\qquad z\in V_Z.
\end{equation}

Put \(\tau_x=\theta_x/\pi\) for \(x\in V_X\), and define integer-valued functions
\[
 f_x(y)=\bigoplus_{z\in N_{A_0}(x)}y_z
             -\sum_{z\in N_{A_0}(x)}y_z,\qquad
 Q_\Delta(y)=\sum_{i<j}\Delta_{ij}y_iy_j.
\]
The graph-phase condition is
\begin{equation}\label{eq:fp-real-phase}
 \sum_{x\in V_X}\tau_x f_x(y)\equiv Q_\Delta(y)\pmod2
 \qquad\text{for every Boolean }y.
\end{equation}

Fix the integers \(k_y\) given by the real solution, so that
\(\sum_x\tau_x f_x(y)=Q_\Delta(y)+2k_y\).
This consistent rational-coefficient linear system has a rational
solution \(\tau'\). Write its common denominator as \(2^{\ell'}d\), with
\(d\) odd. Then
\[
 \sum_xd\tau'_xf_x(y)=dQ_\Delta(y)+2dk_y
                \equiv Q_\Delta(y)\pmod2.
\]
Thus \(d\tau'_x=s_x/2^{\ell'}\) gives the same graph phase; pad to \(\ell'\ge1\)
if needed. Since every \(f_x(y)\) is even, reducing \(s_x\) modulo
\(2^{\ell'}\) also preserves the phase, giving nonnegative representatives.

The dyadic solution realizes the graph phase of \(\Delta\) in
Eq.~\eqref{eq:fp-real-phase}. Applying the incidence criterion of
Appendix~\ref{app:incidence} at level \(\ell'\) gives
\begin{align}
 c_{\mathbf s}(\{i,j\})&\equiv2^{\ell'-1}\Delta_{ij}\pmod{2^{\ell'}},
       \label{eq:fp-quantized-pairs}\\
 c_{\mathbf s}(T)&\equiv0\pmod{2^{\ell'-|T|+2}},
       &&3\le|T|\le \ell'+1.\label{eq:fp-quantized-higher}
\end{align}
Sets meeting \(V_X\) or \(V_\perp\) have zero count because every
center has its neighbors in \(V_Z\). Thus these congruences give the
full level-\(\ell'\) conditions on the prescribed center set.

It remains to bound \(\ell'\) while retaining that prescribed set.
Following Ref.~\cite{cp}, a multiset satisfying these conditions is
called \(\ell'\)-incident. It is called genuine if some neighborhood \(K\), \(|K|\ge2\),
has odd total multiplicity
\(\sum_{x:N_{A_0}(x)=K}s_x\).
For \(\ell'>1\), a genuine \(\ell'\)-incident multiset with independent support has
support size at least~\cite[Lemma~25 of the full version]{cp}
\begin{equation}\label{eq:fp-genuine-bound}
 2^{\ell'+2}-\ell'-3.
\end{equation}
For \(\ell'>\ell\), with \(\ell\) from Eq.~\eqref{eq:level},
\(2^{\ell'}\ge2^{\ell+1}\ge2(N+1)\). Also \(\ell'+3\le2^{\ell'+1}\)
for \(\ell'\ge1\), so
\(2^{\ell'+2}-\ell'-3\ge2^{\ell'+1}\ge4(N+1)>N\).
The multiset is consequently not genuine.

Centers of degree zero or one have \(f_x=0\) and contribute to no
pair or higher count, so we can omit them. For each remaining class
of centers with identical neighborhoods, we assign the total
multiplicity to one representative in \(V_X\). Each total is even,
and dividing these totals by two gives a new multiplicity vector
\(\widetilde{\mathbf s}\).
For every set \(T\) of size at least two outside \(V_X\),
\[
 c_{\widetilde{\mathbf s}}(T)=\tfrac12 c_{\mathbf s}(T).
\]
Dividing the integer congruences
\eqref{eq:fp-quantized-pairs}--\eqref{eq:fp-quantized-higher}
by two gives
\begin{align*}
 c_{\widetilde{\mathbf s}}(\{i,j\})
   &\equiv2^{\ell'-2}\Delta_{ij}\pmod{2^{\ell'-1}},\\
 c_{\widetilde{\mathbf s}}(T)
   &\equiv0\pmod{2^{\ell'-|T|+1}},\qquad 3\le|T|\le \ell'.
\end{align*}
These are the level-\((\ell'-1)\) congruences. Since \(V_X\) is independent,
every set \(T\) meeting \(V_X\) still has weighted common-neighbor
count \(c_{\widetilde{\mathbf s}}(T)=0\).
The edge change is preserved since
\[
 \frac{c_{\widetilde{\mathbf s}}(\{i,j\})}{2^{\ell'-2}}
 =\frac{c_{\mathbf s}(\{i,j\})}{2^{\ell'-1}}.
\]
Reducing \(\widetilde{\mathbf s}\) modulo \(2^{\ell'-1}\) preserves the phase.
Iteration reaches level \(\ell\) using only centers in \(V_X\).

For \(\ell'<\ell\), put
\(\mathbf s'=2^{\ell-\ell'}\mathbf s\). All pair and higher counts are multiplied by
\(2^{\ell-\ell'}\). Thus the pair congruence becomes
\[
 c_{\mathbf s'}(\{i,j\})\equiv2^{\ell-1}\Delta_{ij}\pmod{2^\ell},
\]
and each old higher congruence becomes the required divisibility
by \(2^{\ell-|T|+2}\). For a newly constrained size
\(\ell'+2\le|T|\le\ell+1\), one has
\(1\le\ell-|T|+2\le\ell-\ell'\), so the common factor
\(2^{\ell-\ell'}\) ensures the required divisibility even when
\(c_{\mathbf s}(T)\) was unconstrained. Counts involving \(V_X\) or \(V_\perp\) remain zero.
Thus the lifted vector realizes \(\Delta\) at level \(\ell\) on the
prescribed center set.
\end{proof}

\subsection{Target-axis equations and exact witnesses}
\label{app:fp-backend}

For a prescribed target, the axes on the source cover constrain the
local Clifford that takes a candidate graph state to the target.
We impose these constraints in the graph equation used by Zhang~\cite{z}.

Let \(A_0\) be the preprocessed source adjacency and \(B\) the given
target adjacency. For each source cover member \(L\), we compute a
basis of \(S_B[L]\) by one kernel calculation and one matrix product
(Appendix~\ref{app:fp-spaces}). The set is minimal in the target
exactly when \(S_B[L]\ne0\) and restriction to each vertex of \(L\)
is injective. A nonzero label vanishing at a vertex would have smaller
support. Thus dimension zero or greater than two rules out minimality.
In dimensions one and two, minimality requires each of the one or
three nonzero labels to have support \(L\). We check these supports,
retain the basis, and verify that
\(\dim S_{A_0}[L]=\dim S_B[L]\). For the marginal \(\rho_{A_0,L}\) of \(|G_{A_0}\rangle\)
on \(L\), the purity
\begin{equation}\label{eq:fp-purity}
 \tr(\rho_{A_0,L}^{\,2})=2^{\dim S_{A_0}[L]-|L|}
\end{equation}
is LU-invariant, as are minimality and the set of type-\(\perp\)
vertices (Lemma~\ref{lem:fp-axes}). A mismatch in any of these tests
rules out LU equivalence.

For each source vertex \(v\in V_X\cup V_Z\), write
\((\xi_v,\zeta_v)\ne(0,0)\) for the target Pauli axis computed from
the spaces \(S_B[L]\) on the cover.
For a source-to-target local row map, use
\[
 Q_v=\smallmat{\delta_v}{\gamma_v}{\beta_v}{\alpha_v}.
\]
Sending each source axis to its target axis requires
\begin{equation}\label{eq:fp-target-axes}
 \begin{aligned}
 (\delta_x,\gamma_x)&=(\xi_x,\zeta_x)\quad(x\in V_X),\\
 (\beta_z,\alpha_z)&=(\xi_z,\zeta_z)\quad(z\in V_Z).
 \end{aligned}
\end{equation}
Let \(\xi_Z,\zeta_Z\) agree with \(\xi,\zeta\) on \(V_Z\) and vanish elsewhere.

\begin{theorem}[Affine test with prescribed target axes]
\label{thm:fp-affine}
Let \(A_0,B\) be the adjacency matrices of connected graphs of order
at least three that pass the cover tests above.
If \(V_X\cup V_Z\ne\varnothing\), the graphs are
LU-equivalent exactly when some \(\Delta\in\mathcal E_\ell\) and
local blocks \(Q_v\) satisfy the affine equation
\begin{equation}\label{eq:fp-backend-affine}
 A_0\Lambda_\beta B+A_0\Lambda_\alpha+\Lambda_\delta B+\Lambda_\gamma
       +\Delta(\Lambda_{\xi_Z}B+\Lambda_{\zeta_Z})=0,
\end{equation}
together with Eq.~\eqref{eq:fp-target-axes} and one anchor
\begin{equation}\label{eq:fp-anchor}
 \begin{cases}
 \xi_v\alpha_v+\zeta_v\beta_v=1,&v\in V_X,\\
 \zeta_v\delta_v+\xi_v\gamma_v=1,&v\in V_Z.
 \end{cases}
\end{equation}
Any vertex of \(V_X\cup V_Z\) can serve as the anchor.
If \(V_X\cup V_Z=\varnothing\), the edge space is zero. Replacing
the anchor by \(Q_v=R\) at one fixed vertex \(v\) gives six systems,
one for each \(R\in\mathrm{GL}(2,2)\). The graphs are LU-equivalent
exactly when at least one of these systems is consistent.
Every accepting solution yields an exact local-unitary witness.
\end{theorem}

\begin{proof}[Proof of Theorem~\ref{thm:fp-affine}]
Put \(A'=A_0+\Delta\). In grouped coordinates the local row map \(Q\) gives
\[
 [I\mid A']Q
 =[\Lambda_\delta+A'\Lambda_\beta\mid \Lambda_\gamma+A'\Lambda_\alpha].
\]
A row \((x,z)\) belongs to \(\row[I\mid B]\) exactly when
\(z=xB\). Applying this condition to every row gives
\begin{equation}\label{eq:fp-graph-equation}
 A'\Lambda_\beta B+A'\Lambda_\alpha+\Lambda_\delta B+\Lambda_\gamma=0.
\end{equation}
The columns of \(\Delta\) outside \(V_Z\) vanish.
Equation~\eqref{eq:fp-target-axes} fixes \(\beta_z=\xi_z\) and
\(\alpha_z=\zeta_z\) on \(V_Z\), so expansion of
Eq.~\eqref{eq:fp-graph-equation} is exactly
Eq.~\eqref{eq:fp-backend-affine}.

For each local block put
\(\mu_i=\det Q_i=\alpha_i\delta_i+\beta_i\gamma_i\in\F\),
write \(\mu=(\mu_1,\ldots,\mu_N)\), and define the auxiliary matrices
\[
 \mathsf M=\begin{pmatrix}\Lambda_\alpha&\Lambda_\beta\\\Lambda_\gamma&\Lambda_\delta\end{pmatrix},
 \quad \mathsf R_B=\binom I B,\quad
 \mathsf J=\begin{pmatrix}0&I\\I&0\end{pmatrix},
 \quad T=\Lambda_\alpha+\Lambda_\beta B.
\]
The graph equation is equivalent to
\(\Lambda_\gamma+\Lambda_\delta B=A'T\), so
\(\mathsf M\mathsf R_B=\binom T{A'T}\). Symmetry of \(A'\)
and characteristic two give
\[
 (\mathsf M\mathsf R_B)^{\mathsf T}\mathsf J
       (\mathsf M\mathsf R_B)
 =T^{\mathsf T}A'T+(A'T)^{\mathsf T}T
 =T^{\mathsf T}(A'+A'^{\mathsf T})T=0.
\]
On the other hand,
\[
 \mathsf M^{\mathsf T}\mathsf J\mathsf M
 =\begin{pmatrix}0&\Lambda_\mu\\\Lambda_\mu&0\end{pmatrix}.
\]
These two identities imply
\begin{equation}\label{eq:fp-determinant-propagation}
 0=\mathsf R_B^{\mathsf T}
       \begin{pmatrix}0&\Lambda_\mu\\\Lambda_\mu&0\end{pmatrix}\mathsf R_B
   =\Lambda_\mu B+B\Lambda_\mu,
\end{equation}
using \(B^{\mathsf T}=B\).
In our row coordinates, this is the constant-determinant argument of
Ref.~\cite[Lemma~4.1]{z}.
The \(ij\) entry of the matrix equation gives \(B_{ij}(\mu_i+\mu_j)=0\), so the
determinants agree along every edge of \(B\).
At an anchor \(v\in V_X\), the fixed row gives
\(\mu_v=\xi_v\alpha_v+\zeta_v\beta_v=1\).
At an anchor \(v\in V_Z\), it gives
\(\mu_v=\zeta_v\delta_v+\xi_v\gamma_v=1\).
Connectedness of \(B\) propagates this value along paths to every
vertex. Thus all blocks of \(Q\) are invertible.
The image of \(S_{A'}\) under \(Q\) has dimension \(N\), so its
inclusion in \(S_B\) is equality. Clifford lifts and the sign
correction below give a physical LC from the candidate to \(B\).
Together with the legal step realizing \(\Delta\), this proves
sufficiency.

Conversely, if \(A_0,B\) are LU-equivalent,
Theorem~\ref{thm:fixed-cover-coverage} gives a \(\Delta\)
such that \(A_0+\Delta\) is LC-equivalent to \(B\).
As shown in Sec.~\ref{subsec:legal-changes}, its covered subgroups
are identical to those of the source. Any such LC maps these subgroups onto those of
the target and therefore satisfies
Eq.~\eqref{eq:fp-target-axes}, while its graph equation and unit
determinants give the remaining affine equations and anchor.

If \(V_X\cup V_Z=\varnothing\), there are no rotation centers, so
\(\mathcal E_\ell=\{0\}\). Fixing any one invertible block
propagates invertibility by the same calculation.
Every possible LC occurs in one of the six branches.
When the edge space is zero but \(V_X\cup V_Z\ne\varnothing\),
the target-axis constraints and the single linear anchor still apply.
\end{proof}

For an accepting solution, summing the multiplicity vectors of the
selected edge basis elements modulo \(q\) gives \(\mathbf s\).
Substitution in Eq.~\eqref{eq:legal-unitary} gives the rotation
\(U_{\mathbf s}\).

The single-qubit Clifford lifts of the blocks \(Q_v\) in
Table~\ref{tab:local-cliffords} determine an LC \(L_0\).
We apply \(L_0\) to the standard graph generators of \(A_0+\Delta\),
tracking their signs. Signed row elimination gives the target
generators \((-1)^{\eta_i}K_i(B)\). Each \(Z_i\) anticommutes with
\(K_i(B)\) and commutes with every other graph generator, so
\(L_{\rm out}=(\prod_i Z_i^{\eta_i})L_0\) corrects all signs.
These Pauli factors leave the binary axis constraints unchanged.

Forming \(A_0+\Delta\) from at most \(N\) binary edge matrices costs
\(O(N^3)\) bit operations. Adding their selected multiplicity preimages
and computing the angle numerators costs \(O(N^2\log(N+1))\).
Clifford lifting and signed elimination take \(O(N^3)\):
at most \(N\) signed row products per output generator scan
\(N\) qubits, using phase arithmetic modulo four.
We reduce the angle numerators modulo \(2^{\ell+1}\).
Accumulating the Clifford factors leaves a constant number of
Clifford and dyadic-rotation factors per qubit, with
\(O(N\log(N+1))\) bits of exact symbolic output.
\section{Fixed-cover algorithms for LU equivalence}
\label{sec:fast-preprocessing}

By retaining a full-cut-rank working
set, we construct the cover with \(O(N)\) calls to matrix subroutines.
We then compress pair incidence rows before generating higher-order
constraints. We use the resulting graph family to test LU equivalence
here and to find a CSS representative in Appendix~\ref{sec:algorithm}.

For the graph-state case of Theorem~\ref{thm:main-code-lu},
Algorithm~\ref{alg:fp-lu} starts from two adjacency matrices on the same
\(N\) labelled vertices. Its deterministic equivalence test, including
recovery of the exact single-qubit gates on acceptance, uses
\begin{equation}\label{eq:main-lu-complexity}
 O\bigl(N^4\log^3(N+1)\bigr)
\end{equation}
bit operations with ordinary elimination, or \(O(N^{1+\omega+\varepsilon})\)
with fast multiplication.

Throughout these bounds \(\varepsilon>0\) is arbitrary and fixed. We use \(\omega\) as an
admissible square matrix multiplication exponent for the binary and
modular products specified in Lemma~\ref{lem:fast-linear-algebra}.
Table~\ref{tab:lu-comparison} compares the graph-state algorithms at
the same cost of binary rank computation.

\begin{table}[htbp]
\centering
\small
\begin{tabular*}{\textwidth}{@{\extracolsep{\fill}}lccc@{}}
\hline
Algorithm & Total & Graph preprocessing
  & Remaining computation\\
\hline
Claudet and Perdrix~\cite{cp}
  & \(N^{\log_2 N+O(1)}\)
  & \(O(N^{4+\omega+\varepsilon})\)
  & \(N^{\log_2 N+O(1)}\)\\
Zhang~\cite{z}, ordinary elimination
  & \(\widetilde O(N^7)\)
  & \(\widetilde O(N^7)\)
  & \(\widetilde O(N^5)\)\\
This work, ordinary elimination
  & \(\widetilde O(N^4)\)
  & \(O(N^4)\)
  & \(\widetilde O(N^4)\)\\
Zhang~\cite{z}, fast rank computation
  & \(O(N^{4+\omega+\varepsilon})\)
  & \(O(N^{4+\omega+\varepsilon})\)
  & \(\widetilde O(N^5)\)\\
This work, fast linear algebra
  & \(O(N^{1+\omega+\varepsilon})\)
  & \(O(N^{1+\omega+\varepsilon})\)
  & \(O(N^{1+\omega+\varepsilon})\)\\
\hline
\end{tabular*}
\caption{Worst-case bit-operation bounds for LU equivalence of two graph
states given by adjacency matrices on the same \(N\) labelled vertices.
The earlier algorithms construct a minimal-local-set (MLS) cover and
bring both graphs to a common standard form. Our preprocessing constructs
a cover of the source, transforms the source while keeping that cover
fixed, and tests the target axes. The last column includes the edge-space
calculation. Claudet and Perdrix~\cite{cp} and Zhang~\cite{z} reported
\(\widetilde O(N^{6.38})\) for their preprocessing. Its cost is
\(\widetilde O(N^4T_{\rm rank}(N)+N^6)\), with \(T_{\rm rank}(N)\)
the cost of a binary rank computation of order \(N\). The ordinary
rows use cubic rank computation. The fast rows use
Lemma~\ref{lem:fast-linear-algebra} for any fixed \(\varepsilon>0\).
Here \(\widetilde O\) suppresses polylogarithmic factors.}
\label{tab:lu-comparison}
\end{table}

\subsection{Matrix operations and bit costs}
\label{subsec:matrix-cost}
Ordinary elimination on a binary \(u\times p\) matrix costs
\(O((u+p)p^2)\) bit operations. For the fast bounds, assume a
deterministic product of order \(p\) over the integers with \(b\)-bit
entries costs \(O(p^{\omega+\eta}\operatorname{poly}(b+\log(p+1)))\)
bit operations for every fixed \(\eta>0\). This assumption also follows
from a fixed recursive bilinear multiplication formula over the rationals
with the corresponding exponent. At each of \(O(\log p)\) recursion
levels the linear forms add a constant number of bits after clearing
the fixed denominators, and the two inputs are multiplied only at the leaves.
Classical multiplication is always available.
Substituting the reported \(\omega\le 9/4\) into the graph-state
bound \(O(N^{1+\omega+\varepsilon})\) would give
\(O(N^{3.25+\varepsilon})\)~\cite{mmNineFourths,passIntegerMM}.
\begin{lemma}[Ordinary elimination modulo a power of two]
\label{lem:ordinary-modular}
Let \(M\) have \(u\) rows and \(p\ge1\) columns over
\(R_\ell=\mathbb Z/2^\ell\mathbb Z\). A generating set of at most
\(p\) rows for its row module, in the original coordinates, costs
\(O((u+p)p^2\ell^2)\) bit operations. For a square matrix, a generating
set of at most \(p\) vectors for the right kernel costs \(O(p^3\ell^2)\).
\end{lemma}
\begin{proof}
At each step, we choose a nonzero entry of least \(2\)-adic valuation
\(e\) in the active submatrix. Moving it to the next diagonal position
by row and column swaps and multiplying its row by the inverse of its
odd part gives a pivot \(2^e\) that divides every active entry.
Row additions clear the column below the pivot, and column additions
then clear the row to its right. The elimination terminates when the
active submatrix vanishes. We write the result as
\(M_{\rm red}=UMV\) with \(U,V\) invertible. Only \(V,V^{-1}\) need to be
tracked. The nonzero rows of \(M_{\rm red}V^{-1}\) generate the row module of
\(M\) in the required coordinates. For a pivot \(2^{e_j}\), coordinate
\(j\) of a kernel vector of \(M_{\rm red}\) is a multiple of \(2^{\ell-e_j}\).
Every unpivoted coordinate is free. Applying \(V\) to these coordinate
generators and omitting zero vectors gives the right kernel of \(M\).

Each of at most \(p\) pivots costs \(O((u+p)p)\) residue operations
including the search, updates, and the two column transformations.
Schoolbook multiplication and reduction modulo \(2^\ell\) take
\(O(\ell^2)\) bits of work. The odd inverse has the same cost by
the iteration \(x\gets x(2-dx)\) for odd \(d\), starting with \(x=1\)
modulo two and doubling precision at each step. The precisions form
a geometric series, giving the asserted bounds. Related module
and kernel routines appear in Ref.~\cite[Lemmas~3.3 and 3.6]{z}.
\end{proof}

\begin{lemma}[Linear-algebra costs]\label{lem:fast-linear-algebra}
For a binary \(u\times p\) matrix with \(p\ge1\), rank computation,
selection of independent rows or columns, right-kernel computation, and
linear-system solution take \(O((u+p)p^{\omega-1+\varepsilon})\) bit operations.
For matrices over \(R_\ell=\mathbb Z/2^\ell\mathbb Z\), with
\(\ell=O(\log(N+1))\), a set of \(u\) rows of length \(p\) can be
compressed to at most \(p\) generators of the same row module in
\(\widetilde O((u+p)p^{\omega-1+\varepsilon})\) bit operations. A kernel of a
\(p\times p\) matrix over \(R_\ell\) can be generated by at most
\(p\) vectors in \(\widetilde O(p^{\omega+\varepsilon})\) bit operations.
Here \(1\le p\le N\), and the modular bounds suppress factors
polylogarithmic in \(N+1\). All these routines are deterministic.
\end{lemma}
\begin{proof}
For a binary matrix \(M\), rank-revealing elimination selects a basis
of original rows at the cost of \(O(1+u/p)\) square products of order
\(p\)~\cite{fastField}. Restricting to these rows preserves every
column dependence and the right kernel. To solve \(Mx=b\), apply
the same reduction to \([M\mid b]\), so consistency is preserved
as well. The reduced matrices have at most \(p+1\) rows and columns.
Fast elimination on these reduced matrices returns independent columns,
a kernel basis, or a solution within the stated bound.

Over \(R_\ell\), the Howell form gives at most \(p\) generators in the
original column coordinates. After padding short inputs with zero
rows, the product reductions of Ref.~\cite[Theorem~4 and Corollary~1]{fastModular}
give the rectangular bound. To compute the right kernel of a square
matrix, we apply the left-kernel algorithm to its transpose and
multiply the returned factors before transposing back~\cite[Sec.~5, Task~1]{fastModular}.
This costs one additional square product and gives explicit generators.

To count bits, lift the entries of each modular product to integers.
Each lifted block of order \(s\le p\) has entries of at most
\(\ell\) bits. Applying the product bound above and reducing modulo
\(2^\ell\) costs \(O(s^{\omega+\eta}\operatorname{polylog}(N+1))\).
The remaining scalar operations in the Howell algorithm have bit cost
polynomial in \(\ell\)~\cite[Sec.~2]{fastModular}. For binary products
one can take \(\ell=1\) and absorb the logarithms in \(s^\varepsilon\)
by using \(\eta<\varepsilon\).
\end{proof}

\subsection{Constructing the cover}
\label{subsec:fast-cover}
For a graph \(G\) on \(V=[N]\) with adjacency \(A\), its stabilizer label
space in grouped row coordinates is \(S_A=\row[I_N\mid A]\). With the cut rank
\(\rho_G(L)=\rank A[L,V\setminus L]\) from Eq.~\eqref{eq:cut-rank},
requiring a label to vanish
outside \(L\) gives
\begin{equation}\label{eq:fp-supported-dimension}
 \dim S_A[L]=|L|-\rho_G(L).
\end{equation}
Indeed, the \(X\) coordinates vanish outside \(L\), and the remaining
condition is the kernel equation for \(A[V\setminus L,L]\), after
transposing the row of \(X\) coordinates. One kernel calculation and
one matrix product with \(A\) recover a basis of \(S_A[L]\). A set \(F\) has full cut rank when
\(\rho_G(F)=|F|\), equivalently \(S_A[F]=0\).
This property passes to subsets, and
\(|F|\le\lfloor N/2\rfloor\).

The cover construction of Claudet and Perdrix~\cite{cpCover} grows
full-cut-rank sets until they reveal a minimal support at a prescribed
vertex.

\begin{lemma}[Disjoint sets of full cut rank]\label{lem:fp-partner}
A full-cut-rank set \(F\) has a disjoint full-cut-rank set \(F'\)
of size \(|F|\), computable by a single row-basis calculation.
\end{lemma}
\begin{proof}
Choose \(|F|\) independent rows of \(A[V\setminus F,F]\), indexed
by \(F'\). Then \(A[F',F]\) is nonsingular. Symmetry makes \(A[F,F']\)
a nonsingular submatrix of \(A[V\setminus F',F']\), so \(F'\) has
full cut rank. Elimination yields these row indices together with
the rank test.
\end{proof}

\begin{lemma}[Extraction at a specified vertex]\label{lem:fp-extract}
If \(a\notin F\), \(S_A[F]=0\), and \(S_A[F\cup\{a\}]\ne0\), an
MLS \(M\) containing \(a\), with a basis of \(S_A[M]\), can be
found with a constant number of kernel calculations and matrix products.
\end{lemma}
\begin{proof}
Restriction to the two binary coordinates at \(a\) has kernel
\(S_A[F]=0\), so it is injective on \(S_A[F\cup\{a\}]\).
The latter space has dimension at most two. There are at most three
nonzero labels, and each has \(a\) in its support. Choose one with
minimum support cardinality and call its
support \(M\). A nonzero label supported in a proper subset of \(M\)
would belong to the same space and contradict this choice.
Thus \(M\) is an MLS. A further kernel calculation gives a basis of \(S_A[M]\).
\end{proof}

\begin{theorem}[Fast MLS cover]\label{thm:fp-cover}
For any graph on \(N\) vertices, an MLS cover of at most \(N\) members,
with a basis of each supported label space, can be constructed
deterministically in \(O(N^4)\) binary operations and \(O(N^2)\) working
bits with ordinary elimination. Fast linear algebra reduces the time
bound to \(O(N^{1+\omega+\varepsilon})\).
\end{theorem}
\begin{proof}
We maintain a full-cut-rank set \(F\) and a cover, both initially
empty. At each iteration we choose an uncovered vertex \(a\) and
perform the following steps.
\begin{enumerate}
\item If \(a\in F\), replace \(F\) by a disjoint full-cut-rank set
of the same size, using Lemma~\ref{lem:fp-partner}.
\item While \(F\cup\{a\}\) has full cut rank, replace \(F\) by a
full-cut-rank set of size \(|F|+1\) disjoint from \(F\cup\{a\}\),
using the same lemma.
\item Apply Lemma~\ref{lem:fp-extract}, append the resulting MLS and
basis of its supported label space, and retain the current \(F\) for the next vertex.
\end{enumerate}
Step 2 keeps \(a\) outside \(F\), so a failed growth test permits
extraction. Each extraction covers a new vertex. Since \(F\) survives
extraction and \(|F|\le\lfloor N/2\rfloor\), there are at most
\(\lfloor N/2\rfloor\) successful growth tests in the entire run and at most
\(N\) equal-size replacements, \(N\) failed growth tests, and \(2N\)
kernel calculations for extraction and basis recovery. Each successful
growth test also produces the disjoint set needed for the next step.
Hence there are only \(O(N)\) rank tests, row-basis computations, kernel
computations, and matrix products, each costing \(O(N^3)\) with ordinary
methods. An MLS has at most two independent labels, so the stored bases,
adjacency matrix, and temporary storage require \(O(N^2)\) bits.
Lemma~\ref{lem:fast-linear-algebra} gives the fast bound.
\end{proof}

\subsection{Transforming the graph while keeping the cover fixed}
\label{subsec:fixed-cover-geometry}

The cover fixes all local axis constraints needed by
Theorem~\ref{thm:fixed-cover-coverage}. We transport the bases of
\(S_A[L]\), \(L\in\mathcal M\), while arranging Eq.~\eqref{eq:cover-geometry}.

If \(S_A[L]\) has dimension two for \(L\in\mathcal M\), it contributes all three
Pauli axes at each vertex of \(L\). A local complementation exchanges
\(Y,Z\) at its center and \(X,Y\) at its old neighbors, preserving
type \(\perp\). A fixed-label pivot on an edge \(uv\) is the sequence
\(u,v,u\); its net label action swaps \(X,Z\) at both endpoints
and is the identity elsewhere. The graph and bases of the supported label spaces are
updated in \(O(N^2)\) operations per move, as detailed in
Appendix~\ref{app:fp-moves}.

\begin{theorem}[Fixed-cover geometry]\label{thm:fp-geometry}
Given a graph and an MLS cover with at most \(N\) members, together with
a basis of each supported label space, a deterministic algorithm uses \(O(N^3)\) bit
operations to transform the graph by local complementations while keeping
the cover fixed. It returns the resulting adjacency matrix satisfying
Eq.~\eqref{eq:cover-geometry}, the transformed bases, and the sequence
of \(O(N)\) local complementations.
\end{theorem}

\begin{algorithm}[Fixed-cover geometry]\label{alg:fp-geometry}
Maintain the graph and the bases of the supported label spaces on the initial cover.
Repeat the first applicable rule:
\begin{enumerate}
\item Pivot on an \(XX\) edge.
\item Complement at the \(X\) endpoint of an \(XY\) edge.
\item Complement at a \(Y\) vertex.
\item Pivot on an \(X\)--\(\perp\) edge.
\end{enumerate}
After every move transport the bases and recompute the types.
When no rule applies, return the graph, cover, bases, and local-complementation sequence.
\end{algorithm}

\begin{proof}[Proof of Theorem~\ref{thm:fp-geometry}]
Every move transports each supported label space by an invertible
local map, preserving the support of each label and the minimality of
each cover member.
Use the potential
\begin{equation}\label{eq:fp-potential}
 \Phi=2|V_Y|+|V_X|\le2N.
\end{equation}
An \(XX\) pivot turns both endpoints into \(Z\).
An \(XY\) move has no \(X\) neighbor at its center by priority of
rule~1, while its \(Y\) neighbors become \(X\), so \(\Phi\) strictly
decreases. Similarly, a remaining \(Y\) center under rule~3 has no \(X\)
neighbor; it becomes \(Z\), and any adjacent \(Y\) vertices become \(X\).

An \(X\)--\(\perp\) pivot turns its \(X\) endpoint into \(Z\) without
introducing any \(Y\) or new \(X\) type. For any other pair of \(X\)
vertices, both adjacency entries to the old \(X\) endpoint vanish
in Eq.~\eqref{eq:fp-pivot-outer}, so rule~4 creates no \(XX\) edges; it
therefore preserves the absence of the first three conflicts while
decreasing \(\Phi\) by one. On termination, Eq.~\eqref{eq:cover-geometry}
holds.

There are at most \(2N\) grouped moves, each containing at most
three complementations. Conflict search, adjacency update, basis
transport, and type recomputation each cost \(O(N^2)\) per move.
Summing over the moves gives the cubic bound.
\end{proof}

\subsection{Computing the legal edge space}
\label{subsec:fast-edge-space}

There are \(p=|V_X|\) possible centers and \(p_{\rm out}=N-p\) other vertices. At level \(\ell\), work over
\(R_\ell=\mathbb Z/2^\ell\mathbb Z\). For each vertex \(i\notin V_X\), let
\(\mathbf a_i\in\{0,1\}^p\) record its neighbors in \(V_X\).
The congruences in Appendix~\ref{app:incidence} have pair and triple
rows \(2\mathbf a_i\odot\mathbf a_j\) and
\(2\mathbf a_i\odot\mathbf a_j\odot\mathbf a_k\);
higher rows are generated by the weighted maps \(2\mathsf{mult}_v\),
where \(\mathsf{mult}_v(w)=\mathbf a_v\odot w\), as in Ref.~\cite{z}.
Here \(\odot\) denotes coordinatewise multiplication, \(w\in R_\ell^p\),
and all vertex indices in this construction lie outside \(V_X\).

We first compress the pair module
\begin{equation}\label{eq:fp-pair-module}
 \mathcal P_2=\operatorname{span}_{R_\ell}
 \{2\mathbf a_i\odot\mathbf a_j:i<j\}.
\end{equation}
For the unweighted maps \(\mathsf{mult}_v\), linearity and
\(\mathbf a_v\odot\mathbf a_v=\mathbf a_v\) give
\begin{equation}\label{eq:fp-triple-seeds}
 \begin{aligned}
 &\mathcal P_2+\sum_v\mathsf{mult}_v(\mathcal P_2)\\
 &\quad=\mathcal P_2+\operatorname{span}_{R_\ell}
 \{2\mathbf a_i\odot\mathbf a_j\odot\mathbf a_k:i<j<k\}.
 \end{aligned}
\end{equation}
Indeed, applying \(\mathsf{mult}_v\) to a pair gives a triple
when \(v\) is distinct and the same pair otherwise.

\begin{theorem}[Computing the full edge space]
\label{thm:fp-edge-space}
For a graph satisfying Eq.~\eqref{eq:cover-geometry}, at the level
\(\ell\) in Eq.~\eqref{eq:level}, the full edge space, a binary basis
of size \(r_\Delta\le p\), and realizing multiplicities for its basis
elements can be computed in \(O(N^4\log^3(N+1))\) bit operations with
ordinary elimination, or \(O(N^{1+\omega+\varepsilon})\) with fast linear
algebra.
\end{theorem}
\begin{proof}
When \(p=0\), the edge space is trivial. For \(p>0\), we compress
each row module to at most \(p\) generators in the original vertex
coordinates on \(V_X\). This
preserves the action of the coordinatewise maps \(\mathsf{mult}_v\) and
\(2\mathsf{mult}_v\) in later rounds.

We first compress the pair rows and apply each unweighted map
\(\mathsf{mult}_v\) once to the resulting generators, retaining the
pair module as well. By
Eq.~\eqref{eq:fp-triple-seeds} this gives exactly the pair-and-triple
seed module of Zhang's weighted closure~\cite{z}. To see directly
why the closure gives all incidence constraints, let
\[
 r_S=2^{\max(1,|S|-2)}\bigodot_{v\in S}\mathbf a_v,\qquad |S|\ge2 .
\]
By Eqs.~\eqref{eq:app-pair-incidence} and~\eqref{eq:app-higher-incidence}
these are the constraint rows modulo \(2^\ell\), and all rows with
\(|S|\ge\ell+2\) vanish. Suppose the current module equals
the span of the rows through size \(d\ge3\). The current generators
and their images under each weighted map \(2\mathsf{mult}_v\)
generate the next module.
For \(v\in S\) the image of \(r_S\) is \(2r_S\). For \(v\notin S\)
it is \(r_{S\cup\{v\}}\) if \(|S|\ge3\), and twice the triple row
if \(|S|=2\). Thus the enlarged module lies in the span through
size \(d+1\). Every new row of size \(d+1\) is obtained by removing
one of its vertices and applying that vertex's map. Linearity lets
us perform this step on any generating set in the original coordinates.
Induction gives completeness after
\(\tau=\max\{0,\min(\ell-2,p_{\rm out}-3)\}\) rounds. If \(p_{\rm out}<3\) the pairs
already suffice, and at \(\ell=1\) all rows vanish.

The pair step receives \(O(p_{\rm out}^2)\) rows. Every later compression
receives at most \(p(p_{\rm out}+1)\) rows. Thus each input has \(u=O(N^2)\)
rows and \(p\le N\) columns, and forming it costs \(O(N^3\ell)\).
There are \(O(\log(N+1))\) rounds.

Padding the final compressed matrix with zero rows gives a square
matrix. We form \(K_{\rm gen}\) from at most \(p\) generators of its
right kernel, adding zero columns as needed to obtain a
\(p\times p\) matrix.

Let \(M_{\rm pair}\) have one row
\(\mathbf a_i\odot\mathbf a_j\) for every pair \(i<j\) outside \(V_X\).
The columns of \(M_{\rm pair}K_{\rm gen}\pmod{2^\ell}\) give all pair counts.
The pair congruences ensure that every resulting residue is either
\(0\) or \(2^{\ell-1}\). Replacing these by \(0\) or \(1\), respectively,
gives exactly the edge images in Eq.~\eqref{eq:app-edge-map}.
Their span is the full edge space by Eq.~\eqref{eq:app-edge-additive}.
A maximal independent set of columns of this binary image matrix
gives a basis of the edge space. We retain the corresponding columns
of \(K_{\rm gen}\) as multiplicity preimages.

By Lemma~\ref{lem:ordinary-modular}, ordinary compression costs
\(O((u+p)p^2\ell^2)\) bit operations. Computing generators for the
right kernel of the padded square matrix costs \(O(p^3\ell^2)\).
Computing \(M_{\rm pair}K_{\rm gen}\) and selecting independent images together cost
\(O(N^2p^2\ell^2)\). With \(u=O(N^2)\) and \(p\le N\), each
compression costs \(O(N^4\ell^2)\). There are \(O(1+\ell)\) compressions,
giving \(O(N^4\ell^3)=O(N^4\log^3(N+1))\) in total.

For the fast bound, apply Lemma~\ref{lem:fast-linear-algebra} with
\(\eta=\varepsilon/2\) in place of \(\varepsilon\). Each compression
costs \(\widetilde O((u+p)p^{\omega-1+\eta})\), and computing the
right kernel of the padded matrix costs \(\widetilde O(p^{\omega+\eta})\). Partitioning \(M_{\rm pair}\) into
blocks of at most \(p\) rows gives all pair counts in
\(\widetilde O((N^2+p)p^{\omega-1+\eta})\) bit operations. Column
selection obeys the same bound. The logarithmic factors, including the
number of rounds, are absorbed in \(O(N^{1+\omega+\varepsilon})\).
\end{proof}

\subsection{LU equivalence to a prescribed target}
\label{subsec:fast-lu}

Algorithm~\ref{alg:fp-lu} combines the source preprocessing above with
the prescribed-target test of Theorem~\ref{thm:fp-affine}. On acceptance
it recovers the single-qubit gates on each connected component.

\begin{algorithm}[LU equivalence of labelled graph states]
\label{alg:fp-lu}
\leavevmode

\noindent\textbf{Input:} Adjacency matrices of two known graph states
\(|G\rangle,|H\rangle\) on the same \(N\) labelled qubits.

\noindent\textbf{Output:} \(\mathrm{NO}\) if they are not LU-equivalent;
otherwise an exact product of single-qubit unitaries \(U_G\) satisfying
\(U_G|G\rangle=|H\rangle\), up to global phase.

\begin{enumerate}
\item Compare the labelled connected-component partitions; reject a
mismatch. Process matched components separately, accepting orders
one and two with the identity witness \(U_c=I\).
\item On each larger source component construct the cover by
Theorem~\ref{thm:fp-cover} and apply Algorithm~\ref{alg:fp-geometry},
recording the LC \(L_{\rm in}\) and source adjacency \(A_0\).
Let \(B\) be the unchanged target component adjacency.
\item For each cover member \(L\), reject if it is not minimal in the
target or if \(\dim S_{A_0}[L]\ne\dim S_B[L]\).
Compute the target Pauli axes from the bases of \(S_B[L]\) and reject a
type-\(\perp\) mismatch.
\item Use Theorem~\ref{thm:fp-edge-space} at the level in
Eq.~\eqref{eq:level} for the current component. Solve the system of Theorem~\ref{thm:fp-affine},
or its six branches if all vertices have type \(\perp\).
Reject if all applicable systems are inconsistent.
\item Recover the legal rotation \(U_{\mathbf s}\) and an LC \(L_{\rm out}\) from the
chosen candidate to the given target, including its Pauli sign correction.
Set the witness on this component to \(U_c=L_{\rm out}U_{\mathbf s}L_{\rm in}\).
\end{enumerate}
Return \(U_G=\bigotimes_c U_c\) on the original qubit labels.
\end{algorithm}

\begin{proof}[Correctness and cost of Algorithm~\ref{alg:fp-lu}]
A graph state is a product across a labelled cut exactly when
its cut matrix is zero, so LU preserves its connected-component
partition. A connected graph on one or two fixed vertices is
unique, justifying the direct cases.
On a larger component, cover tests reject only inequivalent
pairs. Theorems~\ref{thm:fixed-cover-coverage} and~\ref{thm:fp-affine}
give both directions of the decision and its witness.

For a component of order \(n_c\), constructing the source cover costs
\(O(n_c^4)\) bit operations with ordinary elimination. Each target
support test costs \(O(n_c^3)\), and there are at most \(n_c\) tests.
Transforming the graph while keeping the cover fixed takes \(O(n_c^3)\)
bit operations. Theorem~\ref{thm:fp-edge-space} gives
\(O(n_c^4\log^3(n_c+1))\) for the edge space.
The affine system has \(O(n_c^2)\) rows and \(O(n_c)\) variables.
For each of at most \(n_c\) edge generators, the coefficient matrix
\(\Delta^{(j)}(\Lambda_{\xi_Z}B+\Lambda_{\zeta_Z})\) takes \(O(n_c^3)\) operations
to form. In \(A_0\Lambda_\beta B\), the coefficient of \(\beta_v\) is
the outer product of column \(v\) of \(A_0\) and row \(v\) of \(B\).
These and all other local-block coefficients take \(O(n_c^3)\) in total.
Thus forming and solving the system costs \(O(n_c^4)\), with at most
six branches. Witness recovery takes \(O(n_c^3)\)
(Appendix~\ref{app:fp-backend}).

Finding and comparing the labelled component partitions by scanning
the two adjacency matrices costs \(O(N^2)\) entry inspections.
Since \(\sum_c n_c=N\), we have \(\sum_c n_c^a\le N^a\) for \(a\ge1\)
and \(\log(n_c+1)\le\log(N+1)\). Hence the ordinary costs sum to
Eq.~\eqref{eq:main-lu-complexity}. For the fast bound in
Table~\ref{tab:lu-comparison}, Lemma~\ref{lem:fast-linear-algebra}
bounds the \(O(n_c)\) square calculations and the rectangular solve
by \(O(n_c^{1+\omega+\varepsilon})\) in total. The edge space has the same
bound, and summing gives \(O(N^{1+\omega+\varepsilon})\).
\end{proof}

To prove Theorem~\ref{thm:main-code-lu} for general stabilizer codes,
we first reduce the two input tableaux. Unequal code dimensions rule
out LU equivalence. For pure inputs, we use graph representatives of
the states themselves. For \(k>0\), we use graph representatives of
the vectorized code projectors, so that up to global phase
\[
 L_{\rm src}|\Psi_{\mathcal C}\rangle=|G\rangle,\qquad
 L_{\rm tgt}|\Psi_{\mathcal D}\rangle=|H\rangle.
\]
Let \(U_G\) be the graph-state witness from Algorithm~\ref{alg:fp-lu}.
Composing with the two graph conversions gives the witness for the
input states. On the physical and reference registers it factors as
\begin{equation}\label{eq:fp-stabilizer-witness}
 U_{\rm stab}=L_{\rm tgt}^{\dagger}U_GL_{\rm src}
             =V_A\otimes W_B.
\end{equation}
Taking the partial trace over \(B\) gives
\(V_A\Pi_{\mathcal C}V_A^\dagger=\Pi_{\mathcal D}\).
Recovering the two initial LCs costs \(O(n^3)\). For input tableaux
with \(m_1,m_2\) rows, the total cost is
\(O((m_1+m_2)n^2+n^4\log^3(n+1))\).
\section{LU-to-CSS recognition and conversion}
\label{sec:algorithm}

We use the affine criterion of Theorem~\ref{thm:joint} to find a CSS target
and recover its signed checks and the gates that reach it.

\subsection{Algorithm overview and pure-state subroutine}
\label{subsec:state-procedure}

Write \(r=n-k\) for the input label rank and \(M\) for the number
of qubits in the internal pure-state problem.

\begin{algorithm}[LU-to-CSS recognition and conversion]
\label{alg:conversion}
\leavevmode

\noindent\textbf{Input:} \(m\) signed generators of one valid
\([[n,k]]\) stabilizer code \(\mathcal C\), allowing redundant generators.

\noindent\textbf{Output:} \(\mathrm{NO}\) if the LU orbit of
\(\mathcal C\) contains no CSS code; otherwise an exact
\(U_{\mathrm{phys}}=\bigotimes_{i=1}^nU_i\) mapping \(\mathcal C\)
to a constructed CSS target \(\mathcal D\), together with \(n-k\)
independent signed CSS checks defining \(\mathcal D\).

\medskip
\noindent\emph{Main procedure.}
\begin{enumerate}
\item Select an independent signed input basis and determine
\(k=n-r\).
\item If \(k=0\), let \(|\phi\rangle\) be the pure input and set
\(M=n\). Otherwise construct the signed tableau of
\(|\phi\rangle=|\Psi_{\mathcal C}\rangle\) using
Eq.~\eqref{eq:doubled-generators}, with \(M=2n\).
\item Call the pure-state subroutine below. If it returns
\(\mathrm{NO}\), return \(\mathrm{NO}\).
\item If \(k=0\), return its unitary as \(U_{\mathrm{phys}}\)
and its signed CSS checks. For \(k>0\), write the returned unitary
as \(V_A\otimes W_B\), set \(U_{\mathrm{phys}}=V_A\), and
extract the physical CSS checks by Eq.~\eqref{eq:marginal-checks}.
\end{enumerate}

\noindent\emph{Pure-state subroutine.}
Start from an independent signed tableau on \(M\) qubits.
\begin{enumerate}
\item Convert the input to a graph state with all standard generator signs \(+1\), recording the
LC \(L_{\rm graph}\), and find the connected components.
\item Process components separately. For order \(N\le2\), record
a direct CSS conversion \(U_c\). For each larger component \(G_c\),
construct its MLS cover by Theorem~\ref{thm:fp-cover} and apply
Algorithm~\ref{alg:fp-geometry}. Retain \(A_0\), the unchanged cover,
types, bases of the supported label spaces, and local-complementation sequence.
Choose \(\ell\) from Eq.~\eqref{eq:level} and compute the full
basis of \(\mathcal E_\ell\) with multiplicity preimages using
Theorem~\ref{thm:fp-edge-space}.
\item For each larger component with \(r_\Delta>0\), solve Eq.~\eqref{eq:joint}
for \(a,u,\boldsymbol{\chi}\). If \(r_\Delta=0\), set \(\Delta=0\) and solve the two
branches of Eq.~\eqref{eq:anchor-branches} for \(a,u\) on \(A_0\).
Return \(\mathrm{NO}\) if no solution exists on that component.
\item For each accepted larger component, recover \(U_{\mathbf s}\),
the final LC, and signed CSS checks as in
Appendix~\ref{subsec:witness-recovery}, composing the gates with
its recorded preprocessing LC to obtain \(U_c\).
\item Return \(U_{\mathrm{state}}=(\bigotimes_c U_c)L_{\rm graph}\)
and the combined independent signed CSS checks.
\end{enumerate}
\end{algorithm}

The stabilizer-to-graph construction uses local Cliffords and signed row
operations~\cite{vddmGraph}. Once the transformed generators have labels
\([I_M\mid\Gamma]\), let \(\eta_i\) be the sign bit of the \(i\)th graph
generator. Applying \(\prod_i Z_i^{\eta_i}\) makes all these generator
signs \(+1\); this Pauli correction is included in the recorded input LC. A
one-vertex component is already \(|+\rangle\). On a two-vertex component,
applying a Hadamard to one endpoint changes the graph generators to \(XX\)
and \(ZZ\).

\subsection{Recovering transformations and CSS checks}
\label{subsec:witness-recovery}

Each edge basis matrix \(\Delta^{(t)}\) has a stored multiplicity
preimage \(\mathbf s^{(t)}\) from Theorem~\ref{thm:fp-edge-space}.

For a solution with \(r_\Delta>0\), the corresponding multiplicities are
\begin{equation}\label{eq:witness-lift}
 \mathbf s=\sum_{t=1}^{r_\Delta}\chi_t \mathbf s^{(t)}\pmod q,
 \qquad q=2^\ell.
\end{equation}
By additivity of the incidence congruences and their edge map, \(\mathbf s\)
is valid and realizes \(\Delta(\boldsymbol{\chi})\). Substituting these multiplicities
into Eq.~\eqref{eq:legal-unitary} gives the local rotation \(U_{\mathbf s}\)
to the graph state with adjacency \(A'=A_0+\Delta\), up to global phase.
For \(r_\Delta=0\), we take \(U_{\mathbf s}=I\).

The affine solution also gives
\begin{equation}\label{eq:recovered-projector}
 b=A_0u,\qquad
 P_i=\begin{pmatrix}a_i&b_i\\u_i&1+a_i\end{pmatrix}.
\end{equation}
These blocks are rank-one idempotents by Theorem~\ref{thm:joint}.
Choose the nonzero column vectors \(p_i\in\im P_i\) and
\(w_i\in\ker P_i\), and put \(Q_i=[p_i\ w_i]\). Then
\(P_iQ_i=Q_i\pi_{X,i}\), where \(\pi_{X,i}=\smallmat{1}{0}{0}{0}\).
As in Lemma~\ref{lem:projector}, the row action of
\(Q=\bigoplus_iQ_i\) sends \(S_{A'}\) to CSS. Each \(Q_i\) has a
single-qubit Clifford lift given in Table~\ref{tab:local-cliffords}
of Appendix~\ref{app:signs}. Let \(L_{\rm out}\) be the
product of these lifts and let \(L_{\rm in}\) be the fixed-cover
preprocessing LC on the current component \(c\). Its conversion and the
full pure-state conversion are
\begin{equation}\label{eq:total-conversion}
 \begin{gathered}
 U_c=L_{\rm out}U_{\mathbf s}L_{\rm in},\\
 U_{\mathrm{state}}=\left(\bigotimes_c U_c\right)L_{\rm graph},
 \end{gathered}
\end{equation}
where the tensor product includes the direct conversions on components
of order one or two.

After \(U_{\mathbf s}\), the state on a larger component has the standard generators
of \(A_0+\Delta\). Conjugating them by \(L_{\rm out}\) gives the signed
output tableau. Write its binary part in grouped coordinates as
\(B_{\rm out}=[B_X\mid B_Z]\). Row combinations annihilating \(B_Z\) give its pure
\(X\) subgroup, and those annihilating \(B_X\) give its pure \(Z\)
subgroup. Bases of these two left kernels yield independent pure checks.
Their signs are obtained by multiplying the corresponding transformed
generators, using Eq.~\eqref{eq:app-row-combination} with the Pauli
convention of Eq.~\eqref{eq:pauli-convention}. Since the transformed label
space is CSS, the two sets have total rank \(N\) on that component.
Combining them over all components gives \(M\) independent checks.

For \(k>0\), write the pure \(X\) and pure \(Z\) check matrices of the
converted state in blocks for the physical and reference registers:
\[
 \widehat H_X=[\widehat H_{X,A}\mid\widehat H_{X,B}],
 \qquad
 \widehat H_Z=[\widehat H_{Z,A}\mid\widehat H_{Z,B}].
\]
Let the rows of \(K_X\) and \(K_Z\) be bases of the left kernels of
\(\widehat H_{X,B}\) and \(\widehat H_{Z,B}\), respectively. The
physical CSS check matrices are
\begin{equation}\label{eq:marginal-checks}
 H_X=K_X\widehat H_{X,A},
 \qquad
 H_Z=K_Z\widehat H_{Z,A}.
\end{equation}
Each row of \(K_X\) or \(K_Z\) specifies a product of signed generators
that acts trivially on \(B\). Restricting this product to \(A\) gives
a physical CSS check. Equation~\eqref{eq:app-marginal-signs} gives the
signs of these products. Since the pure-state checks are independent, a nonzero
combination that acts trivially on \(B\) cannot also act trivially on \(A\).
The retained checks are therefore independent within each type.
The two types are independent of one another, and
Lemma~\ref{lem:css-closure} identifies their group with the target code
stabilizer on \(A\). Its rank is \(n-k\), since the reduced state on
\(A\) has rank \(2^k\).

Let \(B_{\rm phys}\) be the binary label matrix of the output generators
in interleaved coordinates and \(\eta\) the column of their sign bits.
To make all these generators have sign \(+1\), we find a Pauli
correction with binary label \(\mathbf p_{\rm corr}\in\F^{2n}\) satisfying
\begin{equation}\label{eq:output-sign-correction}
 B_{\rm phys}\Omega_n\mathbf p_{\rm corr}=\eta.
\end{equation}
The independence of the checks gives \(B_{\rm phys}\Omega_n\) full row rank.
Applying the Pauli with row label \(\mathbf p_{\rm corr}^{\mathsf T}\)
after the returned unitary flips exactly the negative
signs~\cite[Appendix~B]{lcCSS}.

\subsection{Correctness and complexity}
\label{subsec:algorithm-complexity}

\begin{proof}[Correctness of Algorithm~\ref{alg:conversion}]
A pure stabilizer state is LU-equivalent to CSS exactly when every
connected component of its graph representative is.
Orders one and two convert directly. On larger components
Theorem~\ref{thm:joint} decides existence, and the preceding construction
recovers the gates and signed checks. For \(k>0\), Theorem~\ref{thm:code}
identifies \(V_A\) as the physical conversion, and Eq.~\eqref{eq:marginal-checks}
extracts the checks of its image.
\end{proof}

On a component of order \(N\), Eq.~\eqref{eq:joint} has \(O(N^2)\) rows
and \(2N+r_\Delta\le3N\) variables. Building the system takes \(O(N^3)\) bit
operations and \(O(N^3)\) bits of storage. Ordinary elimination costs \(O(N^4)\)
even when both anchor branches are needed. Table~\ref{tab:algorithm-cost}
includes the costs of preprocessing and witness recovery.

\begin{table}[htbp]
\centering
\small
\begin{tabular}{@{}p{0.46\linewidth}@{\hspace{0.6em}}cc@{}}
\hline
Stage & Ordinary & Fast\\
\hline
\raggedright MLS cover and supported label-space bases
  & \(O(N^4)\) & \(O(N^{1+\omega+\varepsilon})\)\\
\raggedright Graph transformation with a fixed cover
  & \(O(N^3)\) & \(O(N^3)\)\\
\raggedright Full edge space and multiplicity preimages
  & \(\widetilde O(N^4)\) & \(O(N^{1+\omega+\varepsilon})\)\\
\raggedright Affine-system construction
  & \(O(N^3)\) & \(O(N^3)\)\\
\raggedright Affine decision and solution
  & \(O(N^4)\) & \(O(N^{1+\omega+\varepsilon})\)\\
\raggedright Witness recovery and signed pure checks
  & \(O(N^3)\) & \(O(N^3)\)\\
\hline
Total & \(\widetilde O(N^4)\) & \(O(N^{1+\omega+\varepsilon})\)\\
\hline
\end{tabular}
\caption{Bit-operation costs on an \(N\)-vertex component for the
pure-state CSS-conversion subroutine, with ordinary or fast linear
algebra. The fast bounds hold for every fixed \(\varepsilon>0\).
With ordinary elimination the total is \(O(N^4\log^3(N+1))\).
Appendix~\ref{sec:fast-preprocessing} gives the preprocessing and fast linear-algebra bounds.}
\label{tab:algorithm-cost}
\end{table}

The local-gate recovery bounds in Appendix~\ref{app:fp-backend}
also apply here. Signed CSS-check extraction costs \(O(N^3)\):
there are at most \(N\) row products per output check, each scanning
\(N\) qubits and using Eq.~\eqref{eq:app-row-product} for its phase.
The exact local gates occupy \(O(M\log(M+1))\) bits across all
components. The accompanying \(M\) signed CSS checks occupy
\(O(M^2)\) bits in a dense tableau.

Graph conversion costs \(O(M^3)\), and summing the component costs
preserves the bound in Table~\ref{tab:algorithm-cost} because their
orders sum to \(M\). The pure-state cost with ordinary elimination is
\begin{equation}\label{eq:pure-state-cost}
 T(M)=O(M^4\log^3(M+1)).
\end{equation}

For \(k>0\), applying the pure-state routine to
\(|\Psi_{\mathcal C}\rangle\) and recovering the physical conversion costs
\begin{equation}\label{eq:reduction-complexity}
 T(2n)+O(mn^2+n^3),
\end{equation}
where \(m\) is the number of supplied generators of \(\mathcal C\).
Selecting an independent basis takes at most \(n\) signed additions
of length \(2n\) per row. Elimination gives a basis of \(S^{\perp_s}/S\)
in \(O(n^3)\). Nondegeneracy supplies a symplectic partner at each step.
Finding it and clearing the pairings takes \(O(n)\) dot products and row
additions of length \(2n\) per pair. All \(k\) pairs, the doubled tableau,
physical checks and sign correction thus cost \(O(n^3)\) in total.
With ordinary elimination,
\begin{equation}\label{eq:general-code-cost}
 T(2n)+O(mn^2+n^3)
 =O(mn^2+n^4\log^3(n+1)).
\end{equation}
For \(k=0\) the direct cost is \(T(n)+O(mn^2)\). With fast multiplication
the code bound is \(O(mn^2+n^{1+\omega+\varepsilon})\), including ordinary
signed elimination on the input and output tableaux.

\begin{thebibliography}{31}%
\makeatletter
\providecommand \@ifxundefined [1]{%
 \@ifx{#1\undefined}
}%
\providecommand \@ifnum [1]{%
 \ifnum #1\expandafter \@firstoftwo
 \else \expandafter \@secondoftwo
 \fi
}%
\providecommand \@ifx [1]{%
 \ifx #1\expandafter \@firstoftwo
 \else \expandafter \@secondoftwo
 \fi
}%
\providecommand \natexlab [1]{#1}%
\providecommand \enquote  [1]{``#1''}%
\providecommand \bibnamefont  [1]{#1}%
\providecommand \bibfnamefont [1]{#1}%
\providecommand \citenamefont [1]{#1}%
\providecommand \href@noop [0]{\@secondoftwo}%
\providecommand \href [0]{\begingroup \@sanitize@url \@href}%
\providecommand \@href[1]{\@@startlink{#1}\@@href}%
\providecommand \@@href[1]{\endgroup#1\@@endlink}%
\providecommand \@sanitize@url [0]{\catcode `\\12\catcode `\$12\catcode
  `\&12\catcode `\#12\catcode `\^12\catcode `\_12\catcode `\%12\relax}%
\providecommand \@@startlink[1]{}%
\providecommand \@@endlink[0]{}%
\providecommand \url  [0]{\begingroup\@sanitize@url \@url }%
\providecommand \@url [1]{\endgroup\@href {#1}{\urlprefix }}%
\providecommand \urlprefix  [0]{URL }%
\providecommand \Eprint [0]{\href }%
\providecommand \doibase [0]{https://doi.org/}%
\providecommand \selectlanguage [0]{\@gobble}%
\providecommand \bibinfo  [0]{\@secondoftwo}%
\providecommand \bibfield  [0]{\@secondoftwo}%
\providecommand \translation [1]{[#1]}%
\providecommand \BibitemOpen [0]{}%
\providecommand \bibitemStop [0]{}%
\providecommand \bibitemNoStop [0]{.\EOS\space}%
\providecommand \EOS [0]{\spacefactor3000\relax}%
\providecommand \BibitemShut  [1]{\csname bibitem#1\endcsname}%
\let\auto@bib@innerbib\@empty
\bibitem [{\citenamefont {Calderbank}\ and\ \citenamefont
  {Shor}(1996)}]{calderbankShor}%
  \BibitemOpen
  \bibfield  {author} {\bibinfo {author} {\bibfnamefont {A.~R.}\ \bibnamefont
  {Calderbank}}\ and\ \bibinfo {author} {\bibfnamefont {P.~W.}\ \bibnamefont
  {Shor}},\ }\bibfield  {title} {\bibinfo {title} {Good quantum
  error-correcting codes exist},\ }\href
  {https://doi.org/10.1103/PhysRevA.54.1098} {\bibfield  {journal} {\bibinfo
  {journal} {Physical Review A}\ }\textbf {\bibinfo {volume} {54}},\ \bibinfo
  {pages} {1098} (\bibinfo {year} {1996})}\BibitemShut {NoStop}%
\bibitem [{\citenamefont {Steane}(1996)}]{steane}%
  \BibitemOpen
  \bibfield  {author} {\bibinfo {author} {\bibfnamefont {A.~M.}\ \bibnamefont
  {Steane}},\ }\bibfield  {title} {\bibinfo {title} {Error correcting codes in
  quantum theory},\ }\href {https://doi.org/10.1103/PhysRevLett.77.793}
  {\bibfield  {journal} {\bibinfo  {journal} {Physical Review Letters}\
  }\textbf {\bibinfo {volume} {77}},\ \bibinfo {pages} {793} (\bibinfo {year}
  {1996})}\BibitemShut {NoStop}%
\bibitem [{\citenamefont {Gottesman}(1998)}]{gottesmanFaultTolerant}%
  \BibitemOpen
  \bibfield  {author} {\bibinfo {author} {\bibfnamefont {D.}~\bibnamefont
  {Gottesman}},\ }\bibfield  {title} {\bibinfo {title} {Theory of
  fault-tolerant quantum computation},\ }\href
  {https://doi.org/10.1103/PhysRevA.57.127} {\bibfield  {journal} {\bibinfo
  {journal} {Physical Review A}\ }\textbf {\bibinfo {volume} {57}},\ \bibinfo
  {pages} {127} (\bibinfo {year} {1998})}\BibitemShut {NoStop}%
\bibitem [{\citenamefont {Panteleev}\ and\ \citenamefont
  {Kalachev}(2022)}]{pkGood}%
  \BibitemOpen
  \bibfield  {author} {\bibinfo {author} {\bibfnamefont {P.}~\bibnamefont
  {Panteleev}}\ and\ \bibinfo {author} {\bibfnamefont {G.}~\bibnamefont
  {Kalachev}},\ }\bibfield  {title} {\bibinfo {title} {Asymptotically good
  quantum and locally testable classical {LDPC} codes},\ }in\ \href
  {https://doi.org/10.1145/3519935.3520017} {\emph {\bibinfo {booktitle}
  {Proceedings of the 54th Annual ACM SIGACT Symposium on Theory of
  Computing}}}\ (\bibinfo {year} {2022})\ pp.\ \bibinfo {pages}
  {375--388}\BibitemShut {NoStop}%
\bibitem [{\citenamefont {Wang}\ and\ \citenamefont {Krastanov}(2026)}]{lcCSS}%
  \BibitemOpen
  \bibfield  {author} {\bibinfo {author} {\bibfnamefont {M.}~\bibnamefont
  {Wang}}\ and\ \bibinfo {author} {\bibfnamefont {S.}~\bibnamefont
  {Krastanov}},\ }\href {https://arxiv.org/abs/2610.28737} {\bibinfo {title}
  {Local {Clifford} equivalence to {CSS} codes: Polynomial-time classification
  and conversion}},\ \bibinfo {howpublished} {arXiv:2610.28737} (\bibinfo
  {year} {2026})\BibitemShut {NoStop}%
\bibitem [{\citenamefont {Ji}\ \emph {et~al.}(2010)\citenamefont {Ji},
  \citenamefont {Chen}, \citenamefont {Wei},\ and\ \citenamefont
  {Ying}}]{jiLuLc}%
  \BibitemOpen
  \bibfield  {author} {\bibinfo {author} {\bibfnamefont {Z.}~\bibnamefont
  {Ji}}, \bibinfo {author} {\bibfnamefont {J.}~\bibnamefont {Chen}}, \bibinfo
  {author} {\bibfnamefont {Z.}~\bibnamefont {Wei}},\ and\ \bibinfo {author}
  {\bibfnamefont {M.}~\bibnamefont {Ying}},\ }\bibfield  {title} {\bibinfo
  {title} {The {LU-LC} conjecture is false},\ }\href
  {https://doi.org/10.26421/QIC10.1-2-8} {\bibfield  {journal} {\bibinfo
  {journal} {Quantum Information and Computation}\ }\textbf {\bibinfo {volume}
  {10}},\ \bibinfo {pages} {97} (\bibinfo {year} {2010})}\BibitemShut {NoStop}%
\bibitem [{\citenamefont {Tsimakuridze}\ and\ \citenamefont
  {G{\"u}hne}(2017)}]{tg}%
  \BibitemOpen
  \bibfield  {author} {\bibinfo {author} {\bibfnamefont {N.}~\bibnamefont
  {Tsimakuridze}}\ and\ \bibinfo {author} {\bibfnamefont {O.}~\bibnamefont
  {G{\"u}hne}},\ }\bibfield  {title} {\bibinfo {title} {Graph states and local
  unitary transformations beyond local {Clifford} operations},\ }\href
  {https://doi.org/10.1088/1751-8121/aa67cd} {\bibfield  {journal} {\bibinfo
  {journal} {Journal of Physics A: Mathematical and Theoretical}\ }\textbf
  {\bibinfo {volume} {50}},\ \bibinfo {pages} {195302} (\bibinfo {year}
  {2017})}\BibitemShut {NoStop}%
\bibitem [{\citenamefont {Hein}\ \emph {et~al.}(2004)\citenamefont {Hein},
  \citenamefont {Eisert},\ and\ \citenamefont
  {Briegel}}]{heinGraphEntanglement}%
  \BibitemOpen
  \bibfield  {author} {\bibinfo {author} {\bibfnamefont {M.}~\bibnamefont
  {Hein}}, \bibinfo {author} {\bibfnamefont {J.}~\bibnamefont {Eisert}},\ and\
  \bibinfo {author} {\bibfnamefont {H.~J.}\ \bibnamefont {Briegel}},\
  }\bibfield  {title} {\bibinfo {title} {Multiparty entanglement in graph
  states},\ }\href {https://doi.org/10.1103/PhysRevA.69.062311} {\bibfield
  {journal} {\bibinfo  {journal} {Physical Review A}\ }\textbf {\bibinfo
  {volume} {69}},\ \bibinfo {pages} {062311} (\bibinfo {year}
  {2004})}\BibitemShut {NoStop}%
\bibitem [{\citenamefont {Kim}\ and\ \citenamefont {Oum}(2024)}]{kimoum}%
  \BibitemOpen
  \bibfield  {author} {\bibinfo {author} {\bibfnamefont {D.}~\bibnamefont
  {Kim}}\ and\ \bibinfo {author} {\bibfnamefont {S.-i.}\ \bibnamefont {Oum}},\
  }\bibfield  {title} {\bibinfo {title} {Vertex-minors of graphs: A survey},\
  }\href {https://doi.org/10.1016/j.dam.2024.03.011} {\bibfield  {journal}
  {\bibinfo  {journal} {Discrete Applied Mathematics}\ }\textbf {\bibinfo
  {volume} {351}},\ \bibinfo {pages} {54} (\bibinfo {year} {2024})}\BibitemShut
  {NoStop}%
\bibitem [{\citenamefont {Zhang}(2026)}]{z}%
  \BibitemOpen
  \bibfield  {author} {\bibinfo {author} {\bibfnamefont {Y.}~\bibnamefont
  {Zhang}},\ }\href {https://arxiv.org/abs/2610.00527v2} {\bibinfo {title}
  {Polynomial-time local-unitary equivalence of graph states}},\ \bibinfo
  {howpublished} {arXiv:2610.00527v2} (\bibinfo {year} {2026})\BibitemShut
  {NoStop}%
\bibitem [{\citenamefont {Hu}\ \emph {et~al.}(2022)\citenamefont {Hu},
  \citenamefont {Liang},\ and\ \citenamefont {Calderbank}}]{huDiagonal}%
  \BibitemOpen
  \bibfield  {author} {\bibinfo {author} {\bibfnamefont {J.}~\bibnamefont
  {Hu}}, \bibinfo {author} {\bibfnamefont {Q.}~\bibnamefont {Liang}},\ and\
  \bibinfo {author} {\bibfnamefont {R.}~\bibnamefont {Calderbank}},\ }\bibfield
   {title} {\bibinfo {title} {Designing the quantum channels induced by
  diagonal gates},\ }\href {https://doi.org/10.22331/q-2022-09-08-802}
  {\bibfield  {journal} {\bibinfo  {journal} {Quantum}\ }\textbf {\bibinfo
  {volume} {6}},\ \bibinfo {pages} {802} (\bibinfo {year} {2022})}\BibitemShut
  {NoStop}%
\bibitem [{\citenamefont {Bravyi}\ and\ \citenamefont
  {Haah}(2012)}]{bravyiHaahDistillation}%
  \BibitemOpen
  \bibfield  {author} {\bibinfo {author} {\bibfnamefont {S.}~\bibnamefont
  {Bravyi}}\ and\ \bibinfo {author} {\bibfnamefont {J.}~\bibnamefont {Haah}},\
  }\bibfield  {title} {\bibinfo {title} {Magic-state distillation with low
  overhead},\ }\href {https://doi.org/10.1103/PhysRevA.86.052329} {\bibfield
  {journal} {\bibinfo  {journal} {Physical Review A}\ }\textbf {\bibinfo
  {volume} {86}},\ \bibinfo {pages} {052329} (\bibinfo {year}
  {2012})}\BibitemShut {NoStop}%
\bibitem [{\citenamefont {Gottesman}(1997)}]{gottesman}%
  \BibitemOpen
  \bibfield  {author} {\bibinfo {author} {\bibfnamefont {D.}~\bibnamefont
  {Gottesman}},\ }\emph {\bibinfo {title} {Stabilizer Codes and Quantum Error
  Correction}},\ \href {https://doi.org/10.7907/rzr7-dt72} {Ph.D. thesis},\
  \bibinfo  {school} {California Institute of Technology} (\bibinfo {year}
  {1997}),\ \bibinfo {note} {arXiv:quant-ph/9705052}\BibitemShut {NoStop}%
\bibitem [{\citenamefont {Claudet}\ and\ \citenamefont
  {Perdrix}(2025{\natexlab{a}})}]{cp}%
  \BibitemOpen
  \bibfield  {author} {\bibinfo {author} {\bibfnamefont {N.}~\bibnamefont
  {Claudet}}\ and\ \bibinfo {author} {\bibfnamefont {S.}~\bibnamefont
  {Perdrix}},\ }\bibfield  {title} {\bibinfo {title} {Deciding local unitary
  equivalence of graph states in quasi-polynomial time},\ }in\ \href
  {https://doi.org/10.4230/LIPIcs.ICALP.2025.59} {\emph {\bibinfo {booktitle}
  {52nd International Colloquium on Automata, Languages, and Programming (ICALP
  2025)}}},\ \bibinfo {series} {Leibniz International Proceedings in
  Informatics (LIPIcs)}, Vol.\ \bibinfo {volume} {334}\ (\bibinfo {year}
  {2025})\ pp.\ \bibinfo {pages} {59:1--59:20},\ \bibinfo {note} {full version:
  arXiv:2502.06566v3}\BibitemShut {NoStop}%
\bibitem [{\citenamefont {Anderson}\ and\ \citenamefont
  {Jochym-O'Connor}(2016)}]{anderson}%
  \BibitemOpen
  \bibfield  {author} {\bibinfo {author} {\bibfnamefont {J.~T.}\ \bibnamefont
  {Anderson}}\ and\ \bibinfo {author} {\bibfnamefont {T.}~\bibnamefont
  {Jochym-O'Connor}},\ }\bibfield  {title} {\bibinfo {title} {Classification of
  transversal gates in qubit stabilizer codes},\ }\href
  {https://doi.org/10.26421/QIC16.9-10-3} {\bibfield  {journal} {\bibinfo
  {journal} {Quantum Information and Computation}\ }\textbf {\bibinfo {volume}
  {16}},\ \bibinfo {pages} {771} (\bibinfo {year} {2016})}\BibitemShut
  {NoStop}%
\bibitem [{\citenamefont {Wilde}(2017)}]{wilde}%
  \BibitemOpen
  \bibfield  {author} {\bibinfo {author} {\bibfnamefont {M.~M.}\ \bibnamefont
  {Wilde}},\ }\href {https://doi.org/10.1017/9781316809976} {\emph {\bibinfo
  {title} {Quantum Information Theory}}},\ \bibinfo {edition} {2nd}\ ed.\
  (\bibinfo  {publisher} {Cambridge University Press},\ \bibinfo {year}
  {2017})\BibitemShut {NoStop}%
\bibitem [{\citenamefont {Weinstein}(2025)}]{weinstein}%
  \BibitemOpen
  \bibfield  {author} {\bibinfo {author} {\bibfnamefont {Z.}~\bibnamefont
  {Weinstein}},\ }\bibfield  {title} {\bibinfo {title} {Efficient detection of
  strong-to-weak spontaneous symmetry breaking via the {R\'enyi}-1
  correlator},\ }\href {https://doi.org/10.1103/PhysRevLett.134.150405}
  {\bibfield  {journal} {\bibinfo  {journal} {Physical Review Letters}\
  }\textbf {\bibinfo {volume} {134}},\ \bibinfo {pages} {150405} (\bibinfo
  {year} {2025})}\BibitemShut {NoStop}%
\bibitem [{\citenamefont {{Van den Nest}}\ \emph {et~al.}(2004)\citenamefont
  {{Van den Nest}}, \citenamefont {Dehaene},\ and\ \citenamefont {{De
  Moor}}}]{vddmGraph}%
  \BibitemOpen
  \bibfield  {author} {\bibinfo {author} {\bibfnamefont {M.}~\bibnamefont {{Van
  den Nest}}}, \bibinfo {author} {\bibfnamefont {J.}~\bibnamefont {Dehaene}},\
  and\ \bibinfo {author} {\bibfnamefont {B.}~\bibnamefont {{De Moor}}},\
  }\bibfield  {title} {\bibinfo {title} {Graphical description of the action of
  local {Clifford} transformations on graph states},\ }\href
  {https://doi.org/10.1103/PhysRevA.69.022316} {\bibfield  {journal} {\bibinfo
  {journal} {Physical Review A}\ }\textbf {\bibinfo {volume} {69}},\ \bibinfo
  {pages} {022316} (\bibinfo {year} {2004})}\BibitemShut {NoStop}%
\bibitem [{\citenamefont {{Van den Nest}}\ \emph {et~al.}(2005)\citenamefont
  {{Van den Nest}}, \citenamefont {Dehaene},\ and\ \citenamefont {{De
  Moor}}}]{vddm}%
  \BibitemOpen
  \bibfield  {author} {\bibinfo {author} {\bibfnamefont {M.}~\bibnamefont {{Van
  den Nest}}}, \bibinfo {author} {\bibfnamefont {J.}~\bibnamefont {Dehaene}},\
  and\ \bibinfo {author} {\bibfnamefont {B.}~\bibnamefont {{De Moor}}},\
  }\bibfield  {title} {\bibinfo {title} {Local unitary versus local {Clifford}
  equivalence of stabilizer states},\ }\href
  {https://doi.org/10.1103/PhysRevA.71.062323} {\bibfield  {journal} {\bibinfo
  {journal} {Physical Review A}\ }\textbf {\bibinfo {volume} {71}},\ \bibinfo
  {pages} {062323} (\bibinfo {year} {2005})}\BibitemShut {NoStop}%
\bibitem [{\citenamefont {Dehaene}\ and\ \citenamefont {{De
  Moor}}(2003)}]{dehaene}%
  \BibitemOpen
  \bibfield  {author} {\bibinfo {author} {\bibfnamefont {J.}~\bibnamefont
  {Dehaene}}\ and\ \bibinfo {author} {\bibfnamefont {B.}~\bibnamefont {{De
  Moor}}},\ }\bibfield  {title} {\bibinfo {title} {Clifford group, stabilizer
  states, and linear and quadratic operations over {GF}(2)},\ }\href
  {https://doi.org/10.1103/PhysRevA.68.042318} {\bibfield  {journal} {\bibinfo
  {journal} {Physical Review A}\ }\textbf {\bibinfo {volume} {68}},\ \bibinfo
  {pages} {042318} (\bibinfo {year} {2003})}\BibitemShut {NoStop}%
\bibitem [{\citenamefont {Wills}(2026)}]{willsTransversalT}%
  \BibitemOpen
  \bibfield  {author} {\bibinfo {author} {\bibfnamefont {A.}~\bibnamefont
  {Wills}},\ }\href {https://arxiv.org/abs/2608.24000} {\bibinfo {title}
  {Improved quantum codes with transversal {T} gates}},\ \bibinfo
  {howpublished} {arXiv:2608.24000} (\bibinfo {year} {2026})\BibitemShut
  {NoStop}%
\bibitem [{\citenamefont {Lin}\ \emph {et~al.}(2026)\citenamefont {Lin},
  \citenamefont {Wu},\ and\ \citenamefont {Cheng}}]{linAddressableT}%
  \BibitemOpen
  \bibfield  {author} {\bibinfo {author} {\bibfnamefont {T.}~\bibnamefont
  {Lin}}, \bibinfo {author} {\bibfnamefont {B.}~\bibnamefont {Wu}},\ and\
  \bibinfo {author} {\bibfnamefont {B.}~\bibnamefont {Cheng}},\ }\href
  {https://arxiv.org/abs/2609.35129} {\bibinfo {title} {Asymptotically good
  quantum codes with addressable transversal {T} gates}},\ \bibinfo
  {howpublished} {arXiv:2609.35129} (\bibinfo {year} {2026})\BibitemShut
  {NoStop}%
\bibitem [{\citenamefont {Wang}(2026)}]{luCssSoftware}%
  \BibitemOpen
  \bibfield  {author} {\bibinfo {author} {\bibfnamefont {M.}~\bibnamefont
  {Wang}},\ }\href@noop {} {\bibinfo {title} {{LUtoCSS}: {LU} equivalence and
  {CSS} conversion of stabilizer codes}},\ \bibinfo {howpublished}
  {\url{https://github.com/Mingyuan1231/LUtoCSS}} (\bibinfo {year} {2026}),\
  \bibinfo {note} {version 0.1.0}\BibitemShut {NoStop}%
\bibitem [{\citenamefont {Claudet}(2026)}]{cl27}%
  \BibitemOpen
  \bibfield  {author} {\bibinfo {author} {\bibfnamefont {N.}~\bibnamefont
  {Claudet}},\ }\href {https://arxiv.org/abs/2603.25219v1} {\bibinfo {title}
  {The 27-qubit counterexample to the {LU-LC} conjecture is minimal}},\
  \bibinfo {howpublished} {arXiv:2603.25219v1} (\bibinfo {year}
  {2026})\BibitemShut {NoStop}%
\bibitem [{\citenamefont {Sarvepalli}\ and\ \citenamefont
  {Raussendorf}(2010)}]{sarvepalliRaussendorf}%
  \BibitemOpen
  \bibfield  {author} {\bibinfo {author} {\bibfnamefont {P.}~\bibnamefont
  {Sarvepalli}}\ and\ \bibinfo {author} {\bibfnamefont {R.}~\bibnamefont
  {Raussendorf}},\ }\bibfield  {title} {\bibinfo {title} {Local equivalence,
  surface-code states, and matroids},\ }\href
  {https://doi.org/10.1103/PhysRevA.82.022304} {\bibfield  {journal} {\bibinfo
  {journal} {Physical Review A}\ }\textbf {\bibinfo {volume} {82}},\ \bibinfo
  {pages} {022304} (\bibinfo {year} {2010})}\BibitemShut {NoStop}%
\bibitem [{\citenamefont {Nezami}\ and\ \citenamefont
  {Haah}(2022)}]{nezamiHaahClassification}%
  \BibitemOpen
  \bibfield  {author} {\bibinfo {author} {\bibfnamefont {S.}~\bibnamefont
  {Nezami}}\ and\ \bibinfo {author} {\bibfnamefont {J.}~\bibnamefont {Haah}},\
  }\bibfield  {title} {\bibinfo {title} {Classification of small triorthogonal
  codes},\ }\href {https://doi.org/10.1103/PhysRevA.106.012437} {\bibfield
  {journal} {\bibinfo  {journal} {Physical Review A}\ }\textbf {\bibinfo
  {volume} {106}},\ \bibinfo {pages} {012437} (\bibinfo {year}
  {2022})}\BibitemShut {NoStop}%
\bibitem [{\citenamefont {{OpenAI}}(2026)}]{mmNineFourths}%
  \BibitemOpen
  \bibfield  {author} {\bibinfo {author} {\bibnamefont {{OpenAI}}},\ }\href
  {https://github.com/openai/math/blob/main/preprints/The-matrix-multiplication-exponent-is-nine-fourths-November-24-2026/paper.pdf}
  {\bibinfo {title} {The matrix multiplication exponent is nine fourths}},\
  \bibinfo {howpublished} {Preprint, November 24} (\bibinfo {year}
  {2026})\BibitemShut {NoStop}%
\bibitem [{\citenamefont {Pass}(2026)}]{passIntegerMM}%
  \BibitemOpen
  \bibfield  {author} {\bibinfo {author} {\bibfnamefont {R.}~\bibnamefont
  {Pass}},\ }\href {https://arxiv.org/abs/2610.28627v2} {\bibinfo {title}
  {Matrix multiplication from polynomial packings: A constructive proof of
  {$\omega\leq 9/4$}}},\ \bibinfo {howpublished} {arXiv:2610.28627v2} (\bibinfo
  {year} {2026})\BibitemShut {NoStop}%
\bibitem [{\citenamefont {Jeannerod}\ \emph {et~al.}(2013)\citenamefont
  {Jeannerod}, \citenamefont {Pernet},\ and\ \citenamefont
  {Storjohann}}]{fastField}%
  \BibitemOpen
  \bibfield  {author} {\bibinfo {author} {\bibfnamefont {C.-P.}\ \bibnamefont
  {Jeannerod}}, \bibinfo {author} {\bibfnamefont {C.}~\bibnamefont {Pernet}},\
  and\ \bibinfo {author} {\bibfnamefont {A.}~\bibnamefont {Storjohann}},\
  }\bibfield  {title} {\bibinfo {title} {Rank-profile revealing {Gaussian}
  elimination and the {CUP} matrix decomposition},\ }\href
  {https://doi.org/10.1016/j.jsc.2013.04.004} {\bibfield  {journal} {\bibinfo
  {journal} {Journal of Symbolic Computation}\ }\textbf {\bibinfo {volume}
  {56}},\ \bibinfo {pages} {46} (\bibinfo {year} {2013})}\BibitemShut {NoStop}%
\bibitem [{\citenamefont {Storjohann}\ and\ \citenamefont
  {Mulders}(1998)}]{fastModular}%
  \BibitemOpen
  \bibfield  {author} {\bibinfo {author} {\bibfnamefont {A.}~\bibnamefont
  {Storjohann}}\ and\ \bibinfo {author} {\bibfnamefont {T.}~\bibnamefont
  {Mulders}},\ }\bibfield  {title} {\bibinfo {title} {Fast algorithms for
  linear algebra modulo {$N$}},\ }in\ \href
  {https://doi.org/10.1007/3-540-68530-8_12} {\emph {\bibinfo {booktitle}
  {Algorithms---ESA '98}}},\ \bibinfo {series} {Lecture Notes in Computer
  Science}, Vol.\ \bibinfo {volume} {1461}\ (\bibinfo  {publisher} {Springer},\
  \bibinfo {year} {1998})\ pp.\ \bibinfo {pages} {139--150}\BibitemShut
  {NoStop}%
\bibitem [{\citenamefont {Claudet}\ and\ \citenamefont
  {Perdrix}(2025{\natexlab{b}})}]{cpCover}%
  \BibitemOpen
  \bibfield  {author} {\bibinfo {author} {\bibfnamefont {N.}~\bibnamefont
  {Claudet}}\ and\ \bibinfo {author} {\bibfnamefont {S.}~\bibnamefont
  {Perdrix}},\ }\bibfield  {title} {\bibinfo {title} {Covering a graph with
  minimal local sets},\ }in\ \href
  {https://doi.org/10.1007/978-3-031-75409-8_10} {\emph {\bibinfo {booktitle}
  {Graph-Theoretic Concepts in Computer Science (WG 2024)}}},\ \bibinfo
  {series} {Lecture Notes in Computer Science}, Vol.\ \bibinfo {volume}
  {14760}\ (\bibinfo  {publisher} {Springer},\ \bibinfo {year} {2025})\ pp.\
  \bibinfo {pages} {136--150}\BibitemShut {NoStop}%
\end{thebibliography}
\end{document}